\documentclass{jpp}
\usepackage{graphicx}

\usepackage[utf8]{inputenc}
\usepackage[T1]{fontenc}
\usepackage{amsmath}
\usepackage{siunitx}
\usepackage{hyperref}
\hypersetup{
colorlinks=true,
citecolor=blue,
linkcolor=blue,
}

\renewcommand\thesubsubsection{\roman{subsubsection})}

\usepackage{iflang}
\newcommand\andet{%
  \IfLanguageName{english}%
                 {and}%
                 {et}%
  \ignorespaces}
\newcommand\eqeq{%
  \IfLanguageName{english}%
                 {equation}%
                 {Éq}%
  \ignorespaces}

\makeatother
\DeclareDocumentCommand{\fig}{ m O{} O{} O{} O{} O{} O{} }{%
  \IfEmptyTF{#1}%
    {figure}%
    {\IfEmptyTF{#2}%
      {figure~\ref{fig:#1}}%
      {figures~\ref{fig:#1}%
        \IfEmptyTF{#3}
        { \andet\ \ref{fig:#2}}%
        {, \ref{fig:#2}%
         \IfEmptyTF{#4}%
           {, \andet\ \ref{fig:#3}}%
           {, \ref{fig:#3}%
           \IfEmptyTF{#5}%
             {, \andet\ \ref{fig:#4}}%
             {, \ref{fig:#4}%
             \IfEmptyTF{#6}%
               {, \andet\ \ref{fig:#5}}%
               {, \ref{fig:#5}%
               \IfEmptyTF{#7}%
                 {, \andet\ \ref{fig:#6}}%
                 {, \ref{fig:#6}, \andet\ \ref{fig:#7}}%
               }%
             }%
           }%
        }%
      }%
    }%
}

\newcommand*\tab[1]{table \ref{tab:#1}}

\makeatletter
\def\IfEmptyTF#1{%
  \if\relax\detokenize{#1}\relax
    \expandafter\@firstoftwo
  \else
    \expandafter\@secondoftwo
  \fi}
\makeatother
\DeclareDocumentCommand{\eq}{ m O{} O{} O{} O{} O{} O{} }{%
  \IfEmptyTF{#2}%
    {\eqeq~(\ref{eq:#1})}%
    {(\ref{eq:#1})%
      \IfEmptyTF{#3}%
      { \andet\ (\ref{eq:#2})}%
      {, (\ref{eq:#2})%
       \IfEmptyTF{#4}%
         {, \andet\ (\ref{eq:#3})}%
         {, (\ref{eq:#3})%
         \IfEmptyTF{#5}%
           {, \andet\ (\ref{eq:#4})}%
           {, (\ref{eq:#4})%
           \IfEmptyTF{#6}%
             {, \andet\ (\ref{eq:#5})}%
             {, (\ref{eq:#5})%
             \IfEmptyTF{#7}%
               {, \andet\ (\ref{eq:#6})}%
               {, (\ref{eq:#6}), \andet\ (\ref{eq:#7})}%
             }%
           }%
         }%
      }%
    }%
}
\makeatother
\DeclareDocumentCommand{\eqnp}{ m O{} O{} O{} O{} O{} O{} }{%
  \IfEmptyTF{#2}%
    {\eqeq.~\ref{eq:#1}}%
    {\eqeq s~\ref{eq:#1}%
      \IfEmptyTF{#3}%
      { \andet\ \ref{eq:#2}}%
      {, \ref{eq:#2}%
       \IfEmptyTF{#4}%
         {, \andet\ \ref{eq:#3}}%
         {, \ref{eq:#3}%
         \IfEmptyTF{#5}%
           {, \andet\ \ref{eq:#4}}%
           {, \ref{eq:#4}%
           \IfEmptyTF{#6}%
             {, \andet\ \ref{eq:#5}}%
             {, \ref{eq:#5}%
             \IfEmptyTF{#7}%
               {, \andet\ \ref{eq:#6}}%
               {, \ref{eq:#6}, \andet\ \ref{eq:#7}}%
             }%
           }%
         }%
      }%
    }%
}
\makeatother
\DeclareDocumentCommand{\sect}{ m O{} O{} O{} O{} O{} O{} }{%
  \IfEmptyTF{#1}%
    {section}%
    {\IfEmptyTF{#2}%
      {section~\ref{sec:#1}}%
      {sections~\ref{sec:#1}%
        \IfEmptyTF{#3}%
        { \andet\ \ref{sec:#2}}%
        {, \ref{sec:#2}%
         \IfEmptyTF{#4}%
           {, \andet\ \ref{sec:#3}}%
           {, \ref{sec:#3}%
           \IfEmptyTF{#5}%
             {, \andet\ \ref{sec:#4}}%
             {, \ref{sec:#4}%
             \IfEmptyTF{#6}%
               {, \andet\ \ref{sec:#5}}%
               {, \ref{sec:#5}%
               \IfEmptyTF{#7}%
                 {, \andet\ \ref{sec:#6}}%
                 {, \ref{sec:#6}, \andet\ \ref{sec:#7}}%
               }%
             }%
           }%
        }%
      }%
    }%
}
\makeatother
\DeclareDocumentCommand{\app}{ m O{} }{%
    appendix%
    \IfEmptyTF{#1}%
            {}%
            {~\ref{app:#1}}%
}
\makeatother
\DeclareDocumentCommand{\apps}{ m O{}}{%
    appendices~\ref{app:#1}%
    \IfEmptyTF{#2}%
            {}%
            {\andet\ \ref{app:#2}}%
}

\newcommand{\one}{Magneto-thermal dynamo with large isotropic viscosity}
\newcommand{\two}{Forced stably stratified dynamo with large isotropic viscosity}
\newcommand{\three}{Magneto-thermal dynamos with large Braginskii and reduced isotropic viscosities}
\newcommand{\four}{Forced stably stratified dynamos with Braginskii and reduced isotropic viscosities}
\newcommand{\five}{Comparison of magneto-thermal and forced stably stratified dynamos}

\newcommand*\pfrac[2]{\left(\frac{#1}{#2}\right)}
\newcommand*\lr[3]{\left#1#2\right#3}
\renewcommand*\p[1]{\lr{(}{#1}{)}}
\renewcommand*\vec[1]{\ensuremath{\boldsymbol{#1}}}
\newcommand{\hatb}{\hat{\vec{b}}}
\newcommand{\vnabla}{\vec{\nabla}}
\newcommand{\varv}{v}
\newcommand{\vvv}{\vec{\varv}}
\newcommand{\cV}{\mathcal{V}}
\newcommand{\elli}{\ell_i}
\newcommand{\rin}{r_1}
\newcommand{\rout}{r_2}
\newcommand*\volave[1]{\left<#1\right>_{\cV}}
\newcommand*\sphave[1]{\left<#1\right>_{\Omega}}
\newcommand{\bvfreq}{N_0}
\newcommand{\Rm}{\mathrm{Rm}}
\newcommand{\Rmc}{\mathrm{Rm^c_{PL}}}
\newcommand{\ephi}{\hat{\vec{e}}_\vphi}
\newcommand{\rvir}{R_\mathrm{vir}}
\newcommand{\tvir}{t_\mathrm{vir}}
\newcommand{\nuB}{\nu_\mathrm{B}}
\newcommand{\chiB}{\chi_\mathrm{B}}
\newcommand{\Pm}{\mathrm{Pm}}
\renewcommand{\Rey}{\mathrm{Re}}
\newcommand{\Rb}{\mathrm{Rb}}
\newcommand{\Rbc}{\mathrm{Rb^c_{SSB}}}
\newcommand{\Rbm}{\mathrm{Rbm}}
\newcommand{\Fr}{\mathrm{Fr}}
\newcommand{\vphi}{\varphi}
\newcommand{\vv}{\varv}
\newcommand{\kappaeff}{\kappa_\mathrm{eff}}
\newcommand\PrB{\mathrm{Pr}_\mathrm{B}}
\newcommand\kB{k_\mathrm{B}}

\newcommand{\pp}[2]{\frac{\partial #1}{\partial #2}}
\newcommand{\ppt}[1]{\pp{#1}{t}}
\newcommand{\qB}{\vec{q}_\mathrm{B}}
\newcommand{\SigmaB}{\vec{\mathsfbi{\Sigma}}_\mathrm{B}}
\newcommand{\nel}{n_\mathrm{e}}
\newcommand{\nH}{n_\mathrm{p}}
\newcommand{\mH}{m_\mathrm{p}}
\newcommand{\dd}{\mathrm{d}}
\newcommand*\e[1]{\hat{\vec{e}}_{#1}}
\newcommand{\ex}{\e{x}}
\newcommand{\ey}{\e{y}}
\newcommand{\er}{\e{r}}

\newcommand{\pB}{{\p{\mathrm{B}}}}
\newcommand{\kappaB}{\kappa_\mathrm{B}}
\newcommand{\muB}{\mu_\mathrm{B}}
\newcommand{\mach}{{\mathcal{M}}}
\newcommand{\id}{\mathrm{i}}
\newcommand{\tauc}{\tau_\mathrm{c}}
\newcommand{\tH}{t_\mathrm{H}}
\newcommand{\Rbmc}{\mathrm{Rbm^c_{SSB}}}

\newcommand{\ccdot}{\boldsymbol{\cdot}}

\shorttitle{SSFD in the stratified and dilute ICM}
\shortauthor{J. M. Kempf \& F. Rincon}

\title{Small-scale fluctuation dynamos in the stratified and dilute intracluster medium}

\author{J. M. Kempf\aff{1,2}\corresp{\email{jkempf@roe.ac.uk}},
 \and F. Rincon\aff{2,3}}

\affiliation{\aff{1}School of Physics \& Astronomy, University of Edinburgh,
Scotland, United Kingdom
\aff{2}Institut de Recherche en Astrophysique et Planétologie, Université de Toulouse, CNRS, CNES,
Toulouse, France
\aff{3}Theoretical and Experimental Ecology Station, CNRS, Moulis 09200, France}

\begin{document}

\maketitle

\begin{abstract}
  A turbulent small-scale fluctuation dynamo (SSFD)
  is a promising mechanism to explain
  the current magnetisation of galaxy clusters.
  The intracluster medium (ICM) is both stratified and dilute:
  observable turbulent flows are biased with respect to
  the global direction of gravity,
  while heat and momentum transport occurs only
  along the local direction of the magnetic field
  --~the Braginskii regime.
  This twofold anisotropy likely modifies the particulars of any dynamo effect
  in the ICM plasma.
  Recent studies have independently focused on the impact of each process
  --~stable entropy stratification \citep{skoutnev21a}, Braginskii heat transport \citep{pl22b}, and Braginskii viscosity \citep{st-onge20}~-- on dynamos.
  We extend these results by carrying out a joint parameter analysis
  of the interplay between these different anisotropies in the ICM.
  We present high-resolution simulations in a spherical stratified wedge
  performed with the finite-volume code IDEFIX,
  reaching unprecedentedly high magnetic Prandtl and Reynolds numbers, up to $\Pm=1000$ and $\Rm\sim7000$.
  We consider two mechanical drivers representative of ICM dynamics:
  magneto-thermal turbulence enabled by anisotropic heat transport,
  and externally forced stratified turbulence.
  In the presence of large isotropic viscosity,
  we show that both viscosity-affected stratified flows
  are dynamos for low enough magnetic diffusivity.
  At large $\Pm$,
  both amplify fields up to local shell-by-shell equipartition
  between kinetic and magnetic energies.
  Magnetic fields organise in long filaments preferentially aligned
  along the radial or orthoradial directions,
  depending on the buoyant (in)stability of the driving flows.
  With Braginskii viscosity,
  both magneto-thermal and stably stratified dynamos remain possible;
  but they grow at slower rates, saturate below equipartition,
  and produce magnetic fields at smaller scales,
  with a less folded, more isotropic structure
  --~somewhat reminiscent of dynamos
  with small isotropic viscosity and $\Pm$ unity.
  Magnetic folding and gravitational anisotropy are thus alleviated
  by an interplay between buoyancy and Braginskii diffusion.
  Our results suggest that, although it is always possible at large $\Pm$ and $\Rm$,
  a viscous stratified SSFD might not be fast enough
  to amplify cluster fields up to their currently observed magnetisation levels
  on a Hubble time scale.
  However, Braginskii viscosity
  could reduce the typical length scale of cluster fields,
  reconciling theoretical expectations
  with the fine-scale structure inferred from radio observations.
\end{abstract}

\section{Introduction}
\label{sec:intro}

  A dynamo effect converts kinetic energy into magnetic energy
  \textit{via} the chaotic motion of an electrically conducting fluid.
  This mechanism is generally invoked in astrophysics
  to explain the presence of magnetic fields virtually everywhere in the Universe,
  including in the intracluster medium (ICM) of galaxy clusters.
  The latter is a very hot and diffuse plasma,
  with typical temperature and particle number density
  about $T\sim5\ \mathrm{keV}$ and $n\sim10^{-3}\ \mathrm{cm^{-3}}$, respectively.
  It is magnetised up to $B\sim\mu\mathrm{G}$.
  Its plasma beta, defined as the ratio of thermal to magnetic pressure,
  is therefore $\beta\sim200$.
  The question of a possible small-scale fluctuation dynamo (SSFD) in the ICM,
  in particular, is a complex and interesting problem
  in fundamental magnetohydrodynamics (MHD) and plasma physics \textit{per se}.
  This issue is also an open problem in  astrophysics,
  motivated by the observation of both turbulence and magnetism in galaxy clusters,
  at the large scales of the Universe.

\subsection{Magnetisation of galaxy clusters}
\label{sec:clustermag}

  Today, magnetic fields with strengths as high as $B\gtrsim 10\ \mu\mathrm{G}$
  and $B\gtrsim1\ \mu\mathrm{G}$ are commonly measured in galaxies \citep{beck15}
  and galaxy clusters \citep{govoni04,bonafede10}, respectively.
  Most magnetogenesis scenarios, however, predict weak magnetic seeds
  \citep{biermann50,weibel59,durrer13,durrive17}
  with amplitudes most likely below the picoGauss.
  If primordial magnetic fields (PMF) have been produced
  before the emission of the cosmic microwave background (CMB),
  their strengths at megaparsec scales must be below the nanoGauss \citep{planck16a_single}.
  Magnetic field amplification is therefore a necessary step to produce
  the fields currently observed in galaxies and clusters.
  Two main mechanisms could be responsible for such field amplification at late times:
  flux freezing coupled with matter compression, or dynamo action.
  The former effect is a simple consequence of magnetic flux conservation, while
  the latter is due to electromagnetic induction by field line stretching.
  Both convert kinetic energy into magnetic energy.
  \citet{jedamzik20,jedamzik25} previously argued that strong enough PMF,
  matching the upper bound of $B\sim 1\ \mathrm{nG}$ from CMB anisotropies,
  could lead to present day magnetic strengths in galaxies and clusters
  through gravitational collapse only.
  Nevertheless, dynamo effects are generally thought
  to play a key role for the late time magnetisation
  of the Universe \citep{kulsrud08}.
  Galaxy clusters are critical in that respect
  given that their ICM
  \mbox{--~the} hot and diffuse gas surrounding galaxies in clusters \citep{sarazin86}~--
  are amongst the first places in the Universe where magnetic fields
  could have been amplified,
  by either mechanism \citep[for a review, see][]{donnert18}.
  While field amplification due to flux freezing
  is a natural outcome of the hierarchical structure formation, dynamo action
  requires chaotic enough flows like turbulence \citep{rincon19,tobias21}.
  
  Turbulent flows at observable scales, $\ell\sim100\ \mathrm{kpc}$,
  have been directly inferred in the ICM
  through X-ray spectroscopic measurements
  by the \citet{hitomi16_single,hitomi18a_single}.
  Such ICM turbulence is subsonic \citep{simionescu19}.
  Indeed, recent emission line shift and width broadening measurements
  by the \citet{xrism25a_single,xrism25b_single}
  unveiled line-of-sight (LOS) bulk velocities and velocity dispersions
  between $50$ and  $300\ \mathrm{km/s}$
  in several clusters, including Perseus, Coma, Centaurus, etc.
  These flows may be excited by a variety of mechanisms.
  The latter include
  sloshing due to cluster mergers \citep{markevitch07,zuhone12,su17},
  matter accretion along filaments from the cosmic web \citep{vazza17,simonte22},
  feedback from active galaxy nuclei \citep[AGN,][]{conroy08,gitti12},
  and possibly MHD instabilities \citep{balbus00,quataert08}.
  Turbulence in the ICM has in turn long been suspected to excite
  a SSFD\footnote{Because there is no symmetry breaking process like global shear or rotation in the ICM, we disregard large-scale dynamos in this study. Thus, a ‘dynamo’ always refer to a SSFD here.}
  \citep{kulsrud97},
  which is another instance of magnetic instability.
  These dynamos are known to amplify magnetic field energy
  up to equipartition with kinetic energy \citep{rincon19,tobias21}.
  For example, turbulent velocities about $\vv\sim 100\ \mathrm{km/s}$
  in cluster cores with an ICM mass density $\rho\sim10^{-27}\ \mathrm{g/cm^3}$
  lead to magnetic fields with strengths $B\sim1\ \mu\mathrm{G}$
  at equipartition.
  Perhaps not coincidentally, this estimate is close to the value measured
  at the centre of galaxy clusters by means of radio observations
  \citep{kim91,feretti99}.
  Moreover, similar Faraday rotation measurements can constrain
  the radial distribution of magnetic fields
  and, to some extent at least, their geometry.
  \citet{bonafede10} found a radial decrease of magnetic energy as $B^2\sim\rho$,
  which is again roughly compatible with an equipartition between
  shell averaged magnetic and kinetic energy densities.
  In terms of typical length scale, \citet{murgia04,vogt05,rubeis24} showed that
  magnetic fields in the ICM are correlated on a few kiloparsecs at most.
  In the future, our understanding of both cluster turbulence and magnetism
  could greatly benefit from new observations by major upcoming X-ray and radio observatories,
  like NewATHENA \citep{cruise25} and its onboard instrument,
  the X-ray Integral Field Unit \citep{barret23_single},
  and the Square Kilometre Array \citep{heald20_single}, respectively.

\subsection{Dynamos in the ICM and their numerical simulations}
\label{sec:dynamos}

  The question of magnetic field amplification through a dynamo effect
  is a fundamental problem
  in theoretical fluid dynamics and plasma physics.
  Its study in galaxy clusters is motivated by some of the above mentioned
  observational results.
  The physical properties of a SSFD have been intensively investigated,
  both analytically and numerically.
  On the theoretical side, \citet{schekochihin01,schekochihin02b,schekochihin02a}
  carried out a thorough study of a SSFD in the limit of large magnetic Prandtl numbers
  \mbox{--~the} ratio, denoted $\Pm$, between the kinematic viscosity, $\nu$,
  and the magnetic diffusivity, $\eta$.
  This regime is particularly relevant to the ICM,
  which may reach $\Pm$ values as high as $10^{29}$ \citep{schekochihin05},
  if transport is fully collisional there.
  A large $\Pm$ is favourable to a dynamo action
  in contrast to the low-$\Pm$ regime,
  for which a SSFD is notably harder to excite \citep{schekochihin07}.
  Another crucial quantity for dynamos is the magnetic Reynolds number,
  defined as $\Rm=\Rey\Pm=\vv\ell/\eta$ with $\Rey=\vv\ell/\nu$ the usual Reynolds number.
  The critical $\Rm$, above which a SSFD can be triggered in the large-$\Pm$ regime,\
  is about a few dozens \citep{ruzmaikin81}.
  When driven by homogeneous isotropic subsonic flows,
  virtually all the properties of magnetic fields produced by a SSFD
  depend solely on $\Pm$ and $\Rm$ (and thus $\Rey$).
  For instance, \citet{kazantsev68} showed that a SSFD in the kinematic regime
  can amplify magnetic fields as fast as the maximum shear rate of the flow.
  In the case of \citet{kolmogorov41} turbulence, the fastest shear rate is
  that found at the smallest scale accessible to the flow,
  which is the viscous scale.
  In these conditions, the typical dynamo growth rate, for $\Pm\gtrsim1$, is
  $\sigma\sim \Rey^{1/2} \vv/\ell$.
  Similarly, such a kinematic SSFD
  is known to generate magnetic fields organised into elongated folds and sheets,
  because of the passive advection of magnetic fields by the flow \citep{kraichnan68}.
  The reversal scale of these magnetic structures is controlled by the resistivity \citep{kulsrud92}.
  Their aspect ratio scales as $\Pm^{1/2}$ \citep{schekochihin04}
  and they were found to persist at saturation \citep{schekochihin02b}.
  However, such a folded topology has never been seen
  in the magnetic field geometry inferred from cluster radio observations \citep{waelkens09},
  despite being a robust feature of most large-$\Pm$ MHD flows.
  
  Numerically, \citet{meneguzzi81} provided first evidence of a SSFD in simulations.
  \citet{schekochihin04} then produced the first numerical simulations
  of a SSFD in the large-$\Pm$ regime.
  In the specific context of the ICM, dynamo simulations
  were later performed by \citet{xu09,vazza14,vazza18a,roh19,tevlin25,berlok26}.
  None of the latter featured explicit viscosity nor magnetic resistivity,
  leaving $\Pm$ mostly unconstrained and
  typically of order unity \citep{fromang07}.
  The structure and statistical properties of the produced magnetic fields thus
  likely depend on the numerical scheme and on grid effects in such simulations.
  While the latter achieve some sort of astrophysical realism by
  self-consistently accounting for hierarchical structure formation,
  they necessarily fail to properly resolve a large-$\Pm$ dynamo
  because of the absence of explicit diffusivity.
  Therefore, numerical models based on idealised local Cartesian boxes,
  with controlled viscosity and smaller resistivity,
  are invaluable tools to complement our understanding of a (possibly collisionless)
  SSFD in the ICM \citep{rincon16,st-onge18,seta20}.
  For instance, \citet{skoutnev21a} characterised the specifics of a SSFD
  in the presence of stable entropy stratification,
  as quantified by the Brunt-Väisälä frequency, $\bvfreq$.
  This numerical study is relevant to the ICM since the latter
  is stably stratified in entropy, especially at the centre of cool-core galaxy clusters
  where values as high as $\bvfreq\sim1\ \mathrm{Gyr^{-1}}$ can be achieved.
  We review their main results in \sect{merging}.

  Another critical feature of the ICM plasma,
  not accounted for in most cosmological simulations \citep{steinwandel24},
  is the dilute regime in which it stands \citep{kunz22}.
  The strong scale separation between the Larmor gyroradii and the mean free paths
  of the charged particles that constitute the ICM greatly impedes
  heat and momentum diffusion perpendicular
  to the magnetic field lines \citep{braginskii65}.
  Collisional transport in the ICM is then almost entirely parallel
  to the local magnetic field. 
  In such a stratified dilute plasma, \citet{balbus00,quataert08} showed
  that new buoyancy instabilities are likely to develop everywhere,
  no matter the sign of the thermal gradients.
  The ICM should be unstable
  to a heat-flux driven buoyancy instability \citep[HBI,][]{quataert08}
  in cool cluster cores, where temperature increases outwards.
  It should also be unstable to a magneto-thermal instability \citep[MTI,][]{balbus00}
  in cluster outskirts, where temperature increases inwards.
  Once again, local periodic ‘cubic-cow’ simulations of an ICM patch remain unbeatable to
  study the ability of these instabilities to drive a SSFD.
  While a possible HBI dynamo still needs to be investigated,
  \citet{pl22b} looked at MTI-driven turbulence
  and possible subsequent dynamo actions in the Boussinesq approximation.
  They only used isotropic viscosity though.
  In contrast, \citet{st-onge20} examined a complementary situation:
  the effects of Braginskii viscosity on an unstratified SSFD
  driven by externally forced flows in local boxes,
  without anisotropic thermal diffusion and thus without the MTI.
  In what follows, we expose the reasons why, in our opinion,
  revisiting the studies of \citet{skoutnev21a,pl22b,st-onge20}
  --~all relevant in some way to the ICM~--
  by combining all their elements is an intrinsically interesting MHD problem,
  whose solution could also inform us
  on the physics of dilute plasmas
  and on the astrophysics of galaxy clusters.
  
\subsection{Merging different aspects of a SSFD in the stratified and dilute ICM}
\label{sec:merging}

  Because the possible flavours of an ICM dynamo are so diverse
  and each effect is subtle enough in its own right,
  many relevant processes have been studied independently of each other.
  This is the case of stable entropy stratification \citep{skoutnev21a},
  unstable temperature stratification in the presence of Braginskii thermal diffusion \citep{pl22b},
  and anisotropic viscosity without stratification \citep{st-onge20}.
  However, our overall knowledge of ICM magnetism and plasma physics would greatly benefit from a coupled approach,
  in which all these effects are jointly accounted for and their relative effects dissected.
  The conclusions reached in each individual case may or may not hold when
  these processes are brought together
  and may depend on particular parameter orderings.
  In addition, we can give at least two practical reasons as to why
  such a scientific program is currently key
  for the physics of the ICM plasma and for the astrophysics of galaxy clusters.

  \textit{i)}
  The exact transport properties of the ICM plasma are
  actually far from being entirely understood
  and remain the topic of intense investigation
  \citep{drake21,arzamasskiy23,bott25,yerger25}.
  Indeed, high-$\beta$ weakly collisional plasma like the ICM
  are susceptible to fast kinetic plasma instabilities
  such as the firehose, mirror, and whistler instabilities
  \citep{schekochihin05,schekochihin06a}.
  The latter linearly develop and saturate at the Larmor scales 
  and provide an enhanced effective collisionality
  due to efficient mode-particle scattering \citep{rosin11,kunz14,rincon15}.
  It is therefore unclear how large transport actually is in the ICM,
  whether it is fully anisotropic, isotropic, or somewhere in-between,
  and whether it depends dynamically on magnetic field strength.
  Moreover, electrons and protons having different masses,
  they are not bound to respond in the same way to these plasma instabilities \citep{komarov16}.
  Since electrons are mostly responsible for ICM heat transport
  and protons for momentum diffusion \citep{kunz12},
  the effective thermal conductivity and viscosity at macroscopic scales 
  are not necessarily similarly affected by these kinetic effects.
  This motivates the study of diverse configurations of thermal and viscous diffusion 
  type --~isotropic or Braginskii~-- with different levels in the stratified dilute ICM.
  The hope is that,
  with the future generation of X-ray and radio telescopes like NewATHENA/X-IFU and SKA,
  \textit{a priori} knowledge regarding the expected structure
  of coupled ICM velocity and magnetic fields could be used 
  to assess transport properties within clusters, from high-resolution observations.
  This would open a new window to indirectly infer the macroscopic effects
  of microscopic kinetic turbulence,
  which is otherwise out of reach from direct ICM observations,
  in a high-$\beta$ weakly collisional plasma regime
  that is hardly reproducible experimentally.

  \textit{ii)} 
  In the light of the recent study by \citet{skoutnev21a}
  and observations of a low ICM turbulence level
  \citep[$\vv\sim100\ \mathrm{km/s}$,][]{xrism25a_single,xrism25b_single} in massive neighbour clusters,
  it is no longer clear whether a SSFD could be acting in clusters and
  be responsible for their high levels of magnetisation.
  Indeed, one of the main results of \citet{skoutnev21a} was
  that the onset of a SSFD driven by stably stratified flows at large $\Pm$
  depends on the buoyancy Reynolds number, $\Rb$.
  Surprisingly, the latter is independent of the resistivity, $\eta$,
  because it is defined as $\Rb = \Rey\Fr^2$, where 
  $\Fr = \vv/\left(\ell\bvfreq\right)$ is the Froude number.
  They found that, for externally forced turbulence,
  a SSFD cannot be driven below a critical value about $\Rbc\approx0.1$,
  no matter how low the magnetic diffusivity, $\eta$.
  This critical value for $\Rb$ is exactly the estimate obtained in the ICM
  when $\vv\sim100\ \mathrm{km/s},\ \ell\sim1\ \mathrm{Mpc},\ \bvfreq\sim1\ \mathrm{Gyr^{-1}}$, and $\nu\sim5\times10^{29}\ \mathrm{cm^2/s}$
  --~the classic \citet{spitzer62} value for $\kB T\sim5\ \mathrm{keV}$
  and $\rho\sim10^{-27}\ \mathrm{g/cm^3}$.
  According to these findings and in contrast to the general belief,
  ICM turbulence may therefore not be thus far
  from the critical threshold for the action of a SSFD in clusters.

  The latter study, however, involved externally forced flows,
  which may be representative of the effects of cluster mergers or AGN feedback for instance.
  It did not take into account Braginskii conductivity
  and buoyant turbulence driven by the HBI or MTI.
  \citet{pl22b} found that,
  in a similar setup featuring Braginskii instead of isotropic thermal diffusion,
  magneto-thermal turbulence can drive a dynamo provided that
  the associated magnetic Reynolds number is larger than $\Rmc\approx35$.
  In this case, the onset of a SSFD is in line with the usual phenomenology
  of unstratified dynamos \citep{schekochihin04,schekochihin07}.
  It depends on the magnetic resistivity, $\eta$,
  contrary to the onset of \citet{skoutnev21a}
  for externally forced, stably stratified flows at large $\Pm$.
  In the light of these two studies,
  it seems natural to ask
  whether this discrepancy is solely explained
  by the buoyant (in)stability of the mechanical drivers and the geometry
  of the underlying flows exciting dynamos,
  and what is to be expected in the ICM,
  be it in cluster cores or outskirts.
  We note that \citet{pl22b} focused on magneto-thermal dynamos
  in the presence of isotropic viscosity only --~without Braginskii viscosity
  but with anisotropic thermal diffusion to trigger the MTI;
  so did \citet{skoutnev21a} for stably stratified dynamos.
  Another key question is thus how the specifics
  of magneto-thermal and forced stably stratified dynamos are modified
  when anisotropic viscosity is taken into account.

  \citet{st-onge20} actually looked at the consequences of Braginskii viscosity
  on a SSFD, in isothermal unstratified flows.
  They essentially found that a dynamo is harder to excite
  in the presence of anisotropic viscosity
  and even argued that such a dynamo is not possible
  in the limit of vanishing perpendicular diffusion.
  Another key result from this study was that,
  even in the linear kinematic regime of magnetic growth,
  such dynamos produce magnetic field geometries very similar to those
  featured by classic MHD dynamos with $\Pm\gtrsim1$ at non-linear saturation.
  In particular, \citet{st-onge20} showed that Braginskii viscosity
  introduces a local anisotropy on
  the statistics of the velocity field in the same way as the Lorentz force
  does at saturation, when the magnetic field becomes dynamically relevant.
  In the ICM,
  an interesting question related to these findings
  is therefore how such locally anisotropic effects play out
  in the presence of a global anisotropy,
  like that imposed by stable or unstable stratification.
  In this sense, the results from \citet{st-onge20,pl22b,skoutnev21a}
  all remain to be complemented in the light of each other.

\subsection{Motivation and outline}
  The main goals of the present study are to provide
  a unified viewing of all the above described effects,
  and to further our understanding of
  ICM plasma physics and dynamos, and cluster magnetism
  --~including ICM transport properties and the topology and amplification of its magnetic fields.
  It would also provide avenues to, \textit{in fine},
  constrain possible scenarios of magnetogenesis.
  Given the highly non-linear nature of the problem at hand,
  our approach is numerical in essence but
  our analyses remain systematically driven by physics.
  Using numerical methods based on finite volumes,
  an intermediate degree of astrophysical realism can be attained.
  Indeed, we move away from local homogeneous boxes often used
  in theoretical astrophysical fluid dynamics.
  We focus instead on an isolated global cluster setup,
  which does not self-consistently resolve
  the cluster formation over cosmological time though.
  Our setup is therefore a deliberate trade-off
  between cosmological simulations and
  idealised simulations of astrophysical fluid dynamics in periodic boxes.
  Many simulations of a dynamo effect
  in a global spherical wedge model of a compressible stratified ICM atmosphere
  are presented in what follows,
  featuring all possible combinations of thermal conductivity and viscosity types
  --~isotropic or Braginskii for each of them~-- and different forcing mechanisms.
  The most computationally expensive runs,
  at resolution $1024^3$ (labelled mI0 and FI4 herein),
  achieve asymptotic values of $\Pm$, up to $500-1000$,
  and of $\Rm$, up to $1600-7000$,
  a first for global spherical simulations of ICM internal dynamics.

  The outline of the paper is the following.
  In \sect{models}, we first present the physical models and closures used in the study.
  We also describe the numerical methods and the initial and boundary conditions
  used to perform the simulations,
  along with the diagnostics probing the physical properties of a dynamo.
  In \sect{general}, we present the phenomenological results of a variety of numerical simulations,
  all featuring a dynamo and
  a different combination of Braginskii or isotropic heat flux and viscosity.
  We particularly focus on the dynamo growth rate in the kinematic stage
  and on the radial distribution of magnetic energy at saturation,
  comparing diverse mechanical drivers.
  We describe how the inclusion of Braginskii viscosity
  modifies the phenomenological picture of a classic MHD dynamo,
  at large $\Pm$ typical of the ICM.
  In \sect{threshold},
  we further identify and clarify
  the critical thresholds for the onset of magneto-thermal and forced stably stratified dynamos.
  We then investigate, in \sect{localstructure},
  the local structure of velocity and magnetic fields
  produced by these dynamos at saturation
  and during the transition from a kinematic to a saturated phase.
  In \sect{conclusion}, we provide a comprehensive summary of our main findings.
  Section \ref{sec:discussion}
  discusses the implications of our results
  for cluster astrophysics and ICM plasma physics,
  especially in terms of admissible magnetogenesis scenarios
  and current radio observations.
  In \sect{open},
  we finally open up our study to future research avenues,
  highlighting the perspectives offered
  by major upcoming X-ray and radio observatories
  to further our understanding of cluster turbulence and magnetism.

\section{Models and methods}
\label{sec:models}
  This \sect{} describes
  our model and numerical simulations of dynamos in the ICM.
  In \sect{equations}, we first present the MHD equations
  and the different physical closures
  that we used for the heat flux and the viscous stress tensor.
  We describe, in \sect{nums}, the numerical methods
  and, in \sect{init}, our initial and boundary conditions.
  In \sect{sims},
  we then detail the parameters of the different simulations.
  Finally, we introduce the diagnostics used to probe
  the physical properties of a SSFD in \sect{dynamodiag}.

\subsection{Governing MHD equations and microscopic transport processes}
\label{sec:equations}

  In this study, we solve the MHD equations in conservative form,
\begin{align}
  \label{eq:IDEFIXMHDdensity}
  \ppt{\rho} &+ \vnabla\ccdot\p{\rho\vvv}=0, \\
  \label{eq:IDEFIXMHDmomentum}
  \ppt{\left(\rho\vvv\right)} &+ \vnabla\ccdot\left(\rho\vvv\vvv
  + \left(p + p_B\right)\vec{I} - \vec{B}\vec{B} - \vec{\Sigma}_{(\mathrm{B})}\right)
  = -\rho\vnabla\Phi + \rho\vec{f}, \\
  \label{eq:IDEFIXMHDenergy}
  \ppt{E}
  &+ \vnabla\ccdot\left[\left(E + p + p_B\right)\vvv - \vec{B}\p{\vec{B}\ccdot\vvv} + \qB - \vec{\Sigma}_{(\mathrm{B})}\ccdot\vvv + \eta \p{\vnabla\times\vec{B}}\times\vec{B}\right] \\
  &= -\rho\vvv\ccdot\vnabla\Phi + \rho\vvv\ccdot\vec{f}, \nonumber \\
  \label{eq:IDEFIXMHDinduction}
  \ppt{\vec{B}} &+ \vnabla\times\left[-\vvv\times\vec{B} + \eta\vnabla\times\vec{B}\right]
  = 0,
\end{align}
  Here,
  $\rho$ is the mass density, $\vvv$ is the fluid velocity, $p$ is the thermal pressure,
  $\vec{B}$ is the magnetic field, $p_B=B^2/2$ is the magnetic pressure,
  $\Phi$ is the gravitational potential,
  and $\eta$ is the magnetic diffusivity.
  The total energy volume density, $E = E_K + E_M + E_I$, is the sum of the
  kinetic $E_K = \rho \vv^2/2$,
  magnetic $E_M = B^2/2$, and
  internal $E_I = \rho T/\left(\gamma-1\right)$
  energy densities,
  with $T$ the temperature of the gas and $\gamma$ the adiabatic index.
  The system is closed with the usual equation of state for a perfect gas
  $p=\rho T$.
  In our units, the vacuum permeability and the specific gas constant are unity.
  The terms $\rho\vec{f}$ and $\rho\vvv\ccdot\vec{f}$
  are an external forcing driven in volume and an associated heating,
  used to drive turbulence in some simulations.
  The specific forcing, $\vec{f}$, is in units of an acceleration.

  As explained in \sect{merging}, the transport properties of the ICM are key
  to its magnetised internal dynamics.
  We therefore probe different diffusion regimes.
  Some of our simulations include \citet{braginskii65} heat transport,
\begin{equation}
  \qB = -\kappaB\hatb\hatb\ccdot\vnabla T,
\label{eq:qbrag}
\end{equation}
  where $\kappa_\pB$ is the (parallel) thermal conductivity
  and $\hatb = \vec{B}/B$ is the unit magnetic vector.
  Other runs feature instead a standard isotropic Fourier law,
\begin{equation}
  \vec{q}= -\kappa\vnabla T.
\label{eq:fourierlaw}
\end{equation}
  In each case, we define the thermal diffusivity, $\chi_\pB = \kappa_\pB/\p{\nel\kB}$,
  where $\nel$ is the electron number density and $\kB$ is the Boltzmann constant.
  When anisotropic thermal diffusion is enabled, the flow is self-consistently driven by the MTI.
  In the opposite case,
  an external forcing, $\rho\vec{f}$, based on Ornstein-Uhlenbeck (OU) processes
  is used instead to excite turbulence
  in the presence of stable entropy stratification.
  Our implementation of this new forcing scheme in IDEFIX is described in \app{ou}.

  Regarding momentum diffusion,
  some of our simulations include the Braginskii viscous stress tensor,
\begin{equation}
  \SigmaB = 3 \muB \left( \hatb\hatb\boldsymbol{:}\vnabla \vvv - \frac{1}{3} \vnabla\ccdot\vvv \right) \left(\hatb\hatb - \frac{1}{3} \vec{I} \right),
\label{eq:viscousbrag}
\end{equation}
  where $\mu_\pB$ is the (parallel) dynamical viscosity.
  The latter is related to the kinematic viscosity according to
  $\nu_\pB = \mu_\pB/\p{\nH\mH}$,
  with $\nH$ the proton number density and $\mH$ the proton mass.
  All our simulations use isotropic viscosity
  as given by the standard viscous stress tensor,
\begin{equation}
  \vec{\mathsfbi{\Sigma}} = \mu \left(\vnabla\vvv + \vnabla^T\vvv\right) - \frac{2}{3}\mu \left(\vnabla\ccdot\vvv\right) \vec{I}.
\label{eq:viscous}
\end{equation}
  Indeed, as runs with any level of anisotropic viscosity necessarily exhibit
  a perpendicular cascade of kinetic energy,
  we found it cleaner to always include a small isotropic viscosity.
  This ensures that at least some part of this energy cascade is regulated by physical viscosity
  and that its dissipation does not entirely rely on the grid.
  In what follows, we use the notation $\chi$ and $\chiB$ to discriminate between runs
  featuring either isotropic-only or Braginskii-only thermal conductivity.
  The latter are herein mutually exclusive.
  Similarly, we denote $\nu$ and $\nuB$ the kinematic viscosities associated with
  either isotropic or Braginskii momentum diffusion,
  which can both be present at the same time in a simulation.
  To avoid a numerical instability prone to develop as soon as turbulence is fully developed,
  a new numerical scheme is used for the computation
  of the Braginskii operators, \eq{qbrag}[viscousbrag].
  Its technical implementation is described in \app{bragscheme}.

\subsection{Numerical methods and solution region}
\label{sec:nums}

  We know from \citet{cowling33} anti-dynamo theorem
  that a purely axisymmetric magnetic field cannot be sustained.
  Nor is a dynamo possible in two dimensions \citep{zeldovich57}.
  For all realistic problems, and especially in the non-linear regime,
  dynamo simulations must be run in three dimensions.
  Herein, we perform such simulations
  in a spherical wedge geometry with IDEFIX \citep{lesur23},
  a finite-volume Godunov-type code for astrophysical flows
  that leverages the acceleration capabilities of new GPU architectures.
  The code solves the MHD equations in conservative form,
  \eq{IDEFIXMHDdensity}[IDEFIXMHDmomentum][IDEFIXMHDenergy][IDEFIXMHDinduction].

  We systematically use explicit isotropic magnetic diffusivity
  and different possible closures for the heat flux and the viscous stress tensor.
  Regarding the numerical methods,
  all simulations are run with a piece-wise linear reconstruction scheme
  featuring the van Leer slope limiter (second-order accurate in space),
  a HLLD Riemann solver \citep{miyoshi05},
  and a three-stage Runge-Kutta scheme (third-order accurate in time).
  A Runge-Kutta-Legendre super time-stepping algorithm \citep{meyer14,vaidya17}
  is used to speed up the integration of all parabolic operators.
  An upwind constrained transport contact scheme \citep{gardiner05}
  is used for the magnetic field evolution.

  In the following, we focus on ICM dynamos
  in the outskirts of galaxy clusters, as from the cooling radius
  beyond which temperature (entropy) systematically
  decreases (increases) with the radius \citep{leccardi08}.
  Thus, the solution domain extends from $\rin=0.3$ to $\rout=1.5$ in the radial direction
  --~lengths are normalised by the virial radius, $\rvir$~--
  from $\theta=\pi/4$ to $3\pi/4$ in the polar direction,
  and from $\vphi=0$ to $\pi/2$ in the azimuthal direction.
  The reasons for integrating our simulations in a wedge,
  instead of the full sphere, are multiple.
  No large-scale magnetic field due to any symmetry breaking is expected.
  Avoiding the poles ensures that the time step of the simulations is not artificially reduced
  because of the shrinkage of the cells near the poles on spherical grids.
  In doing so, we can put most of the computational resources
  to the benefit of resolving small-scale dynamics
  and probing smaller values of explicit magnetic diffusivity,
  and thus larger $\Pm$,
  while preserving the radial structure of the ICM.

\subsection{Initial and boundary conditions}
\label{sec:init}

  Our simulations use the one-dimensional spherically symmetric model
  of an ICM atmosphere from \citet{mccourt13}
  as an initial thermodynamic background.
  This model efficiently captures some key thermodynamic characteristics
  of ICM outskirts as natural
  consequences of the cluster accretion history,
  such as negative temperature and positive entropy gradients \citep{ghirardini19}.
  More specifically, it assumes fast
  relaxation of the ICM towards hydrostatic equilibrium (HSE)
  between successive accretion events
  of baryonic matter shells \citep[for a type III accretion history,][]{mcbride09}
  in a pre-settled and independent gravitational potential of dark matter
  \citep*{navarro97}.
  The normalisation of the physical quantities is the same
  as in table 1\footnote{A typographical error was found there though: the reference value for the magnetic field should be $4.56\ \mu\mathrm{G}$ and not $45.6\ \mu\mathrm{G}$ as indicated.} of \citet{kempf24}.
  In particular, lengths and times are respectively normalised
  by the virial radius, $\rvir$, and the virial time scale, $\tvir$.
  The latter are typically $1.8\ \mathrm{Mpc}$ and $1.4\ \mathrm{Gyr}$
  for a cluster like Perseus.
  The magnetic field is expressed as an adimensionalised Alfvén speed.
  It is initially $\vec{B}_0=10^{-5}\ephi$, that is weak, uniform, and purely toroidal.
  For the linear MTI to be triggered,
  we initially set a Gaussian random noise of amplitude $10^{-6}$ on the velocity field.

  The boundary conditions (BC) are periodic in both orthoradial directions.
  Considering periodic BC in the polar direction
  in a reduced wedge is not a problem for simulations of ICM internal dynamics.
  Indeed, our physical setup, and galaxy clusters in general, lack
  a large-scale process like global rotation
  that would otherwise break the reflectional symmetry across the equatorial plane
  and prevent us from using periodic BC in the latitudinal direction. 
  In the radial direction, we select time-invariant heterogeneous Dirichlet BC
  on both thermodynamic fields.
  These BC extrapolate the initial HSE in the ghost cells \citep{zingale02}.
  In the presence of vigorous turbulence,
  they allow the background profiles to reach a new dynamical equilibrium
  by triggering a thermal wind
  \citep[][\app{}~F]{kempf24,kempf26a}.
  We impose impenetrable stress-free BC on the velocity field
  (that is homogeneous Dirichlet BC on the radial component
  and homogeneous Neumann BC on the tangential components).
  Similarly, we use homogeneous Neumann BC on the tangential components of the magnetic field,
  while the radial component is automatically reconstructed from the solenoidality condition.
  To prevent a magnetic boundary instability
  encountered during the preproduction runs,
  we systematically add thin radial resistive boundary layers by artificially increasing
  the magnetic diffusivity at the radial borders.
  The details of this small localised expedient,
  and of the boundary instability that arises without it,
  are given in \app{numericalinstabilities}.

\subsection{Simulation overview and parameter sweep}
\label{sec:sims}

  We describe our different simulations,
  listed in \tab{sim}.
  We first introduce two main runs, MI0 and FI0, which use 
  Braginskii and isotropic thermal diffusivity, $\chiB$ and $\chi$, respectively.
  In the first run, and others labelled \textbf{M}xx,
  the flow is driven by the \textbf{M}TI.
  In the second, and others labelled \textbf{F}xx,
  an external flow \textbf{F}orcing is activated.
  A Mach number about $\mach\approx0.1$,
  representative of ICM expectations,
  is obtained in both cases.
  Both runs, and others labelled x\textbf{I}x,
  have explicit \textbf{I}sotropic viscosity, $\nu$,
  but no Braginskii viscosity, $\nuB$.
  In both run, the profile of (Braginskii) thermal diffusivity, $\chi_{\p{\mathrm{B}}}$,
  is uniform across radii, that is $\kappa_\pB\propto\rho$ \citep{kempf24}.
  The kinematic viscosity, $\nu$,
  follows the same profile, but it is reduced by using the Prandtl number,
  $\Pr=\nu/\chi_{\p{\mathrm{B}}}\ll1$.
  We finally define the effective thermal conductivity,
\begin{equation}
  \kappaeff = \volave{\kappa_\pB}/\volave{4.2\,T_0^{5/2}},
\end{equation}
  with $T_0$ the initial background temperature profile
  and $\volave{\cdot}$ the volume average defined below in \eq{volave}.
  This quantity is useful to compare the conductivity values in our runs
  to that expected from a classic Spitzer conductivity \citep{kempf24}.
  The parameters of MI0 (Braginskii conductivity)
  are $\kappaB=0.05$ (that is $\kappaeff = 0.38$) and
  $\Pr=\nu/\chiB=0.01$;
  those of FI0 (isotropic conductivity) are $\kappa=5\times10^{-4}$ and
  $\Pr=\nu/\chi=1$.
  Both runs have $\Pm=\nu/\eta=100$.
  We further performed four other simulations: MI1, MI2, FI1, and FI2,
  with identical parameters to their main counterparts, xx0,
  except that $\Pm=10$ for xx1 and $\Pm=1$ for xx2.
  The common numerical resolution of all these runs is $512^3$,
  except for the less demanding xx2 ($\Pm=1$) at $256^3$.

\begin{table}
\caption{
  Parameters of the 3D simulations of ICM dynamos.
  All runs start with a weak, uniform, purely toroidal magnetic field, $\vec{B}=10^{-5}\ephi$.
  In the third column, Cdiff and Spit stand for
  a conduction profile $\kappa\propto\rho$ or $\kappa\propto T^{5/2}$, respectively.
  Simulations labelled Mxx and Fxx have either Braginskii or isotropic heat transport
  as indicated by (B) or (I), respectively, in the fourth column.
  Runs labelled xIx and xBx have either isotropic viscosity only or Braginskii viscosity
  with additional small isotropic viscosity, respectively.
  In the latter case,
  $\Pm$ is defined on the Braginskii kinematic viscosity, $\nuB$.
  In the first column,
  we highlight in bold the names of the eight simulations
  extensively investigated in \sect{general}[threshold][localstructure].
}
\centering
\begin{tabular}{cccccccc}
\hline
Name & Resolution & $\kappa$-profile & $\kappa_\pB$ & $\kappaeff$ & $\Pr$ & $\PrB$ & $\Pm$ \\
\hline
\multicolumn{8}{c}{\textbf{MI}x, \textbf{M}agneto-thermal dynamos with \textbf{I}sotropic viscosity}\\
\textbf{MI0} & $512^3$  & Cdiff & (B) $0.05$           & $0.38$              & $0.01$    & /      & $100$ \\
MI1 & $512^3$  & Cdiff & (B) $0.05$           & $0.38$              & $0.01$    & /      & $10$  \\
MI2 & $256^3$  & Cdiff & (B) $0.05$           & $0.38$              & $0.01$    & /      & $1$   \\
\textbf{MI3} & $512^3$  & Cdiff & (B) $0.05$           & $0.38$              & $10^{-4}$ & /      & $1$   \\
\multicolumn{8}{c}{\textbf{FI}x, \textbf{F}orced stably stratified dynamos with \textbf{I}sotropic viscosity}\\
\textbf{FI0} & $512^3$  & Cdiff & (I) $5\times10^{-4}$ & $3.8\times10^{-3}$  & $1$       & /      & $100$ \\
FI1 & $512^3$  & Cdiff & (I) $5\times10^{-4}$ & $3.8\times10^{-3}$  & $1$       & /      & $10$  \\
FI2 & $256^3$  & Cdiff & (I) $5\times10^{-4}$ & $3.8\times10^{-3}$  & $1$       & /      & $1$   \\
\textbf{FI3} & $512^3$  & Cdiff & (I) $5\times10^{-4}$ & $3.8\times10^{-3}$  & $10^{-2}$ & /      & $1$   \\
\textbf{FI4} & $1024^3$ & Cdiff & (I) $5\times10^{-4}$ & $3.8\times10^{-3}$  & $1$       & /      & $1000$ \\
\multicolumn{8}{c}{\textbf{MB}x, \textbf{M}agneto-thermal dynamos with \textbf{B}raginskii viscosity}\\
\textbf{MB0} & $512^3$  & Cdiff & (B) $0.05$           & $0.38$              & $10^{-4}$ & $0.01$ & $100$ \\
MB1 & $512^3$  & Cdiff & (B) $0.05$           & $0.38$              & $10^{-4}$ & $0.01$ & $10$  \\
\multicolumn{8}{c}{\textbf{FB}x, \textbf{F}orced stably stratified dynamos with \textbf{B}raginskii viscosity}\\
\textbf{FB0} & $512^3$  & Cdiff & (I) $5\times10^{-4}$ & $3.8\times10^{-3}$  & $10^{-2}$ & $1$    & $100$ \\
FB1 & $512^3$  & Cdiff & (I) $5\times10^{-4}$ & $3.8\times10^{-3}$  & $10^{-2}$ & $1$    & $10$  \\
\multicolumn{8}{c}{\textbf{m}xx, \textbf{m}agneto-thermal dynamos with smaller Braginskii conductivity}\\
\textbf{mI0} & $1024^3$ & Cdiff & (B) $0.01$           & $0.075$             & $0.01$    & /      & $500$  \\
mI1 & $512^3$  & Cdiff & (B) $0.01$           & $0.075$             & $0.01$    & /      & $10$  \\
mI3 & $512^3$  & Cdiff & (B) $0.01$           & $0.075$             & $10^{-4}$ & /      & $1$  \\
mB1 & $512^3$  & Cdiff & (B) $0.01$           & $0.075$             & $10^{-4}$ & $0.01$ & $10$  \\
\multicolumn{8}{c}{xx\textbf{S}, dynamos with \textbf{S}pitzer diffusivity profile}\\
MIS & $512^3$  & Spit  & (B) $2$              & $0.48$              & $0.01$    & /      & $100$  \\
MBS & $512^3$  & Spit  & (B) $2$              & $0.48$              & $10^{-4}$ & $0.01$ & $100$  \\
FIS & $512^3$  & Spit  & (I) $0.02$           & $4.8\times10^{-3}$  & $0.01$    & /      & $100$  \\
FBS & $512^3$  & Spit  & (I) $0.02$           & $4.8\times10^{-3}$  & $10^{-4}$ & $0.01$ & $100$  \\

\hline                   
\end{tabular}
\label{tab:sim}
\end{table}

  All the simulations above, Mxx and Fxx, have the same viscosity, $\nu$,
  but use different values of parallel or isotropic thermal conductivity ($\chiB\ne\chi$).
  Indeed,
  isotropic heat transport in the forced cases, Fxx,
  does not play a role as critical as its Braginskii counterpart,
  which drives the MTI and its saturation level \citep{pl22a,pl22b}.
  Anisotropic thermal conductivity needs to be substantial (that is $\kappaeff\approx1$)
  to excite magneto-thermal flows
  with $\mach\gtrsim0.1$ \citep{kempf24}
  as observed in nearby clusters.
  In contrast, isotropic thermal conductivity only dissipates
  the potential energy of stratified flows,
  as does viscosity with kinetic energy.
  Using a low value of thermal conductivity,
  similar to that of viscosity (that is $\Pr=1$),
  in the forced runs has three main advantages.
  \textit{i)} A direct comparison with the results of \citet{skoutnev21a} is more straightforward
  as these authors systematically used $\Pr=1$.
  \textit{ii)} It prevents the development of strong thermal winds
  in our simulation setup,
  that result from the thermal dissipation of turbulent flows.
  These winds would otherwise dynamically impact the magnetic field evolution,
  as they do to some extent in the MTI runs
  although they are energetically subdominant \citep[][\app{}~F]{kempf24,kempf26a}.
  \textit{iii)} It speeds up the numerical computation
  as the RKL time step, set by the largest parabolic operator,
  is always the bottleneck of our runs.
  This way, we can afford an additional simulation, FI4,
  at higher resolution, $1024^3$, with $\Pm=1000$.
  This ‘frontier’ run is particularly useful to study the onset of a SSFD
  driven by viscosity-affected stratified flows \citep[VASF,][]{skoutnev21a},
  that is $\Rb<1$.

  Two other main simulations, MB0 and FB0, similar to MI0 and FI0, are performed.
  The main difference in x\textbf{B}0 is the presence of \textbf{B}raginskii viscosity
  with the same amplitude as isotropic viscosity in xI0, parametrised through
  $\PrB=\nuB/\chiB=0.01$ for MB0 and $\PrB=\nuB/\chi=1$ for FB0
  (same $\nuB$ while $\chiB\ne\chi$).
  As explained before,
  we introduce a small amount of explicit isotropic viscosity
  with $\Pr=10^{-4}$ for MB0 and $\Pr=10^{-2}$ for FB0
  (same $\nu$).
  For both runs, $\Pm=\nuB/\eta=100$ is
  defined on Braginskii viscosity,
  and not on isotropic viscosity as in xI0
  --~that is $\Pm=\max\p{\nuB,\nu}/\eta$.
  The purpose of MB0 and FB0 
  is to compare the effects of Braginskii viscosity with respect to
  isotropic viscosity (with similar values)
  on the dynamo growth, saturation, and structure.
  We ran two other simulations, MB1 and FB1,
  with the same parameters except for $\Pm=10$.
  They are thus the Braginskii counterparts of MI1 and FI1, respectively.
  For all the runs with Braginskii viscosity, xBx, we also define 
  the perpendicular magnetic Prandtl number, $\Pm_\perp = \nu/\eta$.
  All these simulations have a resolution of $512^3$.

  As additional but key reference points,
  we perform two other main simulations, MI3 and FI3,
  with the same numerical resolution, $512^3$,
  isotropic viscosity, and magnetic resistivity as in MB0 and FB0,
  but without Braginskii viscosity.
  Because it is defined on $\nu$, instead of $\nuB$, when there is no Braginskii viscosity,
  $\Pm=1\neq100$ is different in the runs xI3 and xB0,
  despite having the same $\eta$.
  The goal of this comparison is again to better understand the effects of anisotropic viscosity,
  but this time with respect to smaller values of isotropic viscosity.
  Finally, we explore a few other configurations.
  Some of them
  (\textbf{m}xx runs, fifth part in \mbox{\tab{sim}})
  use smaller parallel thermal conductivity (hence a lowercase \textbf{m}TI),
  which keeps however a similar dependence on the thermodynamic variables.
  As a result of the lower thermal conductivity,
  we can afford an additional high-resolution run at $1024^3$, mI0,
  allowing us to reach a new regime of $\Pm=500$,
  never probed before with the MTI.
  Others (xx\textbf{S} runs, last part in \mbox{\tab{sim}})
  have a \textbf{S}pitzer profile of the transport coefficients
  but keep an effective value of thermal conductivity, $\kappaeff$, roughly similar.
  The purpose of these simulations is mostly to explore the onset of a SSFD in \sect{threshold}.

\subsection{Diagnostics}
\label{sec:dynamodiag}

  Several diagnostics are used to study the physical properties of a SSFD.
  We first define the volume and spherical averages
  of a dummy quantity, $f$, in the solution region as
\begin{equation}
\volave{f} = \frac{\displaystyle\int_{r=\rin}^{\rout}\int_{\theta=\pi/4}^{3\pi/4}\int_{\vphi=0}^{\pi/2} f\p{r,\theta,\vphi}r^2\sin\theta\,\dd r\,\dd \theta\,\dd \vphi}{\displaystyle\int_{r}\int_{\theta}\int_{\vphi} r^2\sin\theta\,\dd r\,\dd \theta\,\dd \vphi},
\label{eq:volave}
\end{equation}
\begin{equation}
\sphave{f} = \frac{\displaystyle\int_{\theta=\pi/4}^{3\pi/4}\int_{\vphi=0}^{\pi/2} f\p{r,\theta,\vphi}\sin\theta\,\dd \theta\,\dd \vphi}{\displaystyle\int_{\theta}\int_{\vphi} \sin\theta\,\dd \theta\,\dd \vphi},
\end{equation}
  respectively.
  The latter quantity remains a function of the radius, $r$.
  We also define the densities of kinetic energy, magnetic energy, and available potential energy (APE) as
\begin{equation}
  E_K = \frac{1}{2}\rho\vv^2, \qquad
  E_M = \frac{B^2}{2}, \qquad
  E_A = \frac{g_0^2}{2\bvfreq^2} \frac{\delta \rho^2}{\sphave{\rho}},
\end{equation}
  with $g_0$ the gravitational acceleration
  and $\delta\rho = \rho - \sphave{\rho}$ the local density fluctuation.
  An introduction and a literature review about the notion of APE in astrophysical contexts
  are provided in \citet{kempf24,kempf26a}.
  In a nutshell, the APE is the potential energy of a stratified fluid
  that can be reversibly converted into kinetic energy through the work of buoyancy forces.
  It plays a key role in MTI energetics.

  In the eight simulations presented in \sect{general},
  we follow the time evolution of the volume averaged densities of magnetic energy, $\volave{E_M}$,
  kinetic energy, $\volave{E_K}$, and APE, $\volave{E_A}$.
  These diagnostics allow us to confirm that a dynamo operates,
  through the measurement of the growth rate, $\sigma$, of the magnetic field strength.
  We compute the volume averaged kinetic and magnetic anisotropies,
  defined as $\delta_K = 2\volave{E_{K,r}}/\volave{E_{K,o}}$
  and $\delta_M = 2\volave{E_{M,r}}/\volave{E_{M,o}}$, respectively,
  with $E_{\cdot,o}=E_{\cdot,\theta}+E_{\cdot,\vphi}$.
  We are also interested in
  the radial variation of the spherically averaged energy densities,
  $\sphave{E_M},\ \sphave{E_K}$, and $\sphave{E_A}$, in the solution domain
  at non-linear saturation.
  We pay special attention to the distribution of magnetic energy
  in the statistically quasi-stationary state,
  especially in terms of possible global and/or local equipartition with kinetic energy,
  both in physical and Fourier spaces.
  For all the relevant diagnostics in which time, volume, and/or radial averages are involved,
  the spatial averages always exclude the innermost and outermost regions,
  $r<0.4\rvir$ and $r>1.4\rvir$ respectively,
  to avoid contamination by the resistive boundary layers;
  while the time averages are computed in either the kinematic or saturated phase of the dynamo.

  We also compute the spectral densities of
  $E_M,\ E_K,$ and $E_A$, on a shell-by-shell basis in the physical space, as functions of $\left(t,r,l,m\right)$.
  Here, $l$ and $m$ are the polar and azimuthal angular orders of Fourier plane waves,
  $\exp\p{4 \id l\theta}\exp\p{4 \id m\vphi}$.
  In the latter, the factors $4$ are due to our wedge geometry;
  $l=m=1$ is the fundamental $\theta$-$\vphi$ mode of the domain.
  These spectra are further reduced through an annular sum in the $\left(l,m\right)$ Fourier space first,
  and through radial and time averages then.
  This way, they become functions of a new order, $n=\sqrt{l^2+m^2}$, only.
  We can therefore estimate the injection length scale of the turbulent forcing
  as $\ell_i = \pi \left(\rin + \rout\right)/{\left(4 n_i\right)}$,
  with $n_i$ computed as
\begin{equation}
  n_i = \frac{\displaystyle\sum_{n} n E_K}{\displaystyle\sum_{n} E_K}.
\end{equation}
  The injection length, $\ell_i$, is subsequently used to estimate
  the volume averaged Reynolds and Froude numbers of the simulated flows as
\begin{equation}
  \Rey = \volave{\sqrt{v^2}/\nu_\pB}\elli/{\left(2\pi\right)}, \qquad
  \Fr = \volave{\sqrt{v^2}/\sphave{\bvfreq}}/\ell_i,
\label{eq:refr}
\end{equation}
  respectively.
  We also compute their spherically averaged versions
  by means of \eq{refr} but with $\sphave{\cdot}$ replacing $\volave{\cdot}$
  and $\ell_i$ estimated from the kinetic spectrum as a function of the radius.
  In cases with anisotropic viscosity,
  the Reynolds number, $\Rey$, is computed by means of
  the Braginskii kinematic viscosity, $\nuB$.
  Using \eq{refr} and alike, we finally evaluate
  the volume and spherically averaged versions of
  the magnetic Reynolds number,
  $\Rm = \Rey \Pm$,
  of the buoyancy Reynolds number,
  $\Rb = \Rey \Fr^2$,
  and of its magnetic counterpart, $\Rbm=\Rb\Pm$ \citep{skoutnev21a}.
  The viscous length scale estimate, $\ell_{\nu_\pB}$,
  is similarly computed from the viscous order,
  $n_{\nu_\pB} = n_i \Rey^{3/4}$,
  as given by the \citeauthor{kolmogorov41} phenomenology of turbulence.
  The resistive scale estimate, $\ell_\eta$, is derived from
  $n_\eta = n_{\nu_\pB} \Pm^{1/2}$, relevant for $\Pm\gg1$ \citep{rincon19}.
  For runs with Braginskii viscosity, xBx, we further define
  a perpendicular Reynolds number, $\Rey_\perp$, with respect to $\nu$,
  and a perpendicular viscous length scale,
  $\ell_\perp$, from $n_\perp = n_i \Rey_\perp^{3/4}$.
  We thus have $\Rey_\perp/\Rey = \PrB/\Pr$ and $\ell_\perp/\ell_{\nuB} = \left(\Rey/\Rey_\perp\right)^{3/4}$.

  We also introduce diagnostics based on standard characteristic wavenumbers
  that probe the structure of the magnetic field \citep{schekochihin04},
\begin{align}
\label{eq:kcharac1}
  k_\parallel = \pfrac{\volave{\left|\vec{B}\ccdot\vnabla\vec{B}\right|^2}}{\volave{B^4}}^{\frac{1}{2}}&,\
  k_{\vec{B}\times\vec{j}} = \pfrac{\volave{\left|\vec{B}\times\vec{j}\right|^2}}{\volave{B^4}}^{\frac{1}{2}}, \\
\label{eq:kcharac2}
  k_{\vec{B}\ccdot\vec{j}} = \pfrac{\volave{\left|\vec{B}\ccdot\vec{j}\right|^2}}{\volave{B^4}}^{\frac{1}{2}}&,\
  k_\mathrm{rms} = \pfrac{\volave{\left|\vnabla\vec{B}\right|^2}}{\volave{B^2}}^{\frac{1}{2}},
\end{align}
  where $\vec{j}=\vnabla\times\vec{B}$ is the current density.
  To further assess the structure of the magnetic field,
  we also consider the distribution, $P_K$, of its curvature,
  $K = |\hatb\ccdot\vnabla\hatb|$.
  At small scales, this probability distribution function (PDF) is expected to go as
  $\propto K^{-13/7}$ for $\Pm\gg$~$1$ \citep{schekochihin01}.
  This diagnostic notably enables
  to illustrate the key difference of resolved scales between our dynamo simulations
  and the adaptive-mesh-refined, cosmological simulations of a cluster dynamo by \citet{vazza18a}.

  Finally, we make use of another class of diagnostics
  derived from the strain-rate tensor,
  $(\vnabla\vvv + \vnabla^T\vvv)/2$,
  to probe the structure of the velocity field and
  the stretching of the magnetic field by the flow \citep{st-onge20, seta20}.
  Since this tensor is symmetrical,
  it necessarily features three eigenvalues, $\lambda_i$,
  and associated eigenvectors, $\e{i}$.
  The latter form an orthonormal basis.
  We follow the same ranking convention as in \citet{seta20},
  that is $\lambda_1<\lambda_2<\lambda_3$, as opposed to \cite{st-onge20}.
  The sum of the eigenvalues equals $\vnabla\ccdot\vvv$,
  which is small in subsonic turbulence.
  Therefore, we generally have $\lambda_1\lesssim0\lesssim\lambda_3$.
  The eigenvectors $\e{1}$ and $\e{3}$ are
  the local directions of compression and stretching by the velocity field,
  respectively.
  The eigenvector $\e{2}$ (sometimes referred to as the ‘null’ direction)
  is neutral and can be either a direction of weak stretching or compression,
  depending on the flow specifics.
  The unit magnetic vector, $\hatb$, can thus be projected onto
  the basis $\p{\e{1},\,\e{2},\,\e{3}}$ to assess how efficiently
  the magnetic field lines are compressed or stretched by the flow.
  Since the ICM features an additional global anisotropy due to gravity,
  it is finally of interest to form the matrix of dot products,
  $\e{i}\ccdot\e{x_j}$, with $x_j = \p{r,\theta,\vphi}$,
  to check how biased the compression and stretching directions
  are with respect to radial stratification.
  This new projection enables us to indirectly compare the stratified cases of
  \citet{skoutnev21a,pl22b} and the unstratified case of \citet{st-onge20}.

\section{Key properties of magneto-thermal and stably stratified dynamos}
\label{sec:general}

  In this \sect{}, we describe the phenomenology of a few numerical simulations
  that feature a dynamo.
  Eight runs are considered here:
  six ‘main’ simulations with $1<\Pm<100$, at resolution $512^3$,
  and our two computationally most costly, ‘frontier’ runs
  with $\Pm=500$ and $1000$, at resolution $1024^3$.
  We first focus, in \sect{visual}, on the geometrical properties
  of the main simulations by means of a visual inspection.
  In \sect{growth}, we then look at the time evolution and
  the radial distribution of the different energy densities in these runs.
  We also detail, in \sect{spectra}, the spectral dynamics of their velocity and magnetic fields.
  In \sect{extra}, we finally run similar visual, temporal, radial, and spectral analyses
  of the high-resolution numerical simulations at very large $\Pm$.
  The latter are crucial in \sect{threshold} to identify the onset thresholds
  of magneto-thermal and forced stably stratified dynamos.

\subsection{Geometrical properties}
\label{sec:visual}

\begin{figure}
\centering
\includegraphics[width=\hsize]{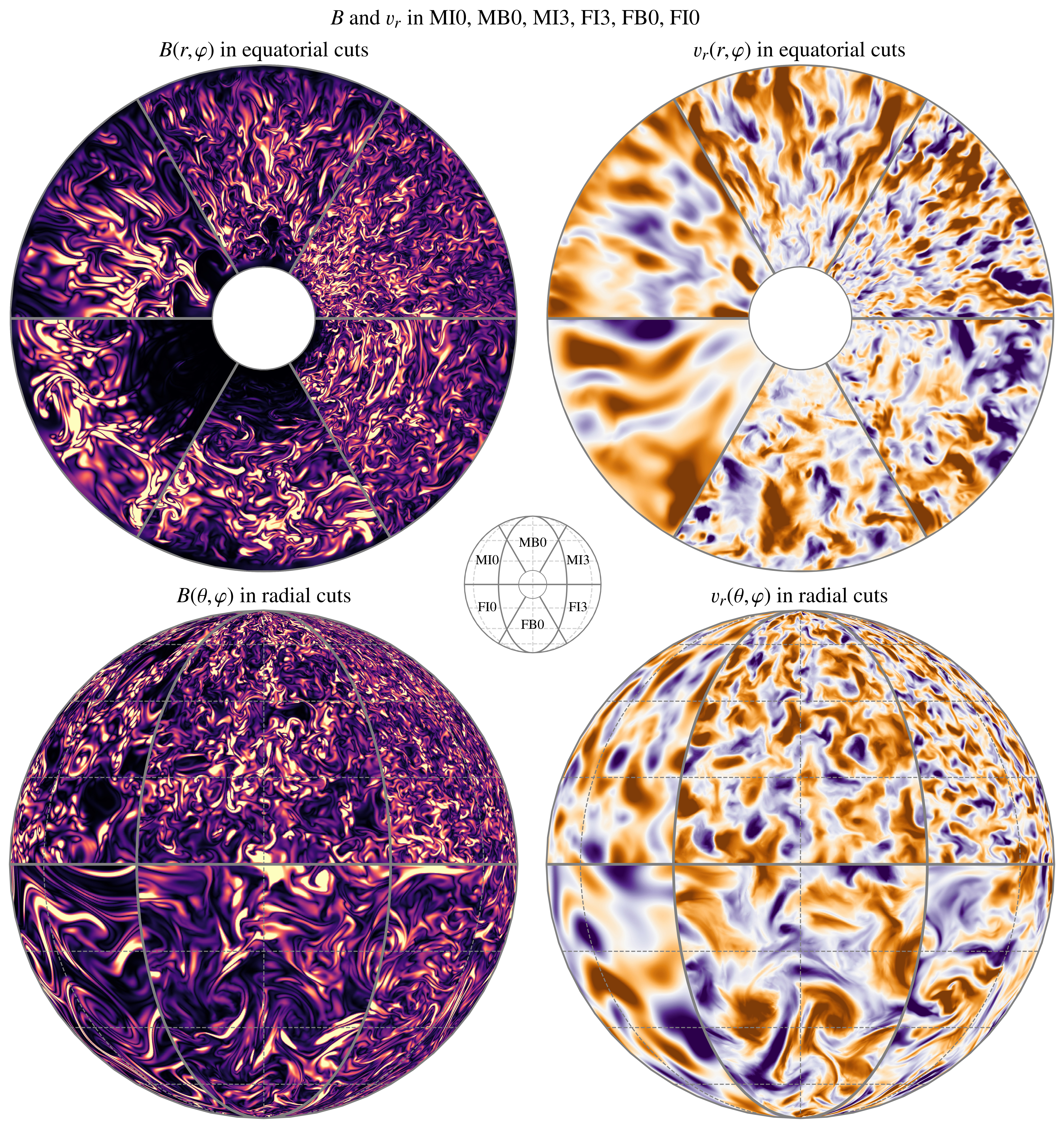}
\caption{
  Multiple visualisations of the magnetic field strength and radial velocity,
  slightly before saturation in all the main simulations, MI0, MB0, MI3, FI3, FB0, and FI0.
  Top: cuts in the equatorial plane, $\left(r,\vphi\right)$, at $\theta=\pi/2$.
  Bottom: cuts in the radial plane, $\left(\theta,\vphi\right)$, at $r=0.9$.
  Left: magnetic field strength.
  Right: radial velocity field.
  Middle: summary of how each subplot is divided into six parts.
  In each disk, MTI runs are on the top half and forced runs on the bottom half.
  Top left: MI0.
  Top center: MB0.
  Top right: MI3.
  Bottom right: FI3.
  Bottom center: FB0.
  Bottom left: FI0.
  The colourmaps are adjusted to each specific subsubplot.
}
\label{fig:multiplevisu}
\end{figure}

  We start with the visual inspection of the six main simulations
  --~MI0, MB0, MI3, FI3, FB0, and FI0.
  In all cases, a SSFD operates,
  as quantified below in \sect{growth}.
  In \fig{multiplevisu}, the magnetic field strength and the radial velocity
  are shown in different equatorial and radial cuts,
  at the end of the kinematic phase, slightly before saturation,
  after which the magnetic field amplitude no longer grows significantly.
  Both runs MI3 and FI3 serve as comparison points with respect to MB0 and FB0,
  since the former have exactly the same parameters as the latter
  --~same values of (Braginskii) thermal conductivity
  and small isotropic viscosity~--
  except for the lack of Braginskii viscosity in xI3.
  In particular, they have the same value of small isotropic resistivity,
  despite the apparent discrepancy in $\Pm$.
  Because they share somewhat similar physics and
  are both quite different from their xI0 counterparts,
  the runs MB0/MI3 and FB0/FI3 are therefore systematically presented together. 

\subsubsection{\one}

  The run MI0, with $\Pm=100$, is systematically illustrated
  on the top left part of each disk in \fig{multiplevisu}.
  On the $(r,\vphi)$ equatorial cuts (top subplots),
  a clear anisotropy in the radial direction of gravity
  is seen in both the magnetic field strength (left subplot)
  and radial velocity (right subplot) field.
  The latter organises into upwards oriented structures
  and the former subsequently organises in folded filaments that are preferentially oriented
  in the radial direction too.
  As a consequence, on the $(\theta,\vphi)$ radial cuts (bottom subplots),
  the radial velocity field organises
  as a tiling of isolated structures with opposite polarities.
  This is characteristic of laminar thermal plumes,
  as encountered in solar convection modelling \citep{favier12}.
  The same observation holds for the magnetic strength
  which organises as a paving of (dark and luminous) low and high amplitude archipelagos.
  The latter, however, feature more substructure
  --~with several nearby magnetic islands in each archipelago~--
  than the radial velocity tiling,
  on account of the large $\Pm$ in this run.
  The dynamo operates globally: strong magnetic fields
  are present everywhere in the solution region of the simulation.
  The overall anisotropic structure described above was previously seen by \citet{pl22b}
  in MTI dynamo runs in the Boussinesq approximation at intermediate $\Pm\lesssim10$.
  Our simulation MI0 therefore confirms and extends these results
  to the fully compressible regime and for higher $\Pm=100$,
  at which the archipelagos substructure of the magnetic field sets in.
  The latter is therefore a feature of large-$\Pm$ magneto-thermal dynamos
  with large isotropic viscosity.

\subsubsection{\two}

  The run FI0, with $\Pm=100$, is systematically illustrated
  on the bottom left part of each disk in \fig{multiplevisu}.
  The radial velocity field (right subplots) only features structure at large scales,
  be it in the $(r,\vphi)$ equatorial (top subplot) or $(\theta,\vphi)$ radial (bottom subplot) cuts.
  As in the run MI0, the lack of substructure is
  due to substantial viscous diffusion
  resulting in rather laminar flows in both cases.
  In the run FI0, a local orthoradial anisotropy can be seen in the magnetic field.
  In both equatorial or radial cuts
  of the magnetic strength (left subplots),
  long orthoradial magnetic filaments are observed,
  as opposed to the corresponding MTI run MI0 that only exhibits
  radially oriented magnetic folds in the equatorial cut.
  Magnetic islands and folds are concomitantly seen
  on the equatorial cut of FI0 because
  magnetic filaments have no preferred orthoradial orientation in average,
  as observed on the corresponding radial cut.
  In the run FI0, however, the dynamo does not operate globally:
  strong magnetic fields are absent in the innermost radial region of the simulation.
  This result is further discussed in \sect{threshold}.
  The overall anisotropic structure described above
  was previously discussed by \citet{skoutnev21a}
  in forced dynamo runs in the Boussinesq approximation at intermediate $\Pm\lesssim16$.
  It was also seen in velocity fields by \citet{mohapatra20}
  for compressible stratified hydrodynamics.
  Our simulation FI0 therefore confirms and extends these results
  to the fully compressible MHD regime and for higher $\Pm=100$.

\subsubsection{\three}

  The runs MB0/MI3, with $\Pm=\nuB/\eta=100$ and $\Pm=\nu/\eta=1$ respectively,
  are systematically illustrated
  on the top centre/right parts of each disk in \fig{multiplevisu}.
  The radial velocity fields (right subplots) in both simulations
  exhibit much more substructure than their counterpart MI0
  with large isotropic viscosity,
  on account of the anisotropic and reduced isotropic viscosities.
  This is true either in the $(r,\vphi)$ equatorial (top subplot)
  or $(\theta,\vphi)$ radial (bottom subplot) cuts.
  A global radial anisotropy remains visible in both cases though.
  As a consequence, the resulting magnetic fields (left subplots) develop
  at smaller scales, with a less folded structure,
  although they remain radially biased.
  Magnetic archipelagos in the radial cuts are harder to identify
  in MB0 and MI3 than in MI0.
  The magnetic fields instead organise in small independent magnetic islands,
  especially in MI3.
  In both MB0 and MI3, the dynamo operates globally.
  This shows that a magneto-thermal dynamo in the presence of Braginskii viscosity is possible,
  which is a new result.
  A direct visual comparison of the magnetic field and the radial velocity field
  in the three runs, MI0, MB0, and MI3,
  clearly shows that MB0 is an intermediate case between MI0 and MI3.
  This is not surprising, as MB0 features exactly one extra ingredient
  --~large anisotropic viscosity~-- with respect to both MI0 and MI3.
  Despite being in an intermediate regime, the run MB0 seems visually closer
  to MI3 than to MI0, in terms of overall structure at least,
  because of the perpendicular cascade.
  This qualitative result is in line with the finding of \citet{st-onge20}
  that an unstratified SSFD featuring (unlimited) Braginskii viscosity 
  resembles an unstratified SSFD with isotropic viscosity at saturation.
  This result is further corroborated by the diagnostics
  presented below in \sect{localstructure}.

\subsubsection{\four}

  The runs FB0/FI3, with $\Pm=\nuB/\eta=100$ and $\Pm=\nu/\eta=1$, respectively,
  are systematically illustrated
  on the bottom centre/right parts of each disk in \fig{multiplevisu}.
  Similarly to their MTI counterparts MB0/MI3 and
  in contrast to their counterpart FI0 with large isotropic viscosity,
  the radial velocity fields (right subplots) feature very fine substructure
  in both the $(r,\vphi)$ equatorial (top subplot) or $(\theta,\vphi)$ radial (bottom subplot) cuts.
  This is again due to the anisotropic and reduced isotropic viscosities used in both cases.
  Magnetic fields (left subplots) also seem to develop at slightly smaller scales
  and with a less folded structure than in FI0,
  although these discrepancies
  are less pronounced than for their MTI counterparts.
  Interestingly, dynamos in the runs FB0 and FI3
  perform better in the innermost region than in FI0.
  We explore the reasons for this behaviour in \sect{threshold}.
  As in the MTI cases, FB0 looks like an intermediate instance
  between FI0 and FI3, despite being visually closer to FI3 than to FI0,
  in terms of overall structure at least.
  This corroborates again a previous result of \citet{st-onge20}.

\subsubsection{\five}

  As described throughout the above analysis,
  a key difference between magneto-thermal and forced stably stratified dynamos
  is the privileged direction of anisotropy.
  In particular, long (in xI0) and short (in xB0/xI3) magnetic filaments
  are preferentially oriented along the gravity direction
  in case the SSFD is driven by magneto-thermal turbulence (in Mxx),
  and on the orthoradial plane
  in case it is excited by forced stably stratified turbulence (in Fxx).
  As a result, magnetic islands are mostly seen in the radial cuts
  and magnetic filaments in the equatorial cuts of the runs Mxx.
  In contrast, both magnetic islands and filaments are visible
  in the equatorial cuts of the runs Fxx,
  while mostly filaments can be seen in the radial cut of these simulations.
  The situation is slightly less clear for the radial velocity fields.
  In case of magneto-thermal turbulence,
  a ubiquitous radial anisotropy is visible in all runs Mxx,
  as expected from the buoyancy physics of the MTI.
  In case of forced stably stratified turbulence, however,
  no clear orthoradial anisotropy is seen.
  Instead, the radial velocity fields seem radially biased in all runs Fxx.
  The culprit for the lack of orthoradial anisotropic structure is the forcing scheme,
  which always features power at large radial scales,
  as described in \app{ou}.
  Nevertheless, as we explain below, our forced simulations exhibit all other
  typical characteristics of stably stratified turbulence,
  including stronger orthoradial flows than radial ones.

\subsection{Growth and saturation}
\label{sec:growth}

  We proceed with the description of the growth and saturation of a dynamo effect
  in the six main simulations --~MI0, MB0, MI3, FI3, FB0, and FI0.
  The time evolution of the volume averaged available potential, kinetic, and magnetic energy densities
  \mbox{--~$\volave{E_A},\, \volave{E_K},\,\mathrm{and}\, \volave{E_M}$~--}
  is shown for all these runs in \fig{timefid}. 
  The radial distributions of the same quantities
  --~$\sphave{E_A},\, \sphave{E_K},\,\mathrm{and}\, \sphave{E_M}$~--
  are illustrated in \fig{radialfid}.
  In addition, \fig{anis} shows the time evolution
  of both the kinetic and magnetic anisotropies
  --~$\delta_K\, \mathrm{and}\, \delta_M$~--
  defined as the ratios of radial to orthoradial energy densities.

\subsubsection{\one}

  The run MI0, with $\Pm=100$, is systematically shown in the top left panels
  of both \fig{timefid}[radialfid] and as solid lines there and in \fig{anis}.
  Looking at the time series of kinetic energy in \fig{timefid},
  we see that the MTI linearly grows and eventually saturates.
  Magneto-thermal turbulence then further drives a SSFD,
  in the kinematic regime first (pink shaded area),
  and up to saturation (green shaded area).
  The growth rate of the dynamo during the kinematic phase
  is $\sigma_\mathrm{MI0} \approx 0.03$.
  When the dynamo finally saturates,
  further growth is inhibited.

  As seen in \fig{timefid} and specifically illustrated in \fig{anis} (in solid blue lines),
  a key feature of this dynamo is the anisotropy
  between the radial and orthoradial contributions
  to the magnetic and kinetic energy densities.
  In the MTI linear and kinematic dynamo phases,
  the velocity and magnetic fields are
  already strongly biased towards the radial component.
  The magnetic field becomes even more anisotropic as
  the dynamo proceeds to the saturation regime;
  so does the kinetic anisotropy, but at a much slower rate.
  Indeed, both radial and orthoradial parts of the kinetic energy
  decrease at similar rates at saturation
  to the benefit of the (mostly radial) magnetic energy when the latter becomes substantial.
  At this stage, the magnetic field self-organises so as to feedback on the flow,
  preventing further growth.

  The radial distributions of the different energy densities shown in \fig{radialfid}
  (top left panel for MI0) are time averaged over the saturation phase.
  In this case, a magneto-thermal SSFD with large isotropic viscosity
  tends to reach a local shell-by-shell equipartition between
  the different contributions to the magnetic and kinetic energy densities.
  This result is new, as \citet{pl22b} only reported subequipartition magnetic field amplitudes
  at saturation in Boussinesq simulations of MTI dynamos at intermediate $\Pm\lesssim10$.
  Equipartition in MI0 only seems to break close to the boundaries,
  where the flow and the magnetic field are somewhat affected by boundary layers.

\subsubsection{\two}

\begin{figure}
\centering
\includegraphics[width=\hsize]{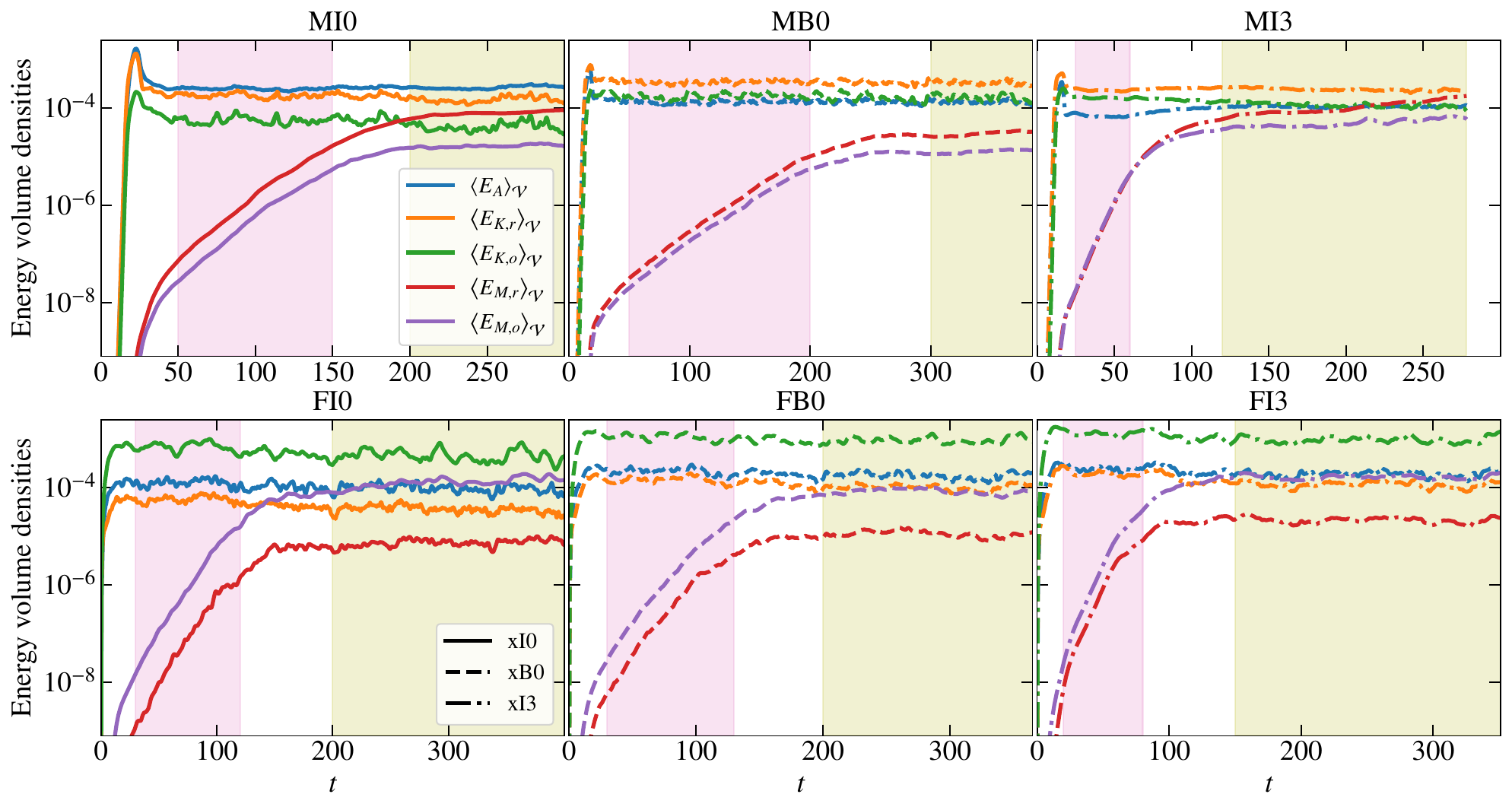}
\caption{
  Time evolution of volume averaged
  magnetic, kinetic, and available potential energy densities
  --~$\volave{E_M},\, \volave{E_K},\,\mathrm{and}\, \volave{E_A}$~--
  in the main simulations, MI0, MB0, MI3, FI3, FB0, and FI0. 
  All quantities are volume averaged in the bulk of the simulation domain,
  excluding the resistive boundary layers shown as black shaded areas in \fig{radialfid}.
  The subscript $\cdot_o$ denotes the sum of the two orthoradial components, $\cdot_\theta + \cdot_\varphi$.
  Top left: MI0.
  Top center: MB0.
  Top right: MI3.
  Bottom right: FI3.
  Bottom center: FB0.
  Bottom left: FI0.
  Solid, dashed, and dash-dotted lines always stand for the runs xI0, xB0, and xI3, respectively.
  The same line style code is used in the following figures and throughout the paper.
  The pink and green shaded areas highlight the kinematic and saturated
  phases of a dynamo.
}
\label{fig:timefid}
\end{figure}

  The run FI0, with $\Pm=100$, is systematically shown in the bottom left panels
  of both \fig{timefid}[radialfid] and as solid lines there and in \fig{anis}.
  Looking at the time series in \fig{timefid},
  we see that stably stratified turbulence drives a SSFD
  from the start of the simulation,
  in the kinematic regime first (pink shaded area)
  and up to saturation (green shaded area).
  The growth rate of the dynamo during the kinematic phase
  is $\sigma_\mathrm{MI0} \approx 0.04$.
  The dynamo eventually reaches saturation,
  at which point further growth is inhibited.

  As seen in \fig{timefid} and better illustrated in \fig{anis} (in solid yellow lines),
  a key feature of this dynamo is the anisotropy
  between the radial and orthoradial contributions
  to the magnetic and kinetic energy densities.
  Already in the kinematic dynamo stage,
  the velocity and magnetic fields are strongly biased towards the orthoradial components.
  The magnetic field becomes even more anisotropic as
  the dynamo proceeds to saturation;
  so does the kinetic anisotropy, but at a much slower rate.
  Both radial and orthoradial parts of the kinetic energy
  decrease at similar rates at saturation 
  to the benefit of the (mostly orthoradial) magnetic energy when the latter becomes substantial.

\begin{figure}
\centering
\includegraphics[width=\hsize]{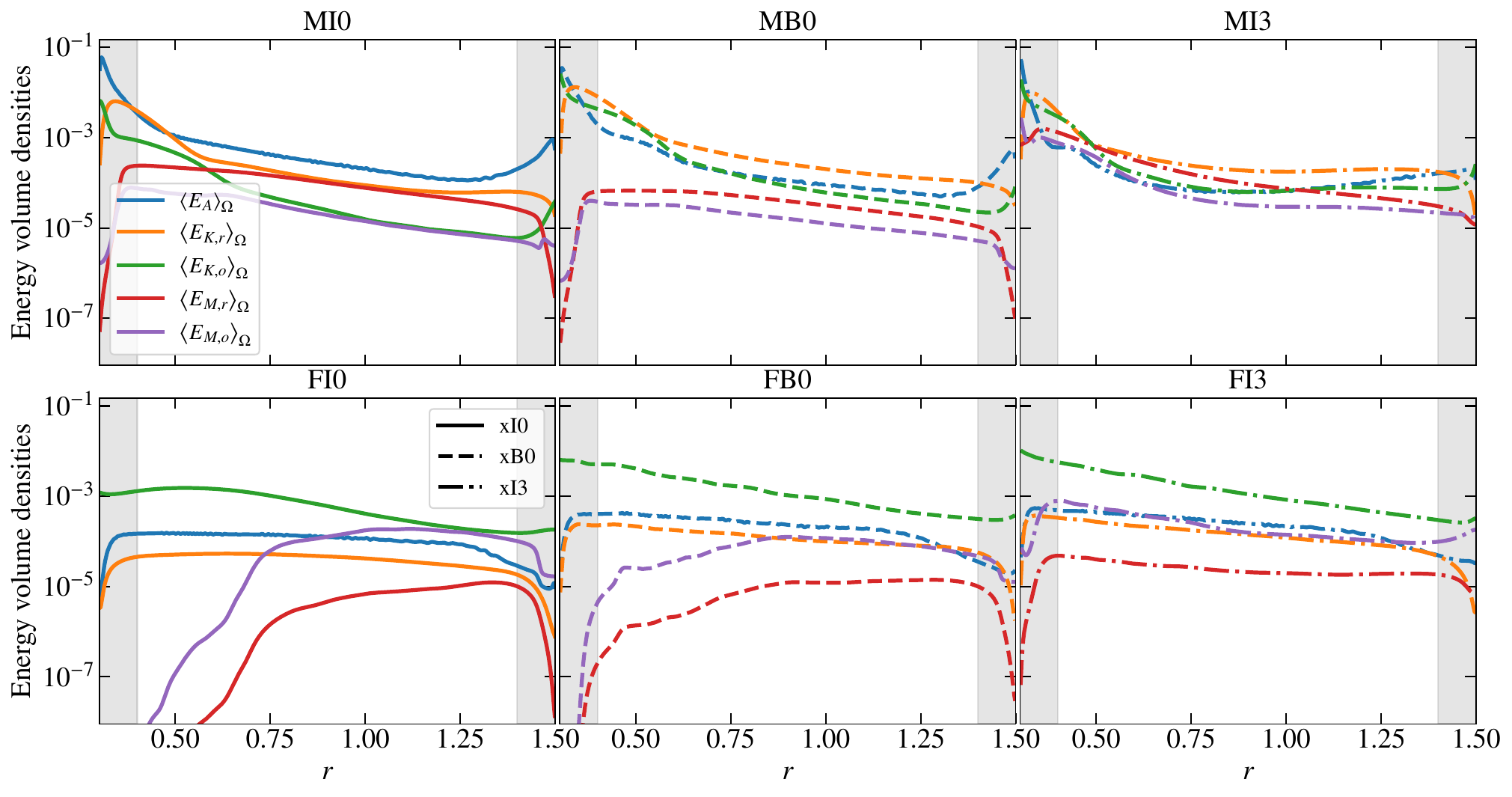}
\caption{
  Radial distribution of spherically averaged magnetic, kinetic, and available potential energy densities
  --~$\sphave{E_M},\, \sphave{E_K},\,\mathrm{and}\, \sphave{E_A}$~--
  at saturation in all the main simulations, MI0, MB0, MI3, FI3, FB0, and FI0. 
  All quantities are time averaged over the saturation phase,
  highlighted as green shaded areas in \fig{timefid}.
  The subscript $\cdot_o$ denotes the sum of the two orthoradial components, $\cdot_\theta + \cdot_\varphi$.
  Top left: MI0.
  Top center: MB0.
  Top right: MI3.
  Bottom right: FI3.
  Bottom center: FB0.
  Bottom left: FI0.
  Solid, dashed, and dash-dotted lines always stand for the runs xI0, xB0, and xI3, respectively.
  The black shaded areas are the resistive boundary layers,
  the simulation zones the most impacted by the magnetic diffusivity profile.
  These regions are excluded from the volume averages plotted in \fig{timefid}.
}
\label{fig:radialfid}
\end{figure}

  The radial distributions of the different energy densities,
  time averaged over the saturation stage,
  are shown in \fig{radialfid} (bottom left panel for FI0).
  A stably stratified SSFD with large isotropic viscosity
  seems unable to operate in volume at $\Pm=100$,
  as opposed to a magneto-thermal dynamo in the same conditions.
  Only in the outermost region of the simulation does a dynamo proceed in FI0,
  with hints of a local quasi-equipartition between
  the different components of the magnetic and kinetic energy densities.
  In the innermost region, however, no equipartition is reached
  as a result of the absence of a dynamo effect there.
  This result is interesting, because two different regimes
  seem to be locally achieved in the same simulation.
  It may help us to assess which of the two criteria proposed by \citet{skoutnev21a}
  is the most relevant for the onset of a stably stratified dynamo
  in the regime of large $\Pm\gtrsim100$,
  which was not probed so far.
  This point is studied in more detail in \sect{threshold}.

\subsubsection{\three}

\begin{figure}
\centering
\includegraphics[width=\hsize]{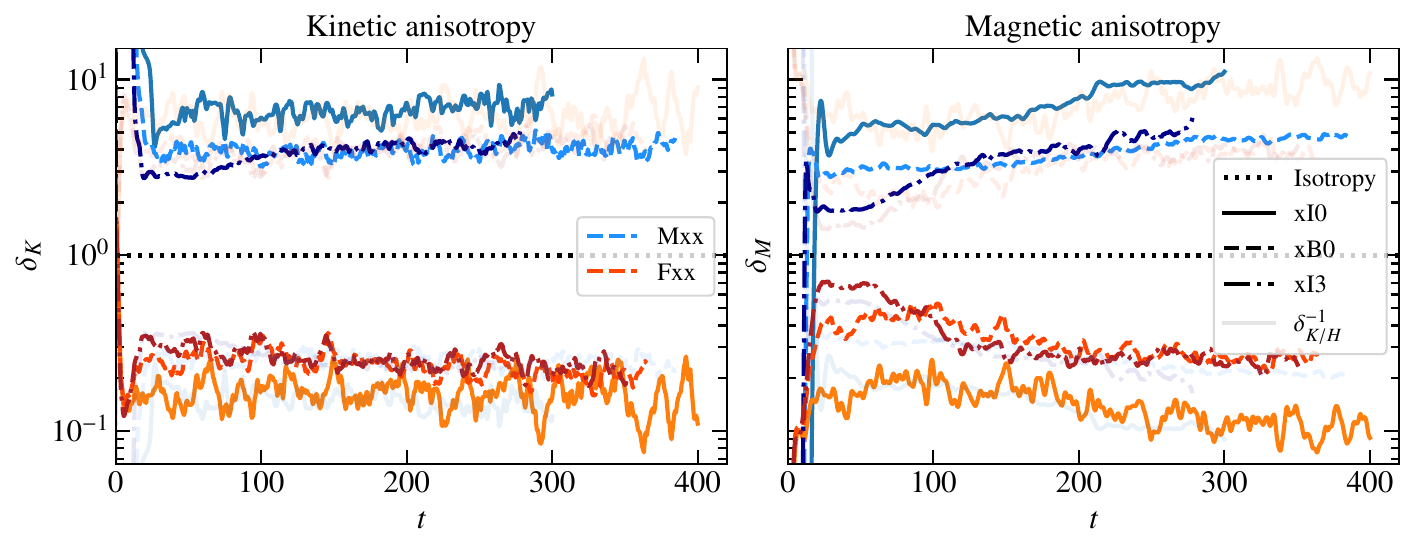}
\caption{
  Time evolution of the anisotropies --~$\delta_K$ and $\delta_M$~--
  in all the main simulations, MI0, MB0, MI3, FI3, FB0, and FI0. 
  The quantities are volume averaged in the bulk of the simulation domain,
  excluding the resistive boundary layers shown as black shaded areas in \fig{radialfid}.
  Left: kinetic anisotropy, $\delta_K = 2\volave{E_{K,r}}/\volave{E_{K,o}}$.
  Right: magnetic anisotropy, $\delta_M = 2\volave{E_{M,r}}/\volave{E_{M,o}}$.
  Blue and red colour tones encode runs
  featuring MTI-driven and stably stratified flows, respectively.
  The very faint background lines are $\delta_{K/M}^{-1}$
  so that the anisotropies of 
  magneto-thermal and stably stratified dynamos can be formally compared.
}
\label{fig:anis}
\end{figure}

  The runs MB0/MI3, with $\Pm=\nuB/\eta=100$ and $\Pm=\nu/\eta=1$, respectively,
  are systematically shown
  in the top centre/right panels of both \fig{timefid}[radialfid] and
  as dashed/dash-dotted lines there and in \fig{anis}.
  Looking at the time series in \fig{timefid},
  the overall phenomenology described above
  for the run MI0 applies to both MB0 and MI3.
  The MTI first linearly grows and eventually saturates.
  Magneto-thermal turbulence then drives a SSFD,
  in the kinematic regime first (pink shaded area),
  and up to saturation (green shaded area).
  One of the main differences between all these runs is the dynamo growth rate in the kinematic stage.
  We have $\sigma_\mathrm{MI3}\approx 0.08 \gtrsim \sigma_\mathrm{MI0} \approx 0.03 \gtrsim \sigma_\mathrm{MB0}\approx 0.02$.
  This ordering is consistent with the expected phenomenology of a turbulent SSFD,
  which is further discussed in \sect{threshold}[discussion].

  Another major difference between the runs MI0, MB0, and MI3, 
  is the saturation levels of the magnetic field.
  The run MB0 has the lowest of all,
  with saturated magnetic amplitudes well below equipartition.
  The situation in the run MI3 is less straightforward.
  The dynamo exits the kinematic regime with a magnetic field below equipartition too;
  although the latter keeps growing at a secular, rather than exponential,
  rate at saturation.
  This dynamo does not seem to reach a proper quasi-stationary state
  by the end of the simulation.
  At the same time, the orthoradial contribution to the kinetic energy decreases at saturation
  to the benefit of the magnetic energy and the APE.
  As a result, the final saturated state in the run MI3
  is characterised by radially dominated, elevator like flows (not shown).
  The decrease of orthoradial kinetic energy and increase of APE at saturation
  in the case of magneto-thermal dynamos
  were already seen in the Boussinesq simulations
  of \citet{pl22b} at intermediate $\Pm~\lesssim~10$.

  In addition, \fig{anis} shows that
  the flows and the fields in the runs MB0 and MI3 exhibit intrinsic radial biases,
  as in MI0.
  In the run MB0, the amplitude of the kinetic anisotropy does not change
  much on average from the kinematic to the saturation stage;
  while the magnetic anisotropy increases.
  In the run MI3, both anisotropies strongly increase
  from the kinematic to the saturation stage,
  as a result of the dynamics pictured above.
  Interestingly, the overall kinetic and magnetic anisotropies at saturation
  in the run MI3 somewhat converge towards those in MB0.
  This is once again reminiscent of a finding from \citet{st-onge20}
  that a large-$\Pm$ SSFD with (unlimited) Braginskii viscosity resembles,
  from the kinematic phase, a classic $\Pm\gtrsim1$ SSFD at saturation.
  In both cases, MB0 and MI3, however, the intrinsic anisotropies are
  much reduced compared to those in the run MI0.
  Altogether, magnetic fields amplified by a magneto-thermal dynamo
  are, in this sense, more isotropic in the presence of large Braginskii viscosity
  (or reduced isotropic viscosity) than with large isotropic viscosity.
  This is an interesting new result regarding ICM dynamos: 
  local anisotropic viscosity alleviates
  the global radial anisotropic nature of magneto-thermal dynamos
  through a non-trivial non-linear interplay
  between gravity, buoyancy, and Braginskii heat and momentum diffusion.
  
  In \fig{radialfid} (top centre/right panel for MB0/MI3), we see 
  that no local shell-by-shell equipartition is reached at saturation in the run MB0;
  while all energy densities seem comparable at most radii in MI3.
  In all cases, MI0 included, the total kinetic energy seems
  to achieve particularly high values in the innermost region of the simulations.
  This might be due to a lack of feedback from magnetic fields on flows there,
  because of the resistive layers that prevent fields
  from growing too close to the boundaries.
  In the run MI3, however, the total magnetic energy is not particularly low
  in the innermost boundary layer.

\subsubsection{\four}

  The runs FB0/FI3, with $\Pm=\nuB/\eta=100$ and $\Pm=\nu/\eta=1$, respectively,
  are systematically shown
  in the bottom centre/right panels of both \fig{timefid}[radialfid] and
  as dashed/dash-dotted lines there and in \fig{anis}.
  Looking at the time series in \fig{timefid},
  the overall phenomenology depicted above for the run FI0 applies to both FB0 and FI3.
  Forced stably stratified turbulence drives a SSFD as from the start of the simulations,
  in the kinematic regime first (pink shaded areas)
  and up to saturation (green shaded areas).
  The dynamo growth rates differ in each run.
  We obtained similar values and ordering as in the case of the MTI,
  $\sigma_\mathrm{FI3}\approx 0.08 \gtrsim \sigma_\mathrm{FI0} \approx 0.04 \gtrsim \sigma_\mathrm{FB0}\approx 0.03$.

  In contrast to their MTI counterparts though,
  all three runs, FI0, FB0, and FI3, seem to saturate
  at roughly similar levels of magnetic field amplitude,
  as seen from the time series in \fig{timefid} at least.
  However, a closer inspection
  of the radial distribution of magnetic fields 
  in \fig{radialfid} (bottom panels) shows that this comparison is misleading,
  because dynamos are not proceeding at all radii in all these simulations.
  Instead, wherever a SSFD is occurring in the runs FB0 and FI0,
  the dynamo in FB0 seems to saturate at slightly lower magnetic field amplitudes,
  especially for the orthoradial contribution, than in FI0.
  In both runs FB0 and FI3 though, the produced fields are quite far from equipartition,
  as opposed to that in FI0, which seems to approach it
  in the outermost region of the simulation. 
  Interestingly though, the flow in the run FB0 is better than that in FI0
  at producing non-vanishing fields in the innermost region of the simulations.
  In contrast, stably stratified turbulence in the run FI3 drives an efficient SSFD 
  everywhere in volume.
  We explore the reasons for these behaviours in \sect{threshold}.
  Once again, FB0 can be thought of as an intermediate case between FI0 and FI3,
  this time in terms of the radial distribution of magnetic energy.

  As with magneto-thermal dynamos, we see in \fig{anis}
  that the kinetic anisotropies in both runs FB0 and FI3 are quite comparable and
  do not evolve much on average, from the kinematic to the saturation phase.
  The magnetic anisotropy in the run FB0 only slightly increases at saturation.
  It strongly increases at saturation in the run FI3
  and eventually converges towards that of FB0 at late times.
  This confirms a result of \citet{st-onge20}, obtained for an unstratified SSFD.
  In both cases, FB0 and FI3, however, these anisotropies are
  much reduced compared to those in the run FI0.
  Altogether, magnetic fields amplified by a stably stratified dynamo
  are, in this sense, more isotropic with large Braginskii viscosity,
  or reduced isotropic viscosity, than with large isotropic viscosity.
  This emergent behaviour is the same as that
  depicted in the case of magneto-thermal dynamos.

  \subsubsection{\five}

  As highlighted throughout the above analysis,
  a critical difference between magneto-thermal
  and forced stably stratified dynamos
  is the anisotropic direction of the driving flows and produced fields.
  More specifically,
  magneto-thermal turbulence produces flows and subsequent magnetic fields
  whose energy is preferentially distributed in the radial components,
  that is $\delta_{K/M}\gtrsim1$.
  In contrast,
  forced stably stratified turbulence generates flows and subsequent magnetic fields
  with energy mostly in the orthoradial components,
  that is $\delta_{K/M}\lesssim1$.
  This structural discrepancy
  between magneto-thermal and forced stably stratified dynamos
  is actually crucial to explain the onset properties of these dynamos,
  as we explore below in \sect{threshold}.
  Nonetheless, with the only major difference
  that the anisotropies in the runs Mxx and Fxx are reversed,
  the overall situation in all these simulations is otherwise very similar.
  In particular, the same formal analysis could be applied:
  flows and fields become even more anisotropic at saturation
  with large isotropic viscosity in the runs xI0,
  Braginskii viscosity tends to reduce these anisotropies in the runs xB0,
  the latter Braginskii dynamos resembles
  classic MHD dynamos at saturation with $\Pm\gtrsim1$ in the runs xI3, etc.
  This point is further illustrated 
  by means of the very faint lines in \fig{anis}.
  They show the time evolution of the quantities $\delta_{K/M}^{-1}$ in all simulations.
  The inverse kinetic and magnetic anisotropies of the respective magneto-thermal dynamos
  map well on their non-inverse counterparts
  of the corresponding stably stratified dynamos,
  and conversely.

\subsection{Spectral dynamics}
\label{sec:spectra}
  In this part, we quantify more precisely the global geometrical properties
  seen in all the main simulations,
  MI0, MB0, MI3, FI3, FB0, and FI0.
  In \fig{specdyn}, we look at the spectral densities of magnetic, kinetic, and available potential energy,
  and we characterise the different relevant scales of the flows at saturation in these runs.

\subsubsection{Magneto-thermal dynamo spectra}

\begin{figure}
\centering
\includegraphics[width=\hsize]{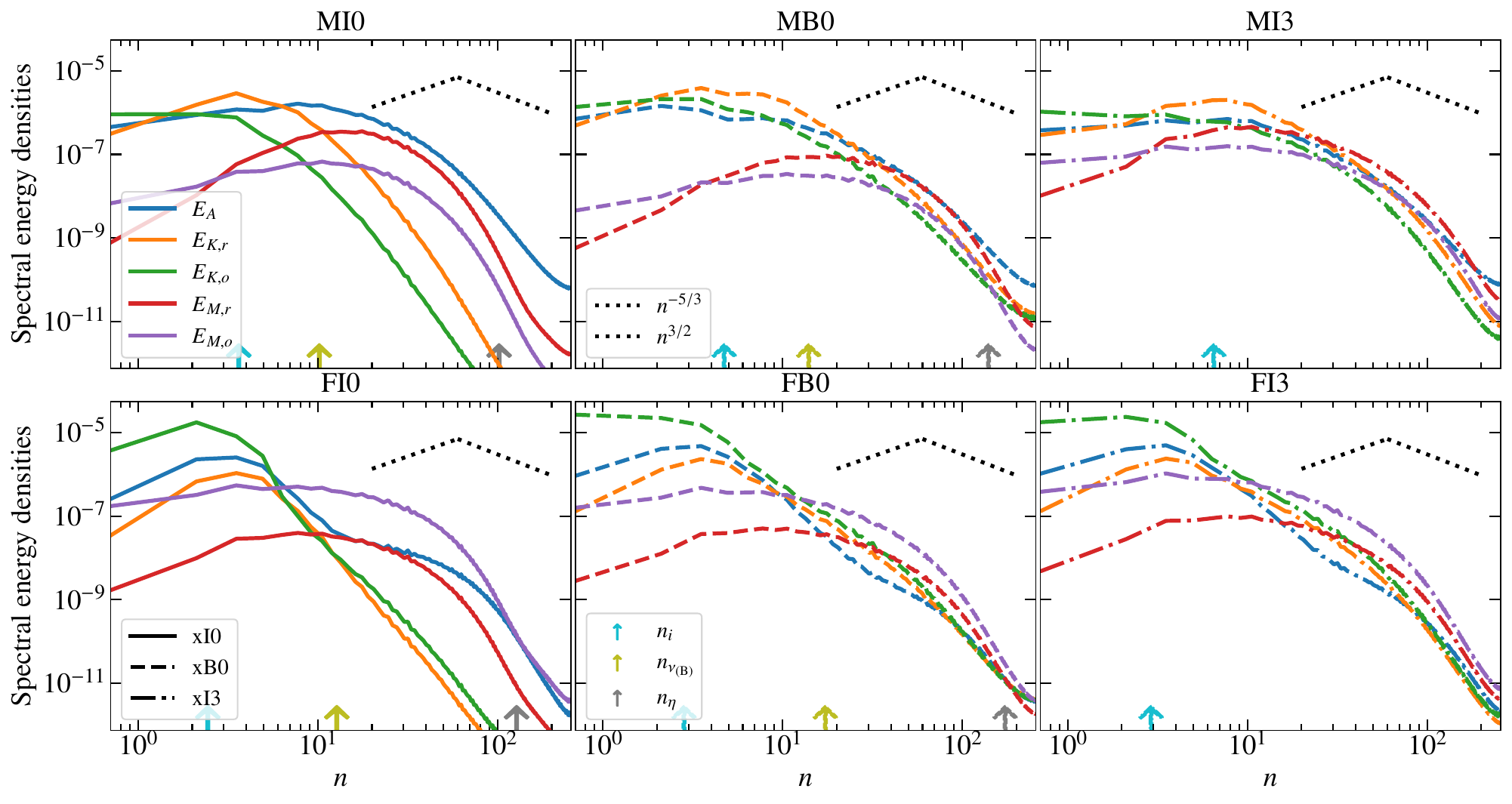}
\caption{
  Spectral densities of magnetic, kinetic, and available potential energy
  --~$E_M,\, E_K,\,\mathrm{and}\, E_A$~--
  in all the main simulations, MI0, MB0, MI3, FI3, FB0, and FI0. 
  All quantities are time averaged over the saturation phase,
  highlighted as green shaded areas in \fig{timefid}.
  They are space averaged along the radial coordinate
  in the bulk of the simulation domain too,
  excluding the resistive boundary layers shown as black shaded areas in \fig{radialfid}.
  The subscript $\cdot_o$ denotes the sum of the two orthoradial components, $\cdot_\theta + \cdot_\varphi$.
  Top left: MI0.
  Top center: MB0.
  Top right: MI3.
  Bottom right: FI3.
  Bottom center: FB0.
  Bottom left: FI0.
  Solid, dashed, and dash-dotted lines always stand for the runs xI0, xB0, and xI3, respectively.
  We also plot arrows that indicate the theoretical integral, viscous, and resistive orders
  --~$n_i,\ n_{\nu_{\left(\mathrm{B}\right)}},$ and $n_\eta$~-- respectively.
  Dotted black lines are guides for the eyes.
  They represent expected scalings for a Kolmogorov kinetic spectrum, $n^{-5/3}$,
  and for a Kazantsev magnetic spectrum, $n^{3/2}$.
}
\label{fig:specdyn}
\end{figure}

  We compare the different spectral energy densities at saturation
  in simulations of a magneto-thermal dynamo (top row in \fig{specdyn}).
  In MI0 (left subplot), the kinetic energy spectra are very steep,
  as a result of the large isotropic viscosity used in this run.
  This reflects the lack of substructure in the corresponding radial velocity field,
  as discussed in \sect{visual} and seen in \fig{multiplevisu}.
  The spectral density of APE appears to outcompete all others at most scales.
  Interestingly, the magnetic energy spectra
  are much larger than those of kinetic energy at small scales
  but much smaller at large scales.
  Therefore, a magneto-thermal dynamo does not seem to saturate
  at local scale-by-scale equipartition between magnetic and kinetic energies in Fourier space,
  at least not in the presence of large isotropic viscosity.
  Besides, these spectra show, once again, that such a MTI dynamo 
  is highly anisotropic in the direction of gravity.
  The radial contributions to the kinetic and magnetic spectra are
  larger than their orthoradial contributions, at most scales.

  In contrast, the kinetic energy spectra in the simulations MB0/MI3
  (centre/right subplots)
  are less steep than in MI0,
  as a result of Braginskii viscosity that enables a perpendicular cascade
  and reduced isotropic viscosity, respectively.
  This analysis is consistent with the previous visual inspection
  of the radial velocity fields in these runs, seen in \fig{multiplevisu},
  which feature much more substructure than in MI0.
  The kinetic spectra are closer to a Kolmogorov scaling in MB0 and MI3 than in MI0,
  although not yet as flat.
  Of course, the latter phenomenology is not expected to hold
  for either run because of the low associated Reynolds numbers,
  listed in \tab{results},
  although $\Rey_\perp\sim300$ for MB0 and $\Rey\sim300$ for MI3.
  In fact, another major reason why Kolmogorov turbulence does not hold
  is intrinsically different physics due to magneto-thermal dynamos:
  the energy injection range is very broad band and
  the magnetic field feedbacks on the flow at saturation.
  The spectral densities of magnetic energy are roughly consistent
  with a Kazantsev scaling at large scales in all simulations, MI0 included.
  Although it is difficult to speak about a local scale-by-scale equipartition
  because of the folded structure of magnetic fields,
  magnetic and kinetic energy spectra seem closer to each other
  at saturation in the runs MB0 and MI3 than in MI0, at least at small scales.
  They are also much less anisotropic in the radial direction of gravity than in MI0,
  as previously discussed in \sect{growth}.

  We note that the resistive scale, $n_\eta = n_{\nu_\pB} \Pm^{1/2}$, seems
  to be overestimated in all cases (grey arrows).
  In particular, the estimated viscous and resistive scales in MI3 are
  $n_\nu=n_\eta\approx450$, which is outside the range of orders, $n$, shown in \fig{specdyn}.
  In MI0 and MB0, the true resistive scales look visually, from the peaks of the magnetic spectra,
  closer to $n_{\nu_{\left(\mathrm{B}\right)}}$ (green arrows) than to $n_\eta$.
  The estimated viscous and resistive scales are indeed not completely
  representative of our flows because they are inferred
  from the Kolmogorov phenomenology
  that is not valid in practice.
  The scale separation between the latter, $\Pm^{1/2}=10$ in both MI0 and MB0,
  might also be an overestimation in a regime that is not fully asymptotic in $\Pm\gg1$.
  We finally note that, when Braginskii viscosity is included,
  it is not clear how to define the viscous scale
  because there might be two of them, $n_{\nuB}$ and $n_{\nu_\perp}$.
  This applies to the resistive scale too,
  because there are two magnetic Prandtl numbers, $\Pm$ and $\Pm_\perp$.
  At any rate, the integral length scale, $\ell_i$,
  can be unambiguously measured and used to estimate key dimensionless numbers
  like $\Rey,\ \Rm,\ \Rb,\ \mathrm{and}\ \Rbm$.
  These quantities are all listed in \tab{results}.
  They are instrumental, in \sect{threshold}, to study the onset thresholds for dynamos,
  especially in the VASF regime.

\begin{table}
\caption{
  Results of the simulations of magneto-thermal and stably stratified dynamos.
  First column: simulation name.
  Second column: Reynolds number.
  Third column: magnetic Reynolds number.
  Fourth column: buoyancy Reynolds number.
  Fifth column: magnetic buoyancy Reynolds number.
  Sixth column: Froude number.
  Seventh column: integral length.
  Eighth column: viscous length.
  Ninth column: resistive length.
  Tenth column: dynamo growth rate in the kinematic stage.
  Eleventh column: did the simulation reach saturation?
  For runs labelled xBx with Braginskii viscosity,
  the perpendicular Reynolds number, $\Rey_\perp=\Rey\left(\PrB/\Pr\right)$,
  and the perpendicular viscous length scale, $\ell_\perp = \ell_{\nuB} \left(\Rey/\Rey_\perp\right)^{3/4}$,
  can be further computed.
}
\centering
\begin{tabular}{ccccccccccc}
\hline
Name & $\Rey$ & $\Rm$ & $\Rb$ & $\Rbm$ & $\Fr$ & $\ell_i$ & $\ell_{\nu_{\left(\mathrm{B}\right)}}$ & $\ell_\eta$ & $\sigma$ & saturation \\
\hline
\multicolumn{11}{c}{\textbf{MI}x, \textbf{M}agneto-thermal dynamos with \textbf{I}sotropic viscosity}\\
\textbf{MI0}   & \num{2.58} & \num{258} & \num{0.0137} & \num{1.37} & \num{0.0727} & \num{0.39} & \num{0.19} & \num{0.019} & \num{0.027} & yes \\
MI1   & \num{4.6} & \num{46} & \num{0.0683} & \num{0.683} & \num{0.122} & \num{0.41} & \num{0.13} & \num{0.041} & \num{0.0059} & yes \\
MI2   & \num{7.42} & \num{7.42} & \num{0.153} & \num{0.153} & \num{0.144} & \num{0.48} & \num{0.11} & \num{0.11} & \num{-0.054} & / \\
\textbf{MI3}   & \num{283} & \num{283} & \num{20.8} & \num{20.8} & \num{0.271} & \num{0.22} & \num{0.0031} & \num{0.0031} & \num{0.079} & yes \\
\multicolumn{11}{c}{\textbf{FI}x, \textbf{F}orced stably stratified dynamos with \textbf{I}sotropic viscosity}\\
\textbf{FI0}   & \num{7.73} & \num{773} & \num{0.0771} & \num{7.71} & \num{0.0999} & \num{0.58} & \num{0.12} & \num{0.012} & \num{0.038} & yes \\
FI1   & \num{10.2} & \num{102} & \num{0.177} & \num{1.77} & \num{0.132} & \num{0.58} & \num{0.1} & \num{0.032} & \num{0.02} & no \\
FI2   & \num{10.1} & \num{10.1} & \num{0.182} & \num{0.182} & \num{0.134} & \num{0.58} & \num{0.1} & \num{0.1} & \num{0.000} & / \\
\textbf{FI3}   & \num{943} & \num{943} & \num{28.4} & \num{28.4} & \num{0.174} & \num{0.49} & \num{0.0029} & \num{0.0029} & \num{0.076} & yes \\
\textbf{FI4}   & \num{7.01} & \num{7.01e+03} & \num{0.0551} & \num{55.1} & \num{0.0887} & \num{0.59} & \num{0.14} & \num{0.0043} & \num{0.067} & yes \\
\multicolumn{11}{c}{\textbf{MB}x, \textbf{M}agneto-thermal dynamos with \textbf{B}raginskii viscosity}\\
\textbf{MB0}   & \num{3.2} & \num{320} & \num{0.0741} & \num{7.41} & \num{0.152} & \num{0.3} & \num{0.12} & \num{0.012} & \num{0.019} & yes \\
MB1   & \num{4.05} & \num{40.5} & \num{0.226} & \num{2.26} & \num{0.236} & \num{0.27} & \num{0.095} & \num{0.03} & \num{-0.026} & / \\
\multicolumn{11}{c}{\textbf{FB}x, \textbf{F}orced stably stratified dynamos with \textbf{B}raginskii viscosity}\\
\textbf{FB0}   & \num{9.64} & \num{964} & \num{0.271} & \num{27.1} & \num{0.168} & \num{0.5} & \num{0.091} & \num{0.0091} & \num{0.031} & yes \\
FB1   & \num{10.8} & \num{108} & \num{0.357} & \num{3.57} & \num{0.182} & \num{0.51} & \num{0.086} & \num{0.027} & \num{0.011} & no \\
\multicolumn{11}{c}{\textbf{m}xx, \textbf{m}agneto-thermal dynamos with smaller Braginskii conductivity}\\
\textbf{mI0}   & \num{3.26} & \num{1.63e+03} & \num{0.0212} & \num{10.6} & \num{0.0807} & \num{0.19} & \num{0.079} & \num{0.0035} & \num{0.094} & yes \\
mI1   & \num{8.34} & \num{83.4} & \num{0.0568} & \num{0.568} & \num{0.0826} & \num{0.3} & \num{0.061} & \num{0.019} & \num{0.023} & yes \\
mI3   & \num{64.5} & \num{64.5} & \num{2.28} & \num{2.28} & \num{0.188} & \num{0.18} & \num{0.0077} & \num{0.0077} & \num{0.026} & yes \\
mB1   & \num{8.72} & \num{87.2} & \num{0.144} & \num{1.44} & \num{0.128} & \num{0.25} & \num{0.048} & \num{0.015} & \num{0.011} & yes \\
\multicolumn{11}{c}{xx\textbf{S}, dynamos with \textbf{S}pitzer diffusivity profile}\\
MIS   & \num{1.32} & \num{132} & \num{0.0143} & \num{1.43} & \num{0.104} & \num{0.41} & \num{0.33} & \num{0.033} & \num{0.027} & yes \\
MBS   & \num{1.64} & \num{164} & \num{0.0832} & \num{8.32} & \num{0.225} & \num{0.3} & \num{0.21} & \num{0.021} & \num{0.02} & no \\
FIS   & \num{3.34} & \num{334} & \num{0.0237} & \num{2.37} & \num{0.0842} & \num{0.6} & \num{0.24} & \num{0.024} & \num{0.027} & yes \\
FBS   & \num{5.16} & \num{516} & \num{0.149} & \num{14.9} & \num{0.17} & \num{0.51} & \num{0.15} & \num{0.015} & \num{0.014} & yes \\

\hline
\end{tabular}
\label{tab:results}
\end{table}

\subsubsection{Forced stably stratified dynamo spectra}

  We focus on the different spectral energy densities at saturation
  in simulations of a forced stably stratified dynamo (bottom row in \fig{specdyn}).
  In FI0 (left subplot), the kinetic energy spectra are very steep,
  similarly to MI0, as also illustrated by the lack of substructure
  on the corresponding subplots in \fig{multiplevisu}.
  These spectra show that
  stably stratified flows with large isotropic viscosity are only anisotropic at large scales,
  since the radial and orthoradial contributions to the kinetic energy spectra are
  quite similar outside the range of forced scales.
  This holds true for the other runs, FB0 and FI3, discussed below.
  In FI0, the magnetic energy spectra are again
  much larger than those of kinetic energy at small scales
  but smaller at large scales.
  Therefore, a stably stratified dynamo does not seem to saturate
  at local scale-by-scale equipartition
  between magnetic and kinetic energies in Fourier space either,
  at least not in the presence of large isotropic viscosity.
  Besides, the produced magnetic fields are highly anisotropic at all scales,
  being biased towards the orthoradial directions,
  opposite to the MTI case.
  In particular, the APE spectrum in FI0 seems very steep at intermediate scales
  while it gets re-energised at smaller scales.
  This shape is usually typical of a non-local energy transfer in Fourier space.
  We speculate that
  the culprit for this non-local process might be the magnetic field,
  in the form of a Joule heating that partly injects APE
  at the scales at which Ohmic dissipation preferentially occurs.

  The kinetic energy spectra in the simulations FB0/FI3
  (centre/right subplots)
  are less steep than in FI0.
  This is consistent with the previous visual inspection
  of the radial velocity fields in these runs, in \fig{multiplevisu},
  which feature much more substructure than in FI0.
  The kinetic spectra are closer to a Kolmogorov scaling
  in the runs FB0 and FI3 than in FI0.
  As for the magnetic energy, the radial spectral densities are roughly consistent
  with a Kazantsev scaling at large scales in all simulations, FI0 included.
  The orthoradial contributions are less so,
  perhaps because of the weak initial large-scale azimuthal field
  that has a persistent net-flux.
  Although the same concern as that
  raised for their magneto-thermal counterparts applies,
  magnetic and kinetic energy spectra seem closer to a local scale-by-scale equipartition
  at saturation in the runs FB0 and FI3 than in FI0, at least at small scales.
  The magnetic spectra are also much less anisotropic
  in the radial direction of gravity than in FI0,
  especially at small scales.
  As a result of more developed turbulence,
  the energy bumps, attributed to Joule heating,
  are less pronounced in the simulations FB0 and FI3 than in FI0,
  although they are still visible in the APE spectra.
  Again, the resistive scale, $n_\eta$, is overestimated in all simulations (grey arrows).
  In FI0 and FB0,
  the true resistive scales look visually
  closer to $n_{\nu_{\left(\mathrm{B}\right)}}$ (green arrows) than to $n_\eta$.
  The unrepresentative viscous and resistive scales
  in FI3 are $n_\nu=n_\eta\approx490$,
  which is also outside the range of orders, $n$, shown in \fig{specdyn}.
  We know from the measurement of their injection lengths that
  the flows in the runs FI0 and FB0 stand in the VASF regime,
  that is $\Rb<1$, as listed in \tab{results}.

\subsubsection{Comparison of magneto-thermal and forced stably stratified dynamo spectra}

  As explained above, a major discrepancy between
  magneto-thermal and forced stably stratified dynamos
  is the overall anisotropy of their spectra.
  Magneto-thermal spectra of kinetic and magnetic energies
  are systematically biased towards the radial contribution;
  while the orthoradial components are instead favoured by stably stratified dynamos.
  Another key difference between the runs Fxx and Mxx
  is the shape of the APE spectra.
  The latter are always much more developed in the run Mxx than in Fxx,
  as a result of the unstable buoyant dynamics of the MTI.
  Otherwise,
  the overall situation is once again formally very similar in both cases:
  all spectra are much less anisotropic in the presence of Braginskii viscosity
  in the runs xB0, or reduced isotropic viscosity in xI3, 
  than with large isotropic viscosity in xI0,
  the scale estimates are not particularly representative of the true scales, etc.

\subsection{High-resolution frontier simulations at very large $Pm$}
\label{sec:extra}

\begin{figure}
\centering
\includegraphics[width=\hsize]{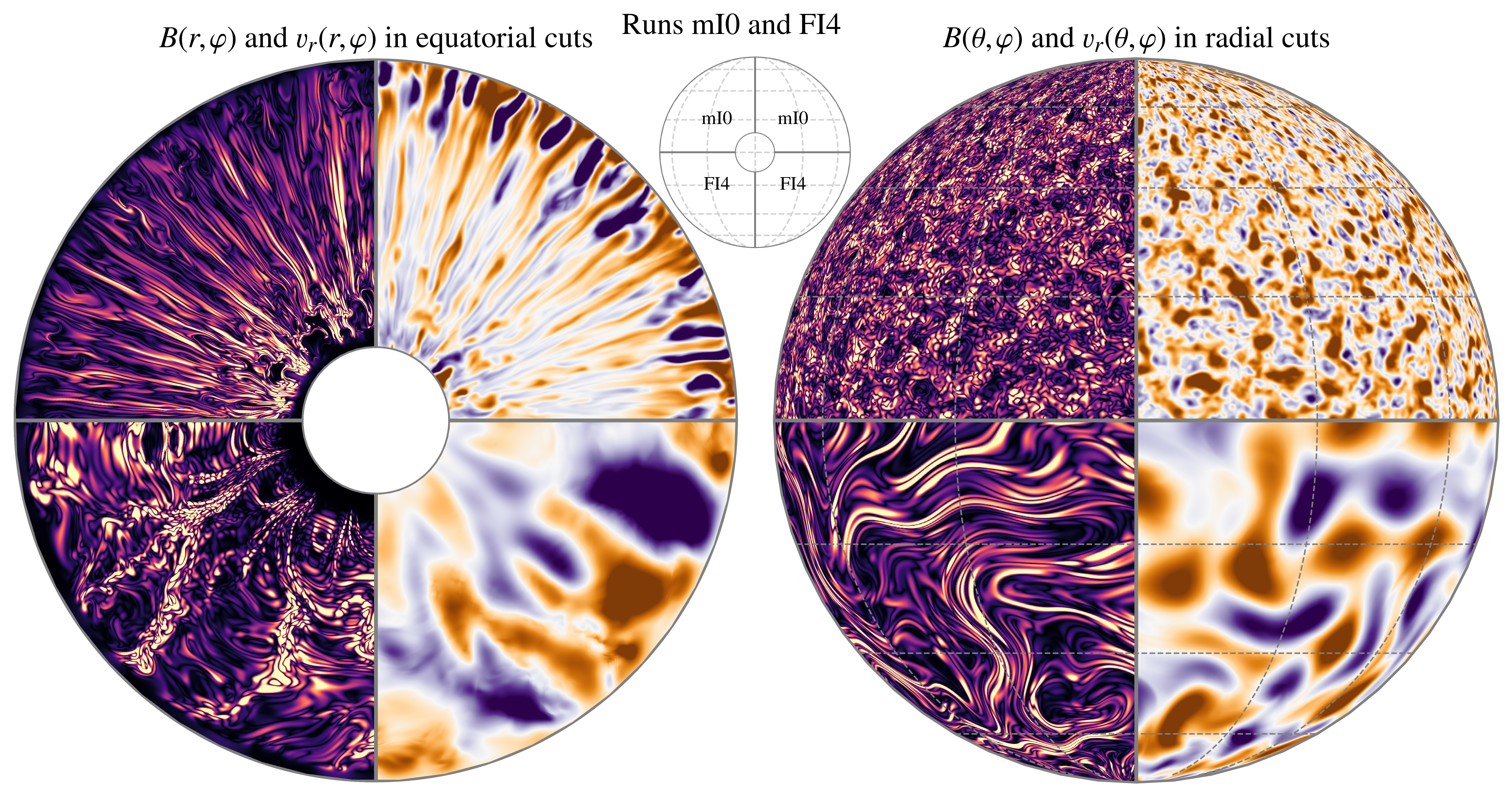}
\caption{
  Multiple visualisations of the magnetic strength and radial velocity
  at saturation in the simulations mI0 and FI4
  with respectively $\Pm=500$ and $1000$ and a resolution of $1024^3$.
  Left: cuts in the equatorial plane, $\left(r,\vphi\right)$, at $\theta=\pi/2$.
  Right: cuts in the radial plane, $\left(\theta,\vphi\right)$, at $r=0.9$.
  Middle: summary of how each subplot is divided into four parts.
  Top: mI0.
  Bottom: FI4.
  Left: $B$.
  Right: $\vv_r$.
  The colourmaps are adjusted to each specific subsubplot.
}
\label{fig:largepmvisu}
\end{figure}

\begin{figure}
\centering
\includegraphics[width=0.9\hsize]{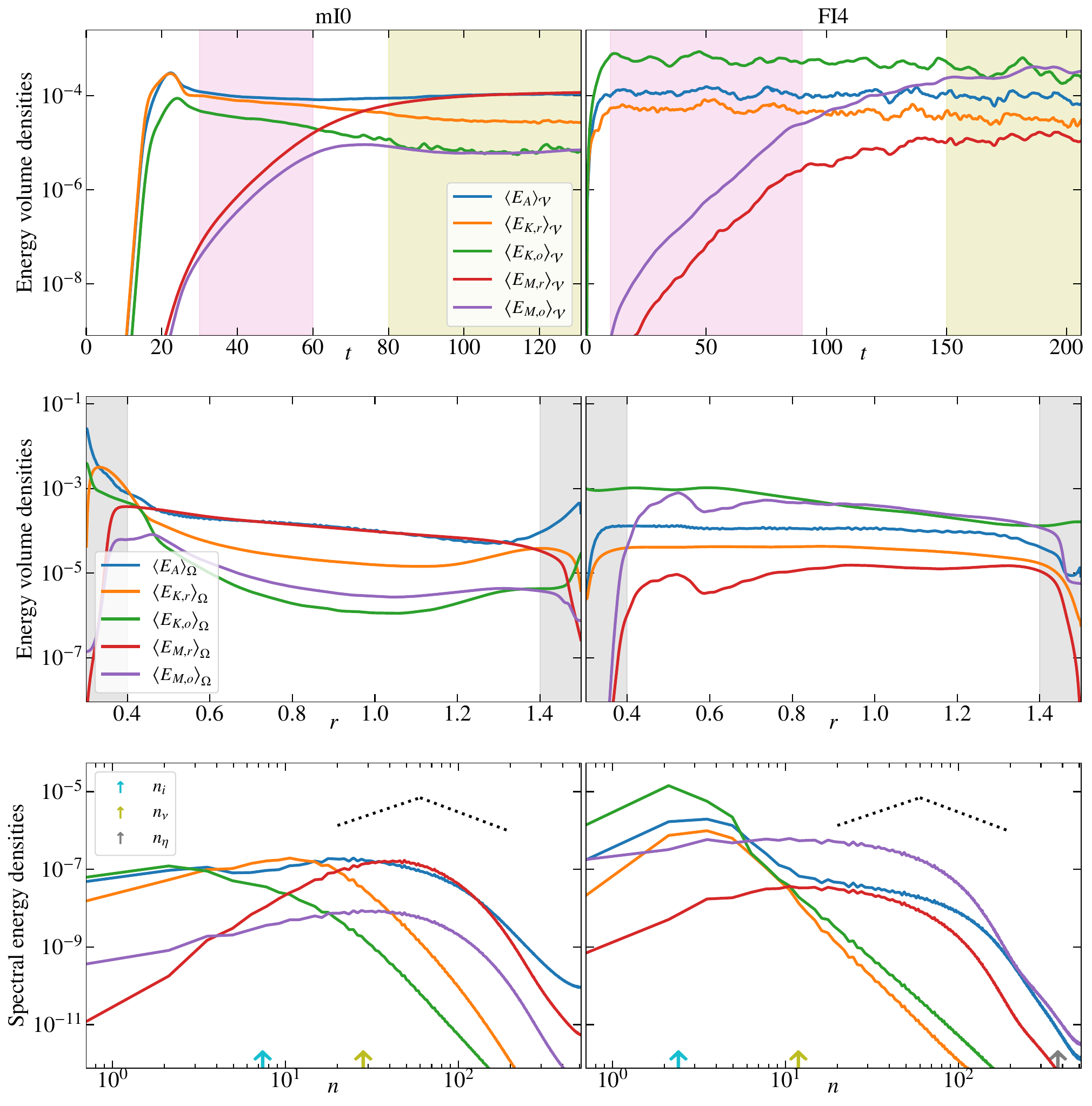}
\caption{
  Temporal, radial, and spectral diagnostics of
  magnetic, kinetic, and available potential energy densities
  --~$E_M,\, E_K,\,\mathrm{and}\, E_A$~--
  in the high-resolution simulations at $1024^3$.
  Left: mI0.
  Right FI4.
  Top: Time evolution of the volume averaged energies.
  All quantities are averaged in the bulk of the simulation domain,
  excluding the resistive boundary layers shown
  as black shaded areas in the middle panels.
  The subscript $\cdot_o$ denotes the sum of the two orthoradial components, $\cdot_\theta + \cdot_\varphi$.
  Middle: radial distribution of the spherically averaged energies.
  All quantities are time averaged over the saturation phase,
  highlighted as green shaded areas in the top panels.
  Bottom: energy spectra.
  They are time averaged over the saturation phase,
  and along the radial coordinate in the bulk of the simulation domain too,
  excluding the resistive boundary layers.
  We also plot arrows that indicate the theoretical integral, viscous, and resistive orders
  --~$n_i$, $n_{\nu}$, and $n_\eta$~-- respectively.
  Dotted black lines are guides for the eyes.
  They represent expected scalings for a Kolmogorov kinetic spectrum, $n^{-5/3}$,
  and for a Kazantsev magnetic spectrum, $n^{3/2}$.
}
\label{fig:alllargepm}
\end{figure}

  We finally present our highest resolution simulations,
  mI0 and FI4, both at $1024^4$,
  in the regime of very large $\Pm=500$ and $1000$, respectively.
  The main purpose of these runs is to study
  the onset of magneto-thermal and forced stably stratified dynamos
  with very low magnetic diffusivity in \sect{threshold}.
  Before that, we find it useful to fully document
  the physical properties of flows and fields
  in these two unique frontier simulations,
  by running visual, temporal, radial, and spectral analyses.
  We show, in \fig{largepmvisu},
  both the radial velocity and magnetic fields in the runs mI0 and FI4.
  The time evolution, radial distribution, and spectra of
  magnetic, kinetic, and available potential energy in both simulations
  are illustrated in \fig{alllargepm}, with mI0/FI4 on the left/right subplots.

\subsubsection{\one}

  We investigate the magneto-thermal dynamo
  with the lowest magnetic diffusivity, mI0.
  The simulation has
  $\kappaeff=0.075$, $\Pr=0.01$, and $\Pm=500$, with isotropic viscosity only.
  We stress that the effective thermal conductivity in the run mI0
  is five times smaller than in MI0 (and other Mxx).
  As a result \citep{kempf24,kempf25},
  the typical length scale of the spatial structures at MTI saturation
  in the run mI0 (top half in each disk of \fig{largepmvisu})
  is slightly smaller than that seen for MI0
  in the corresponding subsubplots of \fig{multiplevisu}.
  The same is true for the total kinetic energy of the flow,
  as the latter scales as the thermal diffusivity.
  The radial velocity and magnetic fields are both much more
  elongated and anisotropic along the gravity direction in the run mI0
  than in any other MTI simulation presented so far.
  The magnetic folds are particularly long
  and extend over the outer half of the domain.

  Looking at the energy temporal evolution in mI0
  in the top left panel of \fig{alllargepm},
  we see that both parts (radial and orthoradial) of the kinetic energy
  strongly decrease from the kinematic phase of the dynamo
  and throughout its transition to saturation.
  This decrease in kinetic energy strongly benefits to the radial magnetic energy,
  which reaches equipartition with APE, at higher levels than any other energy component.
  Interestingly, the orthoradial magnetic energy slightly decreases at saturation
  after an exponential growth during the kinematic stage.
  The overall energy distribution can be seen with the spherical averages
  in the middle left panel of \fig{alllargepm}.
  Except for the radial magnetic energy and the APE that are at equipartition,
  all other energies look depleted in the volume of the solution region.

  The dynamo in the run mI0 is quite fast with $\sigma_\mathrm{mI0}\approx0.09$.
  It is also global, as it proceeds everywhere in volume,
  and it reaches super-equipartition at saturation.
  This state, illustrated in \fig{largepmvisu}, is reminiscent
  of the elevator-like structure previously seen by \citet{pl22b}
  in their 3D MTI run that started in the strong field limit.
  A slightly different saturation mechanism,
  characterised by strong radial magnetic fields and elevator flows,
  therefore seems possible for a magneto-thermal dynamo
  with large isotropic viscosity and very small resistivity.
  In this case, magneto-thermal turbulence is self-consistently brought
  in the strong field limit.

  The spectral energy densities are shown in the bottom left panel of \fig{alllargepm}.
  The kinetic and magnetic spectra are very anisotropic,
  with energy being mostly distributed to the radial components.
  Again, the radial magnetic energy and the APE dominate all other energies,
  especially at intermediate and small scales.
  We see that the injection length is indeed at smaller scales
  than in all other MTI runs.
  The theoretically estimated resistive scale is
  $n_\eta = n_{\nu} \Pm^{1/2}\approx630$,
  slightly outside the range of orders, $n$, shown here.
  It is thus not completely representative of the true resistive scale.

\subsubsection{\two}

  We describe the forced stably stratified dynamo
  with the lowest magnetic diffusivity, FI4.
  The simulation has $\kappaeff=3.8\times10^{-3}$, $\Pr=1$, and $\Pm=1000$,
  with isotropic viscosity only.
  It is illustrated on the bottom half of each disk in \fig{largepmvisu}.
  While the radial velocity field (bottom right) looks quite similar
  to that in the run FI0 in the corresponding subsubplots of \fig{multiplevisu},
  the magnetic field amplitude (bottom left) has a much finer granularity.
  In the equatorial cut (left), it clearly self-organises
  into radial columns of magnetic islands and folds
  separated by columns of low-amplitude fields in-between.
  In the radial cut (right), we observe 
  very elongated magnetic folds,
  which almost exclusively seat in this plane.

  In \fig{alllargepm}, the time evolution of the different energy densities
  in FI4 is shown in the top right panel.
  Similarly to FI0, we see that the dynamo is anisotropic
  from the kinematic stage and even more so at saturation.
  It growths quite fast with $\sigma_\mathrm{FI4}\approx0.07$.
  The radial energy distributions are illustrated
  in the middle right panel of \fig{alllargepm}.
  Interestingly, the magnetic field energy tends to reach equipartition
  with the kinetic energy on a local shell-by-shell basis,
  especially for the orthoradial contributions.
  The dynamo therefore proceeds globally, as opposed to the run FI0.
  We explore the reasons for this major difference in \sect{threshold}.

  The spectral energy densities are shown in the bottom right panel of \fig{alllargepm}.
  As in the MTI case, they are very anisotropic,
  but this time with most energy in the orthoradial parts.
  The APE bump at intermediate scales is even more substantial than in the run FI0.
  This further confirms our previous interpretation that
  magnetic fields are responsible of a non-local energy transfer through Ohmic heating,
  as the spectral range of the APE bump directly depends on the magnetic diffusivity.
  These spectra show that the run FI4 is decently resolved,
  although we can see a little grid-scale jitter
  in the corresponding equatorial cuts in \fig{largepmvisu}.

\section{Onset thresholds of magneto-thermal and stably stratified dynamos}
\label{sec:threshold}

  Although the eight simulations presented so far
  all feature a dynamo --~in their outermost regions at least~--
  it needs not be the case in all generality, for all flows
  and, most importantly, perhaps not even in the ICM.
  Here, we focus on characterising the onset thresholds of a SSFD
  in the stratified dilute ICM by means of all the runs listed in \tab{sim}.
  We first look, in \sect{onset}, at several possible criteria for the onset of an ICM dynamo.
  We then summarise our results, in \sect{parameterspace},
  by means of the $\Rey-\Rm$ and $\Rb-\Pm$ parameter spaces.
  The latter was previously introduced by \citet{skoutnev21a}
  for the study of a SSFD driven by forced stably stratified flows.

\subsection{Criticality criteria for magneto-thermal and stably stratified dynamos}
\label{sec:onset}

  We start by examining the correlation between different onset criteria
  and the magnetic to kinetic energy ratio at saturation in the eight runs,
  MI0, MB0, MI3, FI3, FB0, FI0, mI0, and FI4.
  The investigated criteria are
  $\Rm\gtrsim\Rmc=35$, $\Rbm\gtrsim\Rbmc=3$, and $\Rb\gtrsim\Rbc=0.1$.
  They were previously proposed by \citet[PL]{pl22b} and \citet[SSB]{skoutnev21a}
  for magneto-thermal and forced stably stratified dynamos.
  Distances from criticality and the ratio of magnetic to kinetic energy
  are shown in \fig{criticality} for the eight simulations.

\subsubsection{Magneto-thermal dynamos}

  The runs MI0 and mI0 are systematically shown as solid and dotted blueish lines in all subplots.
  For MI0, we see that $\Rm\gtrsim\Rmc$ (top left)
  $\Rb\lesssim\Rbc$ (top right), $\Rbm\lesssim\Rbmc$ (bottom left),
  and $E_M\approx E_K$ (bottom right), at almost all radii in the solution domain;
  while for mI0, $\Rm\gg\Rmc$, $\Rb\lesssim\Rbc$, $\Rbm\gtrsim\Rbmc$, and $E_M\gtrsim E_K$.
  This shows that the onset criteria proposed by \citet{skoutnev21a}
  do not apply to MTI dynamos in the presence of large isotropic viscosity.
  Indeed, unlike a stably stratified dynamo,
  a magneto-thermal dynamo is intrinsically three-dimensional
  and radially biased, on account of the unstable buoyant nature of the MTI.
  In contrast, stably stratified flows can be efficiently two-dimensionalised \citep{mohapatra20},
  as shown below in \sect{strainrate}.
  These results are also in line with the criticality criterion
  previously proposed by \citet{pl22b}
  for magneto-thermal dynamos in the presence of isotropic viscosity
  at intermediate $\Pm\lesssim10$.

\begin{figure}
\centering
\includegraphics[width=0.97\hsize]{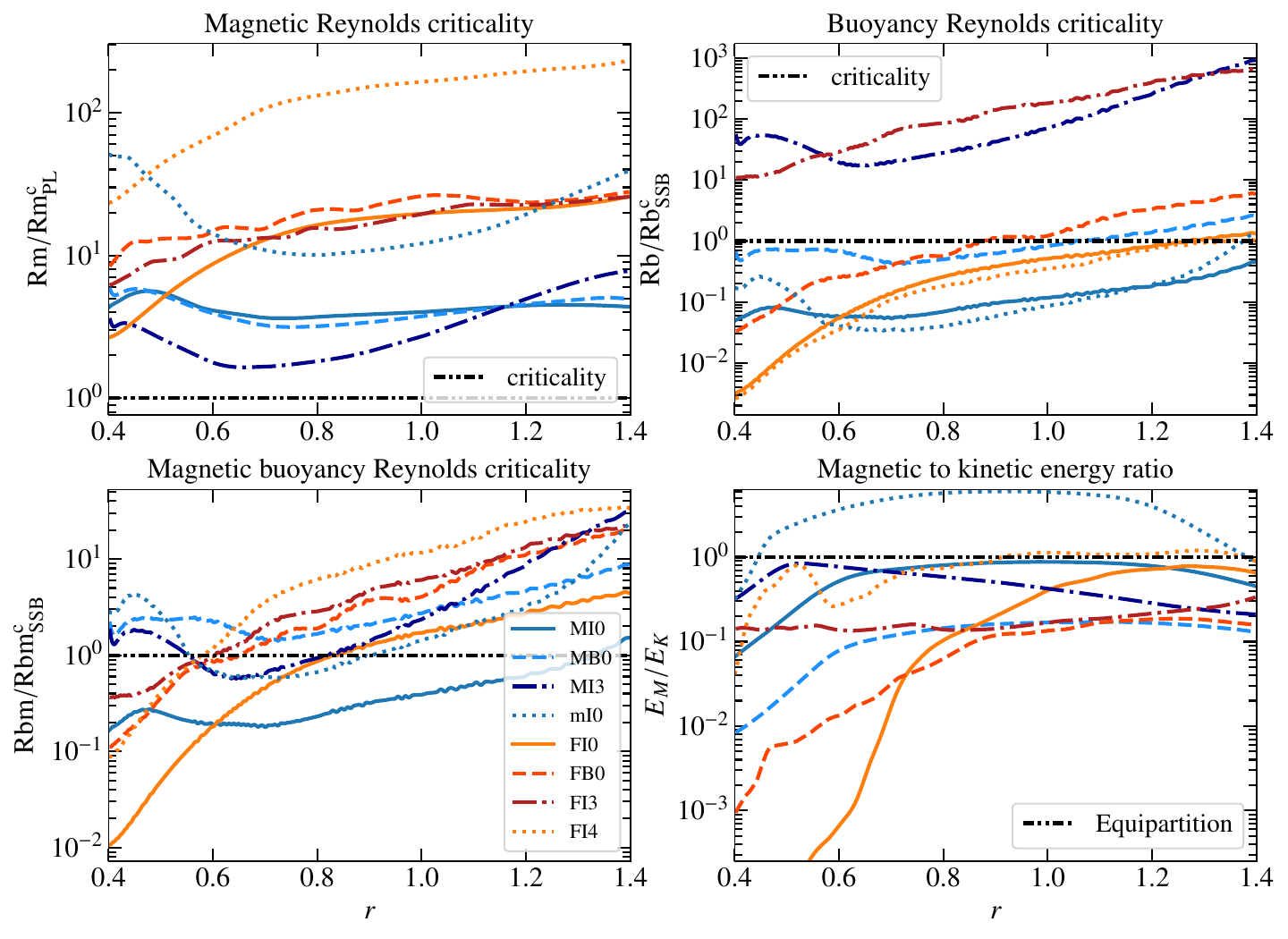}
\caption{
  Distances from criticality and magnetic to kinetic energy ratio at saturation
  as functions of the radius in all the simulations,
  MI0, MB0, MI3, FI3, FB0, FI0, mI0, and FI4.
  Top left: magnetic Reynolds number, $\Rm$, divided by the critical value,
  $\Rmc=35$, proposed by \citet[PL]{pl22b}.
  Top right: buoyancy Reynolds number, $\Rb$, divided by the critical value,
  $\Rbc=0.1$, proposed by \citet[SSB]{skoutnev21a} in the large-$\Pm$ regime.
  Bottom left: magnetic buoyancy Reynolds number, $\Rbm$, divided by the other critical value,
  $\Rbmc=3$, proposed by \citet[SSB]{skoutnev21a} in the regime of moderate $\Pm$.
  Bottom right: ratio of time (at saturation)
  and spherically averaged magnetic to kinetic energies, $\sphave{E_M}/\sphave{E_K}$.
}
\label{fig:criticality}
\end{figure}

  The runs MB0 and MI3 are systematically shown
  as dashed and dash-dotted blueish lines in \fig{criticality}.
  The results of these simulations roughly agree with the picture described so far.
  They all have $\Rm/\Rmc\gtrsim1$, $\Rb/\Rbc\gtrsim1$, $\Rbm/\Rbmc\gtrsim1$,
  and $E_M\lesssim E_K$.
  The onset criterion proposed by \citet{pl22b} applies
  to these magneto-thermal dynamos too.
  It does so in particular in the presence of Braginskii viscosity,
  which is a new result of our study.

\subsubsection{Stably stratified dynamos}

  The run FI0 is systematically shown
  as solid yellow lines in all subplots.
  We see that $\Rm\gg\Rmc$ (top left),
  $\Rb\lesssim\Rbc$ (top right), $\Rbm\approx\Rbmc$ (bottom left),
  at almost all radii in the solution domain.
  As discussed above, this run features a failed dynamo in the innermost region 
  and a successful dynamo in the outermost one.
  As a result, we have $E_M\ll E_K$ for $0.4\lesssim r\lesssim0.9$
  and $E_M\lesssim E_K$ for $0.9\lesssim r\lesssim1.4$ (bottom right).
  From this run alone, it is not clear whether the onset of a stably stratified dynamo
  depends on $\Rb$ or $\Rbm$ as both parameters are well below criticality
  in the innermost region, $0.4\lesssim r\lesssim0.9$, and close to it in the outermost one, $0.9\lesssim r\lesssim1.4$.

  The runs FB0 and FI3 are systematically shown
  as dashed and dash-dotted yellowish lines in all subplots.
  These simulations are not particularly more helpful
  in determining an onset criterion for stably stratified dynamos.
  Indeed, the run FB0 features Braginskii viscosity, which could alone somehow modify
  such a criterion with respect to classic dynamos with isotropic viscosity.
  Besides, it stands in a somewhat similar ill-defined regime as FI0,
  with $\Rm\gg\Rmc$, $\Rb\approx\Rbc$, $\Rbm\approx\Rbmc$, at all radii,
  and $E_M\ll E_K$ in the innermost region
  and $E_M\lesssim E_K$ in the outermost one.
  We note, however, that the latter ratio is greater
  in the run FB0 than in FI0 at small radii,
  most likely because both $\Rb$ and $\Rbm$ are greater
  in FB0 than in FI0,
  while $\Rm\gtrsim\Rmc$ everywhere in both of them.
  This suggests that either $\Rb$, $\Rbm$, or a combination of both
  --~and not $\Rm$ alone~--
  controls the onset of a stably stratified dynamo, with or without anisotropic viscosity.
  In contrast, the run FI3 features
  $\Rb\gtrsim\Rbc$ and $\Rbm\gtrsim\Rbmc$ at all radii,
  as well as a successful dynamo, $E_M\lesssim E_K$, everywhere.
  This simulation does not enable the accurate identification of
  a relevant criterion for the onset of a forced stably stratified dynamo either.

  This is the main reason why we performed the numerically costly run FI4,
  which is systematically shown as yellow dotted lines in all subplots.
  It has $\Rm\gg\Rmc$, $\Rb\lesssim\Rbc$, $\Rbm\gtrsim\Rbmc$, and $E_M\approx E_K$,
  at almost all radii.
  It suggests that a stably stratified dynamo can be successfully excited,
  even when $\Rb\lesssim\Rbc$ everywhere.
  This leaves $\Rbm$ as the only possible parameter determining the onset of a
  dynamo driven in the strong VASF regime,
  with large isotropic viscosity.
  The situation is particularly clear when comparing
  the simulations FI0 and FI4 (full and dotted yellow lines)
  since the only difference between these runs,
  in addition to the resolution, is $\Pm$.
  Both have almost identical $\Rb$ profiles
  and yet very different $\Rbm$ profiles.
  The latter is everywhere one order of magnitude higher
  in the run FI4 than in FI0.
  It is therefore likely the critical parameter responsible for
  a successful dynamo in the run FI4, as opposed to a partly failed one in FI0.

\subsection{Parameter study of different ICM dynamo thresholds}
\label{sec:parameterspace}

\begin{figure}
\centering
\includegraphics[width=0.79\hsize]{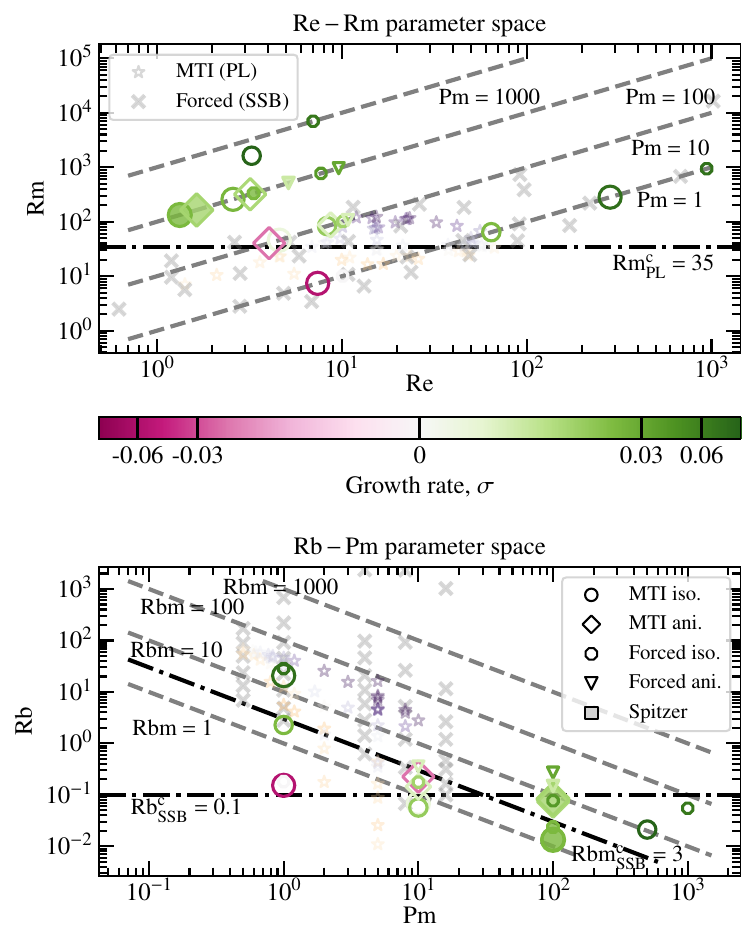}
\caption{
  Parameter spaces explored with the simulations listed in \tab{sim}.
  Top: $\Rey-\Rm$ plot.
  Bottom: $\Rb-\Pm$ plot.
  Each symbol instance denotes a simulation.
  Circle: MTI and isotropic viscosity.
  Diamond: MTI and Braginskii viscosity.
  Hexagon: external forcing and isotropic viscosity.
  Triangle: external forcing and Braginskii viscosity.
  The symbol colour stands for the growth rate of the magnetic field strength.
  The colourbar is linear between $-0.03$ and $0.03$ and logarithmic beyond.
  Symbols filled with transparent colours
  are the simulations featuring a Spitzer diffusivity profile.
  Empty symbols have a constant diffusivity profile.
  The symbol size is proportional to the value
  of the effective thermal conductivity, $\kappaeff$.
  The magneto-thermal dynamo runs from \citet[][PL]{pl22b} are the transparent stars.
  A different colourbar is used for those because they are local
  and their normalisation is harder to interpret,
  but blue and orange are respectively growing and decreasing fields.
  The simulations of \citet[][SSB]{skoutnev21a} are shown as transparent black crosses.
  Their growth rates are not available.
}
\label{fig:parameterspace}
\end{figure}

  We finally summarise the criteria for the onset of dynamos,
  discussed above,
  with the help of the $\Rey-\Rm$ and $\Rb-\Pm$ parameter spaces,
  illustrated in \fig{parameterspace}.
  Our simulations are represented
  as coloured circles, diamonds, hexagons, and lower triangles.
  Behind them, we also plotted the runs of \citet{pl22b} as coloured stars
  and those of \citet{skoutnev21a} as transparent black crosses. 

\subsubsection{Magneto-thermal dynamos}
  As suggested by the above analysis
  regarding MTI dynamos (circles and diamonds),
  none of the critical (black dash-dotted) lines
  on the $\Rb-\Pm$ parameter space (top panel)
  for dynamos driven by stably stratified flows
  seems to discriminate between MTI runs
  (including those of \citealt{pl22b}, stars)
  that feature growing fields and those that do not.
  In contrast, in the $\Rey-\Rm$ parameter space (bottom panel),
  the critical (black dash-dotted) line $\Rmc=35$
  acts as such a separatrix between different MTI runs,
  whether driven with a constant thermal diffusivity profile (empty symbols)
  or a Spitzer conductivity profile (symbols filled with transparent colours).
  Besides, the closer the simulation is to marginal criticality, the slower the growth rate.
  Two particular runs, MI1 and MB1, are of interest in this respect.
  They have the same $\Pm=10$, but different viscosity types (isotropic and Braginskii)
  with the same value, $\Pr=\PrB=0.01$ at fixed $\chiB$.
  The run with isotropic viscosity, MI1,
  is very close to criticality and the magnetic field energy
  remains close to the value reached at the end of the MTI linear growth phase.
  In contrast, magnetic energy decreases and no dynamo occurs in MB1.
  This feature corroborates once more a conclusion of \citet{st-onge20}.
  A SSFD is harder to excite in the presence of anisotropic viscosity
  than with isotropic viscosity.
  Our results show that it similarly applies to magneto-thermal dynamos.
  As previously noted in \sect{growth},
  we have $\sigma_\mathrm{mI0}\approx 0.09 \gtrsim \sigma_\mathrm{MI3}\approx 0.08 > \sigma_\mathrm{MI0} \approx 0.03$,
  in line with the phenomenology of a SSFD.
  Indeed, the larger the rate of strain
  --~that is the larger $\Rey$ when $\Rm\gtrsim\Rmc$~--
  and/or the further away from the onset
  --~that is the larger $\Rm$ when $\Rey\gtrsim1$~--
  the larger the dynamo growth rate \citep{schekochihin07,rincon19}.
  These results might bear consequences regarding
  different possible scenarios of magnetogenesis.
  We further comment on this issue in \sect{discussion}.

\subsubsection{Forced stably stratified dynamos}
  We proceed by discussing the case of
  forced stably stratified dynamos (hexagons and triangles).
  On the $\Rb-\Pm$ parameter space (right panel),
  the two runs FI0 and FI4 in the presence of large isotropic viscosity
  with $\Pm=100$ and $1000$, respectively, feature growing fields.
  In line with the above analysis,
  they are close but below the critical (black dash-dotted) line $\Rb=\Rbc$,
  and both have $\Rbm\gtrsim\Rbmc$,
  represented by the other critical line on the plot.
  Interestingly, the run FIS, with $\Pm=100$
  and a Spitzer diffusivity profile, exhibits a dynamo too,
  although it is well below the first onset criterion, $\Rb\approx0.02\ll\Rbc$,
  but close to the second one, $\Rbm\approx\Rbmc$.
  As in FI0, the dynamo in the run FIS mostly proceeds
  in the outermost region of the solution domain
  and hardly in the innermost one.
  This analysis is consistent with the above discussion based on \fig{criticality}.
  The onset criterion depending on $\Rb$,
  previously proposed by \citet{skoutnev21a} for a stably stratified SSFD
  in the regime of large $\Pm$,
  does not apply to our simulations.
  In this regime, our dynamo onset is best predicted
  in terms of the $\Rbm$-based criticality
  that they proposed for the intermediate-$\Pm$ regime.
  This could be a result of different numerics
  and/or forcing schemes used in these two studies.
  The simulations with the fastest growth rates are FI3,
  with a small isotropic viscosity and $\Pm=1$, and FI4,
  with a large isotropic viscosity and $\Pm=1000$.
  We have
  $\sigma_\mathrm{FI3}\approx 0.08 \gtrsim \sigma_\mathrm{FI4}\approx 0.07 > \sigma_\mathrm{FI0} \approx 0.04$.
  In line with the dynamo phenomenology depicted above,
  the larger the rate of strain and/or the further away from the onset,
  the larger the dynamo growth rate.
  We finally note that, in contrast to MTI simulations,
  no stably stratified case exhibits decreasing magnetic fields.
  This can be seen from the results listed in \tab{results}
  or from the absence of pinkish hexagons or triangles in \fig{parameterspace}.
  In the run FI2, the magnetic field is neither growing, nor decreasing.
  This is because the flow parameters in FI2
  are all below the relevant onset criteria,
  $\Rm\approx10\lesssim\Rmc$, $\Rbm\approx0.1 \ll \Rbmc$, and $\Rb\approx\Rbc$.
  The reasons why the magnetic field is not decreasing in this run
  might be due to the non-zero net magnetic flux
  that initially threads the solution region.
  Weak thermal wind dynamics,
  as driven by a low value of thermal conductivity used in stably stratified runs,
  does not lead to much magnetic flux expulsion out of the domain,
  unlike in the MTI simulations that feature stronger but subdominant winds
  \citep[][\app{}~F]{kempf24,kempf26a}.

\section{Local field structure and strain statistics of saturated dynamos}
\label{sec:localstructure}

  In this \sect{}, we look at the local structure of both velocity and magnetic fields
  up to saturation of a stratified SSFD in the ICM.
  We specifically investigate, in \sect{structure},
  the evolution of the local magnetic field structure during the transition to saturation.
  We then probe, in \sect{strainrate}, the local velocity field structure at saturation
  through local strain rate dynamics.

\subsection{Structural evolution of the magnetic field from the kinematic to the saturated stage}
\label{sec:structure}

\begin{figure}
\centering
\includegraphics[width=\hsize]{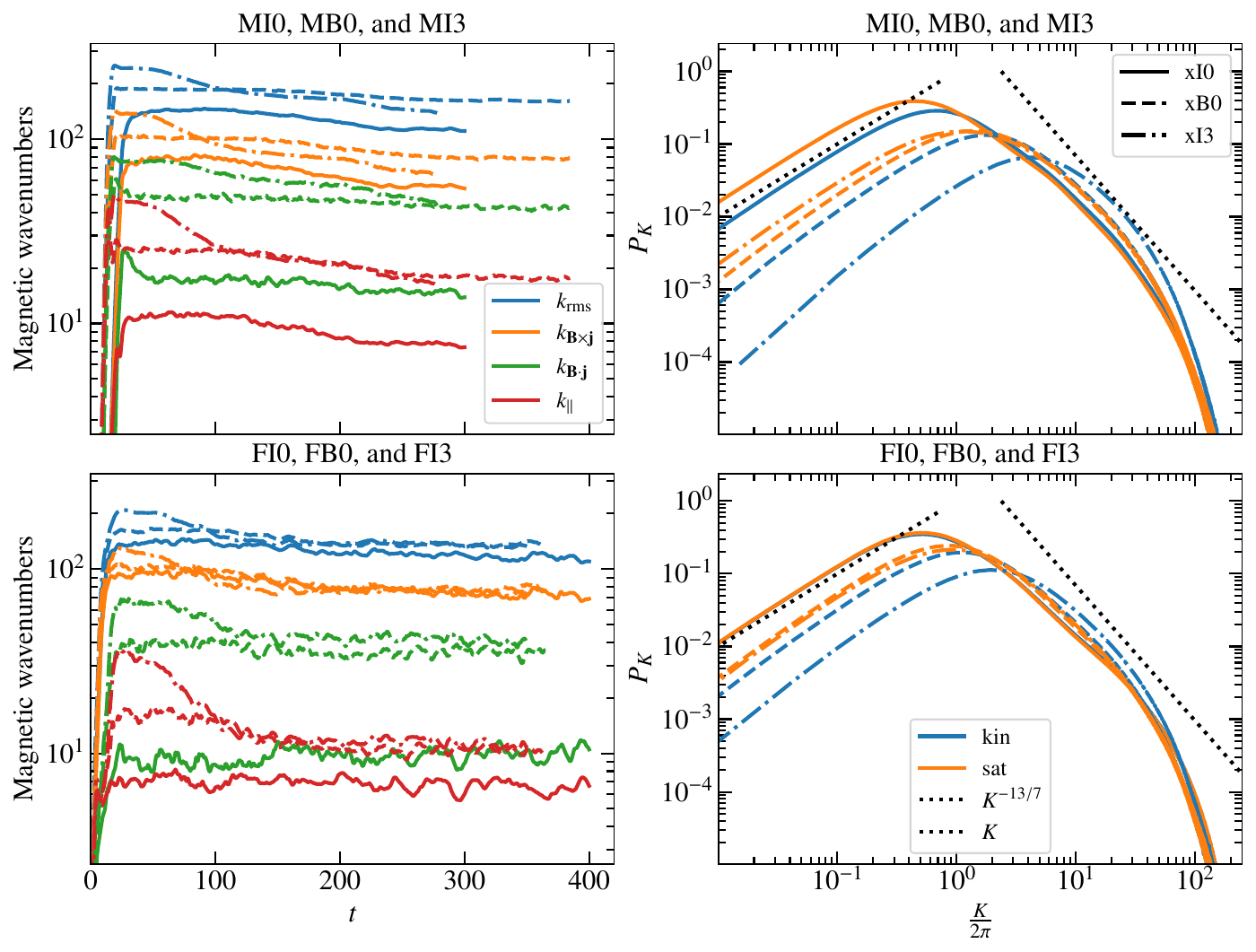}
\caption{
  Measurements of the magnetic field structure
  in all the main simulations, MI0, MB0, MI3, FI3, FB0, and FI0. 
  Top: magneto-thermal dynamos.
  Bottom: stably stratified dynamos.
  Left: characteristic magnetic wavenumbers, \eq{kcharac1}[kcharac2],
  as functions of time.
  Right: probability density function (PDF) of the magnetic field curvature, $K$.
  Solid, dashed, and dash-dotted lines always stand for the runs xI0, xB0, and xI3, respectively.
  On the right panels, blue and yellow lines are the quantities
  averaged in the kinematic and saturated stages, respectively.
  The black dotted lines are the predictions of \citet{schekochihin01}.
}
\label{fig:curvk}
\end{figure}

  Here, we quantitatively analyse the geometrical structure of the magnetic fields
  and its time evolution throughout the transition from a kinematic to a saturated dynamo,
  in the six main simulations, MI0, MB0, MI3, FI3, FB0, and FI0.
  To this end, we use the magnetic wavenumbers,
  \eq{kcharac1}[kcharac2],
  and the statistics of the field curvature,
  $K=|\hatb\ccdot\vnabla\hatb|$.
  The former wavenumbers and the PDF of the latter
  are all shown in \fig{curvk}, during both the kinematic and saturated stages.

\subsubsection{Geometry of the folded magnetic fields}

  The characteristic magnetic wavenumbers (left subplots),
  $k_\parallel,\ k_{\vec{B}\times\vec{j}},\ k_{\vec{B}\ccdot\vec{j}},$ and $k_\mathrm{rms}$,
  respectively measure the variation scales of the magnetic field along itself,
  across itself, in the direction orthogonal to both $\vec{B}$ and $\vec{B}\times\vec{j}$,
  and isotropically.
  Magnetic fields organised in folded sheets follow the ordering
  $k_\parallel\lesssim k_{\vec{B}\ccdot\vec{j}} \ll k_{\vec{B}\times\vec{j}} \lesssim k_\mathrm{rms}$
  and those organised in folded ribbons
  $k_\parallel\ll k_{\vec{B}\ccdot\vec{j}} \lesssim k_{\vec{B}\times\vec{j}} \lesssim k_\mathrm{rms}$
  \citep{schekochihin04}.
  For magneto-thermal dynamos (top subplot),
  we see that the overall wavenumber ordering is indicative of folded sheets
  as from the kinematic stage and is found to persist at saturation.
  Magnetic fields in the run MI0 (full lines)
  slightly shift towards larger scales
  (smaller wavenumbers) at the start of the saturated stage.
  The same behaviour was previously seen by \citet{pl22b},
  who also considered a MTI dynamo in the presence of large isotropic viscosity.
  The same ordering amongst the different magnetic wavenumbers as in the run MI0 holds
  in both MB0 and MI3 (dashed/dash-dotted lines).
  However, in the two latter runs,
  the magnetic wavenumbers are somewhat closer to each other than in MI0.
  All wavenumbers
  (especially $k_\parallel$ and $k_{\vec{B}\ccdot\vec{j}}$)
  are larger in MB0 and MI3,
  which is indicative of magnetic fields at smaller scales.
  This feature further confirms
  the more locally isotropic and smaller-scale structure of magnetic fields
  amplified by a magneto-thermal dynamo in the presence
  of Braginskii or reduced isotropic viscosities,
  with respect to one with large isotropic viscosity.
  Interestingly, we do not see a significant shift of the magnetic field
  towards larger scales in the run MB0,
  when the dynamo saturates.
  This suggests that \textit{i)} the magnetic structure
  is much less affected by the saturation of a dynamo
  in the presence of Braginskii viscosity than with isotropic viscosity.
  In contrast, the field structure dramatically changes
  from the kinematic to the saturation phase in the run MI3.
  At saturation, all characteristic magnetic wavenumbers in the latter simulation
  tend to converge to those in the run MB0.
  This shows that \textit{ii)} a magneto-thermal dynamo in the presence of Braginskii viscosity
  resembles, from the kinematic stage,
  a classic MHD dynamo with reduced isotropic viscosity and $\Pm\gtrsim 1$.
  We therefore extended two conclusions, \textit{i)} and \textit{ii)},
  previously reached by \citet{st-onge20}
  for homogeneous, unstratified, isotropically driven dynamos
  to inhomogeneous, stratified, anisotropically driven dynamos.
  Indeed, with the major difference that the magnetic fields are predominantly
  oriented along or across the gravity direction,
  the same analysis otherwise formally applies
  to magneto-thermal and forced stably stratified dynamos (bottom subplot).
  The only two significant differences with the MTI cases might be that 
  $k_{\vec{B}\times\vec{j}}$ and $k_\mathrm{rms}$
  are closer to each other in all the simulations, FI0, FB0, and FI3,
  and that $k_\parallel$ and $k_{\vec{B}\ccdot\vec{j}}$ do not shift
  to larger scales at saturation in FI0.

\subsubsection{Statistics of the magnetic field curvature}

  We look at the statistics of the magnetic field curvature (right subplots).
  For all runs (MTI at the top, stably stratified at the bottom),
  the overall picture is well in line with the theoretical predictions of \citet{schekochihin01}.
  The PDF all go like $\propto K$ at large scales and like $\propto K^{-13/7}$
  at scales at which the dynamo modes preferentially grow.
  In agreement with the previous analysis,
  the ordering of the PDF peaks at saturation (yellow lines) shows that
  the magnetic fields develop at smaller scales in simulations
  with Braginskii viscosity (dashed lines, xB0)
  or with smaller isotropic viscosity (dash-dotted lines, xI3)
  than in those with large isotropic viscosity (full lines, xI0).
  Again, the structure of the field and its curvature
  are much more affected by the saturation of a dynamo
  in the presence of isotropic viscosity, especially when the latter is small like in xI3,
  than with Braginskii viscosity, in xB0.
  The only run that departs from this phenomenology is FI0.
  It features similar statistics in both the kinematic and saturated phases,
  as already seen from the evolution of the magnetic wavenumbers.
  The PDF of the curvature shown here also enable the comparison between
  our simulations and others in the literature.
  For instance, \citet[][figure~11 therein]{vazza18a}
  previously performed cosmological simulations of structure formation
  featuring a dynamo.
  They used the same diagnostic to probe the magnetic structure.
  In their simulations with adaptive mesh refinement,
  much spectral space was dedicated to the resolution
  of large-scale cosmological flows.
  Only in the remaining part could a SSFD take place,
  although they had no explicit viscosity and resistivity.
  In contrast, we make the choice of driving quite viscous flows
  --~\textit{a priori} realistic considering the low ICM collisionality~--
  but large $\Pm$ to excite well-resolved dynamo
  modes with a broad spectral range above $n_\nu$,
  in the runs xI0 and xB0 at least.
  We have thus a uniformly fine grid and
  at least two decades in spectral space
  between the curvature PDF peaks and
  the end of the distributions, where \citet{vazza18a} only had one or so.
  Our results are therefore complementary to,
  and have a finer-scale granularity than,
  those deduced from a cluster SSFD in cosmological simulations.

\subsection{Anisotropic magnetised strain dynamics}
\label{sec:strainrate}

\begin{figure}
\centering
\includegraphics[width=\hsize]{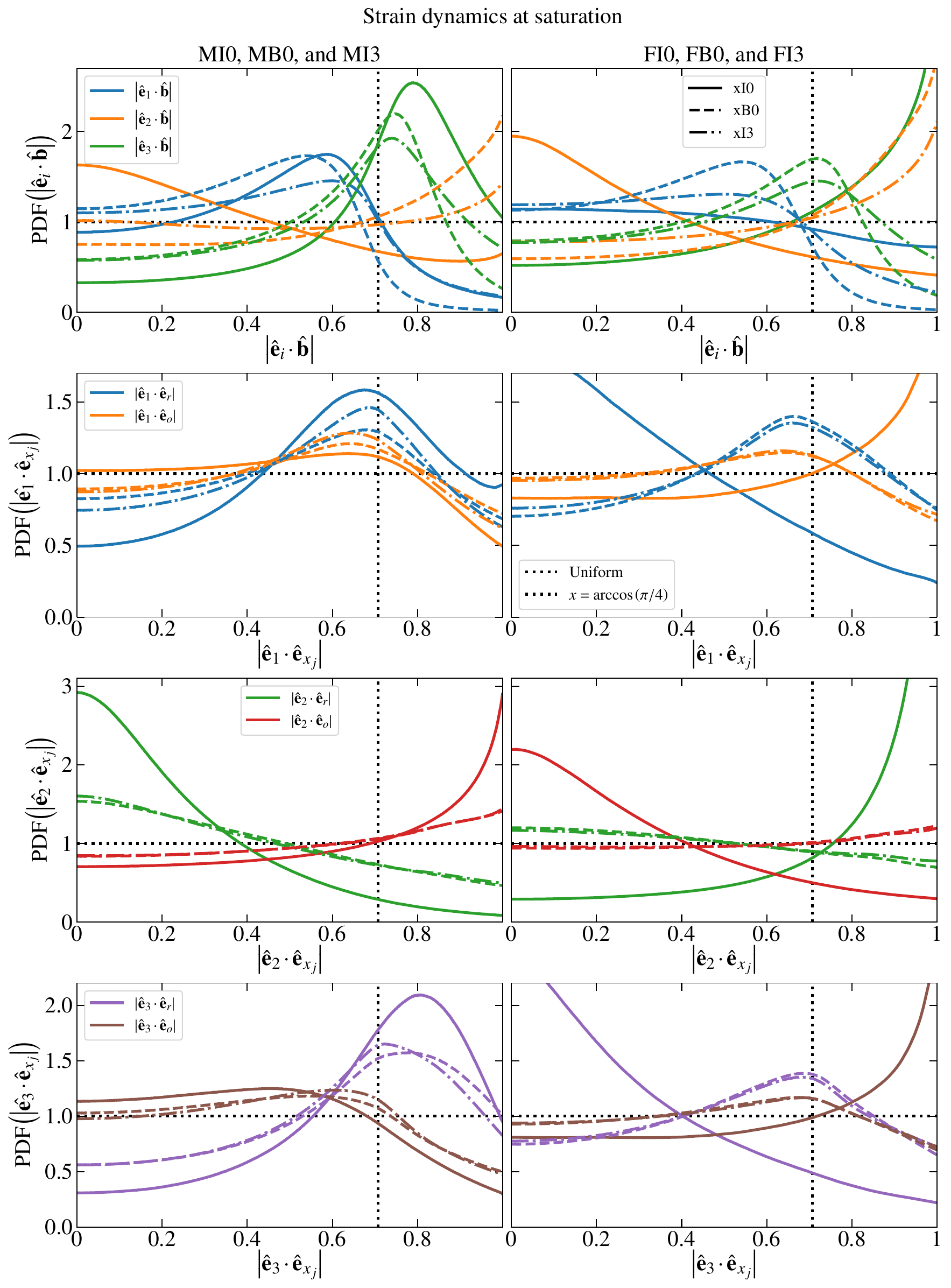}
\caption{
  Local strain dynamics at saturation
  in the six main simulations, MI0, MB0, MI3, FI3, FB0, and FI0.
  Left: magneto-thermal dynamos.
  Right: forced stably stratified dynamos.
  Solid, dashed, and dash-dotted lines stand
  for the runs xI0, xB0, and xI3, respectively.
  Top row: PDF of the alignment, $|\e{i}\ccdot\hatb|$, between the strain directions and the magnetic field.
  Three bottom rows: PDF of the alignment, $|\e{i}\ccdot\e{x_j}|$,
  between the strain directions,
  for $i=1$, $2$, and $3$, respectively,
  and the radial and orthoradial directions, $\e{r}$ and $\e{o}$.
  The subscript $\cdot_o$ means that we have independently used both orthoradial components,
  $\cdot_\theta$ and $\cdot_\vphi$, to compute the statistics.
}
\label{fig:eigs}
\end{figure}

  We study the local structural properties of the velocity and magnetic fields
  in the six main simulations, MI0, MB0, MI3, FI3, FB0, and FI0.
  To this end, we make use of the diagnostics based
  on the eigenvectors and eigenvalues of the strain-rate tensor,
  $(\vnabla\vvv + \vnabla^T\vvv)/2$,
  introduced in \sect{dynamodiag}.
  In \fig{eigs}, we show the PDF of the alignment, $|\e{i}\ccdot\hatb|$,
  between the local flow directions (compression, null, stretching)
  and the magnetic field (top row).
  We further analyse the PDF of the alignment, $|\e{i}\ccdot\e{x_j}|$,
  between the same flow directions and the radial and orthoradial directions
  to understand the interplay between local and global anisotropies (bottom rows).
  Because they do not differ much from their main counterparts, MI0 and FI0,
  we present the diagnostics of our two frontier simulations,
  mI0 and FI4, in \app{frontier}.

\subsubsection{Magneto-thermal dynamos}

  We first compare the two simulations of magneto-thermal dynamos, MI0 and MB0,
  with respectively large isotropic viscosity and Braginskii viscosity,
  at saturation (left subplots).
  In the top panel of \fig{eigs},
  we see that the magnetic field is better aligned
  with the stretching direction (green lines)
  in the run MI0 (full lines) than in MB0 (dashed lines).
  This effect is expected as Braginskii viscosity precisely damps
  velocity fluctuations along the magnetic field direction, $\hatb$,
  and thus reduces the local alignment between $\hatb$
  and the stretching direction, $\e{3}$.
  Magnetic field amplification is therefore more efficient
  in the presence of large isotropic viscosity than with Braginskii viscosity
  ($\sigma_\mathrm{MI0} \approx 0.03 \gtrsim \sigma_\mathrm{MB0} \approx 0.02$,
  although they are measured over the kinematic stage).
  Similarly, the compression direction (blue lines)
  is more often orthogonal to the magnetic field
  in the run MB0 than in MI0.
  Magnetic energy decay through Joule dissipation
  --~when the separation between field lines becomes smaller than the resistive scale~--
  is then fostered in the presence of Braginskii viscosity
  with respect to large isotropic viscosity.
  The statistics based on the null direction differ much between both runs,
  which is expected as they are known to be very dependent on the flow specifics.
  Overall, these measurements may explain why a magneto-thermal dynamo saturates
  closer to equipartition between kinetic and magnetic energies
  with large isotropic viscosity than with Braginskii viscosity.
  In the three bottom panels,
  we see that, in the run MI0,
  the stretching direction (fourth row) is quite well aligned 
  with the gravity, $|\e{3}\ccdot\er|\gtrsim\cos(\pi/4)=\sqrt{2}/2$ mostly (purple),
  but less so with the orthoradial directions,
  $|\e{3}\ccdot\hat{\vec{e}}_o|\lesssim\sqrt{2}/2$ mostly (brown).
  The compression direction (second row) is mainly aligned at an angle close to $\pi/4$
  with respect to the radial direction (blue),
  and thus not only with the orthoradial directions,
  $0\lesssim|\e{1}\ccdot\hat{\vec{e}}_o|\lesssim\sqrt{2}/2$ mostly (yellow).
  Although a similar analysis applies
  in the presence of Braginskii viscosity (dashed lines),
  we note that all the PDF are much more uniformly distributed
  in this simulation, MB0, than in MI0.
  In other words, the flow is more isotropic
  and the dynamo and folds are less biased towards the gravity direction
  in the run MB0 than in MI0.
  This reinforces once again the emergent physics that we depicted above.
  Simply put, a magneto-thermal dynamo
  and the folded large-$\Pm$ structure 
  are less anisotropic in the direction of gravity
  with Braginskii viscosity than in the presence of large isotropic viscosity.
  This result is new, as \citet{pl22b} did not not considered
  Braginskii viscosity and \citet{st-onge20} only looked at unstratified flows.

  We proceed by comparing the two simulations of magneto-thermal dynamos,
  MI3 and MB0, with respectively smaller isotropic viscosity
  and Braginskii viscosity, at saturation (left subplots).
  In the top panel,
  we see that the respective field alignment statistics
  with the local flow strains look much alike in these two runs,
  MI3 (dash-dotted lines) and MB0 (dashed lines).
  They are more similar to each other than compared to the same statistics
  in MI0, especially those relative to the null direction.
  Looking at the three bottom panels, the situation is all the more striking.
  The alignment statistics between the local strain directions
  and the radial and orthoradial directions
  are almost indistinguishable in the two runs MI3 and MB0.
  This means that the saturation of a MTI-driven dynamo feedbacks
  on the flow in exactly the same way,
  whether it features Braginskii viscosity at large $\Pm$
  or small isotropic viscosity at \mbox{$\Pm\gtrsim1$}.
  Altogether, this analysis shows once more that 
  a magneto-thermal dynamo in the presence of Braginskii viscosity at large $\Pm$
  closely resembles its counterpart with small isotropic viscosity at $\Pm\gtrsim1$.
  Paradoxically, it produces more isotropic fields with large isotropic viscosity.

\subsubsection{Forced stably stratified dynamos}

  We compare the two simulations of forced stably stratified dynamos, FI0 and FB0,
  with respectively large isotropic and Braginskii viscosities,
  at saturation (right subplots).
  As discussed above in \sect{spectra}, the run FI0 stands
  in the VASF regime,
  that is $\Rb\lesssim1$ \citep{skoutnev21a}.
  As a result, all its statistics are quite different
  from what has been seen so far.
  In the top panel of \fig{eigs},
  we see indeed that the alignment statistics
  of the magnetic fields with the strain directions are quite different
  in these two runs, FI0 (full lines) and FB0 (dashed lines).
  Interestingly, the stretching direction in FI0 is much more aligned
  with the magnetic field direction than in FB0.
  However, this does not seem to lead to better field amplification,
  as seen in \sect{growth}.
  In the three bottom panels,
  we see that, in the run FI0,
  the stretching direction (fourth row) is mainly aligned 
  with the orthoradial directions,
  $|\e{3}\ccdot\hat{\vec{e}}_o|\approx1$ mostly (brown),
  and not at all with the gravity,
  $|\e{3}\ccdot\er|\approx0$ mostly (purple).
  The compression direction (second row) is mainly aligned
  with the orthoradial directions too,
  $|\e{1}\ccdot\hat{\vec{e}}_o|\approx1$ mostly (yellow),
  and therefore not at all with the gravity,
  $|\e{1}\ccdot\er|\approx0$ mostly (blue).
  In contrast, the null direction (third row) is preferentially along gravity,
  $|\e{2}\ccdot\er|\approx1$ mostly (green),
  and not along the orthoradial sphere,
  $|\e{2}\ccdot\hat{\vec{e}}_o|\approx0$ mostly (red).
  In other words, stably stratified dynamics in the VASF regime
  take mainly place in the two-dimensional plane of the sphere,
  and not in three dimensions.
  This is the reason why a SSFD is not very efficient in FI0,
  despite the magnetic field and the stretching direction being mostly aligned;
  but so are the field and the compression direction.
  The picture is dramatically different in the presence of Braginskii viscosity
  instead of large isotropic viscosity.
  Indeed, the compression direction and the magnetic field
  are no longer aligned with each other,
  while the stretching direction and the magnetic field remain
  to some extent aligned.
  Besides, all the PDF of $|\e{i}\ccdot\e{x_j}|$
  are much more uniformly distributed
  in the case of FB0 than in FI0.
  In particular, the null direction no longer aligns with the radial direction only,
  which means that dynamics is more three-dimensional in this case.
  This shows, once again, that the flow is more isotropic
  and the dynamo and folds less biased
  against the gravity direction in the run FB0 than in FI0.
  This provides us with another new interesting result:
  stably stratified flows featuring Braginskii viscosity
  self-organise so as to exit the VASF regime,
  which seems irrelevant in this case, even when $\Rb\approx0.1$.
  Therefore, a stably stratified dynamo
  is less anisotropic in the orthoradial direction
  in the presence of Braginskii viscosity than with large isotropic viscosity.
  This result is new, as \citet{skoutnev21a} did not not considered
  Braginskii viscosity and \citet{st-onge20} only looked at unstratified flows.

  We compare the two simulations of forced stably stratified dynamos, FI3 and FB0,
  with respectively reduced isotropic and Braginskii viscosities,
  at saturation (right subplots).
  In the top panel,
  we see that the respective field alignment statistics
  with the local flow strains are close in these two runs,
  much more than in the VASF regime in FI0.
  Looking at the three bottom panels, the situation is again very striking.
  The alignments between the flow strain directions
  and the radial and orthoradial directions
  are indistinguishable in the two runs FI3 and FB0.
  This means that the saturation of a stably stratified dynamo feedbacks
  on the flow in exactly the same way,
  whether it features Braginskii viscosity at large $\Pm$
  or small isotropic viscosity at $\Pm\gtrsim1$.
  Altogether, this analysis confirms once more that 
  a stably stratified dynamo in the presence of Braginskii viscosity at large $\Pm$
  closely resembles its counterpart with small isotropic viscosity at $\Pm\gtrsim1$.
  Paradoxically, it produces more isotropic fields with large isotropic viscosity.

\subsubsection{\five}

  On the right subplots, the overall statistics of forced stably stratified dynamos
  with Braginskii and reduced isotropic viscosities,
  in FB0 and FI3 respectively, are closer
  to those of all MTI dynamos discussed above than that with large isotropic viscosity, in FI0.
  Braginskii viscosity therefore naturally gets stably stratified flows out of the VASF regime,
  even for $\Rb<1$.
  It also makes magneto-thermal and forced stably stratified dynamos
  statistically more similar to each other,
  although the radial/orthoradial anisotropy to some extent remains.
  Indeed,
  a key discrepancy between magneto-thermal and forced stably stratified dynamos,
  which is not directly probed by the diagnostics at hand,
  is the overall magnetic field alignment
  with the radial and orthoradial directions.
  In case of magneto-thermal turbulence, we expect
  $|\hatb\ccdot\e{r}|\approx1$ and $|\hatb\ccdot\e{o}|\approx0$ mostly;
  while $|\hatb\ccdot\e{r}|\approx0$ and $|\hatb\ccdot\e{o}|\approx1$ mostly
  instead for forced stably stratified turbulence.
  We also note that viscous MHD flows driven by different mechanics
  have rather different magnetic fields and strain statistics,
  a direct consequence of dynamo effects being excited
  in non-universal injection ranges.
  This goes a long way towards explaining the different dynamo thresholds
  for magneto-thermal and forced stably stratified dynamos explored in \sect{threshold}.

\section{Summary}
\label{sec:conclusion}

  Because of the profusion and density of simulation results presented so far,
  we find it relevant to provide the readers with a summary of our findings.
  In this study, we numerically investigated the possible excitation of a
  small-scale fluctuation dynamo (SSFD)
  in a global spherical wedge model of a stratified intracluster medium (ICM).
  Two mechanical drivers were considered:
  the magneto-thermal instability (MTI) when anisotropic heat transport was enabled
  and an external volumic forcing mimicking ICM gravitational dynamics otherwise.
  We included Braginskii and/or isotropic viscosity in the simulations,
  along with explicit magnetic resistivity.
  A wide range of magnetic Prandtl numbers was probed,
  from $\Pm$ unity up to a thousand,
  and accordingly large magnetic Reynolds number, up to $\Rm\sim7000$,
  asymptotic limits relevant to clusters
  that had never been probed so far in either local or global MHD simulations of ICM internal dynamics.
  The four possible combinations of Braginskii or isotropic diffusivity
  were implemented to study their respective impact on ICM dynamos.
  We summarise the main results below.

        \textit{i)}
        In the presence of an anisotropic heat flux,
        a global SSFD driven by magneto-thermal turbulence
        in the presence of large isotropic viscosity is possible.
        In this case, the onset depends on the magnetic Reynolds number, $\Rm$,
        in agreement with \citet{pl22b},
        who studied the MTI in local Cartesian boxes in the Boussinesq approximation.
        In the large-$\Pm$ regime,
        a MTI-driven dynamo with large isotropic viscosity
        tends to yield a local shell-by-shell equipartition
        between magnetic and kinetic energies.
        Magneto-thermal flows and subsequent magnetic fields are inherently
        anisotropic, being biased in the radial direction.
        The saturation of such a SSFD makes the magnetic fields
        even more radial than in the kinematic stage.
        Magneto-thermal turbulence and the subsequent MTI dynamos
        are therefore intrinsically three-dimensional,
        compared to quasi-twodimensional stably stratified flows and dynamos \citep{mohapatra20,skoutnev21a}.

        \textit{ii)}
        Without Braginskii heat transport, large-scale flows were excited
        by means of an external forcing.
        In the presence of large isotropic viscosity,
        they are more two-dimensional than their MTI counterparts,
        as a consequence of strong stable entropy stratification in the ICM.
        This means that such flows and subsequent magnetic fields
        are highly anisotropic too, being here biased in the orthoradial direction.
        Nevertheless, we found that a SSFD driven by viscosity-affected stratified flows (VASF)
        is still possible.
        The onset of such dynamos depends
        on the magnetic buoyancy Reynolds number, $\Rbm$,
        in the large-$\Pm$ asymptotics.
        This onset criterion was previously proposed by \citet{skoutnev21a},
        but for intermediate $\Pm$.
        They found dynamo onset for $\Rbm\gtrsim\Rbmc=3$
        between $0.1\lesssim\Pm\lesssim10$.
        Our results suggest that this criterion applies to larger $\Pm$ too,
        at odds with their own prediction for large $\Pm$, which was $\Rbc=0.1$,
        independent of the magnetic diffusivity.
        We showed that a stably stratified SSFD,
        which is close to but not quite two-dimensional, is harder to excite
        than its magneto-thermal counterpart, which is intrinsically three-dimensional.
        However, when such a dynamo succeeds
        in the presence of large isotropic viscosity,
        it tends to yield a local shell-by-shell equipartition
        between magnetic and kinetic energies.
        The saturation of this SSFD makes the magnetic fields
        all the more orthoradial compared to the kinematic stage.
        The overall situation is therefore as anisotropic as in the MTI case,
        but with the radial/orthoradial anisotropy reversed.

        \textit{iii)}
        With the inclusion of Braginskii viscosity,
        the previous conclusions are modified.
        In particular, we extended the results of \citet{st-onge20} 
        for local, homogeneous, unstratified, isotropically driven dynamos
        to global, inhomogeneous, stratified, anisotropically driven dynamos.
        In the presence of Braginskii viscosity,
        magneto-thermal and forced stably stratified dynamos
        are still possible but harder to excite.
        These dynamos proceed at reduced growth rates in the kinematic stage
        and produce lower magnetic field strengths at saturation.
        We found that such magneto-thermal and forced stably stratified dynamos
        never reach equipartition between kinetic and magnetic energies,
        not even on a local basis.
        A new interesting result is related to the distribution
        of kinetic and magnetic energies between the different directional components.
        Braginskii viscosity tends to reduce any intrinsic anisotropy
        in the global direction of gravity
        compared to classic stratified dynamos
        with large isotropic viscosity, especially at saturation.
        This provides an unexpected interplay in magnetised stratified fluids:
        an anisotropy annihilation, that is re-isotropisation,
        due to the non-linear competition between global and local anisotropies,
        with respect to gravity and magnetic fields, respectively.

        \textit{iv)}
        Regarding the geometrical structure of the magnetic fields,
        we numerically found that,
        with large isotropic viscosity and large $\Pm$,
        magnetic fields are organised into folds \citep{schekochihin04}.
        This result is independent of the mechanical drivers,
        magneto-thermal or forced stably stratified flows,
        but the overall direction of the folds is not.
        Because of gravity and buoyancy, the latter preferentially align
        with either the radial or orthoradial directions.
        They are mostly radial when Braginskii heat transport is enabled,
        on account of the unstable buoyant nature of the MTI.
        They are mostly orthoradial otherwise,
        because of stable entropy stratification in the ICM.
        In the presence of anisotropic viscosity, however,
        the physics depicted above in \textit{iii)} is responsible for the breaking,
        to some extent at least, of the folded magnetic structure in both cases.
        The magnetic field scale is then reduced
        and its orientation is more random and isotropically distributed
        than in the presence of large isotropic viscosity.
        In this sense, a stratified dynamo with Braginskii viscosity and large $\Pm$
        closely resembles a standard stratified MHD dynamo
        with small isotropic viscosity and $\Pm$ unity.
        This somehow provides a \textit{post hoc} justification
        for cosmological simulations with uncontrolled dissipation.

  We finally note that a uniform ratio of magnetic to kinetic energy,
  as seen in some simulations featuring
  magneto-thermal or forced stably stratified dynamos,
  leads to a magnetic field whose amplitude
  varies roughly like $\propto\rho^{0.5}$ in clusters,
  as observed by \citet{bonafede10} in Coma.
  However, much more characterisation work
  is required to unequivocally connect
  both the theoretical and observational worlds and confirm, or infirm, that
  the magnetic fields of close clusters originate from a SSFD
  or that their structure is affected by Braginskii transport.
  We further examine these ideas next.

\section{Implications for ICM plasma dynamics and magnetic fields}
\label{sec:discussion}

  We discuss the possible implications of the results summarised above
  for cluster astrophysics and magnetised stratified dynamics in the ICM.
  In \sect{magnetogenesis}, we first focus on different possible scenarios
  of magnetic field amplification in clusters
  in the presence or absence of kinetic plasma turbulence.
  In \sect{magneticstructure}, we then highlight how our numerical results
  could help to better interpret geometrical features inferred from
  current radio observations of cluster magnetic fields.
  We also describe how such numerical simulations,
  coupled to synthetic and authentic future X-ray and radio observations,
  could offer a deeper phenomenological understanding
  of ICM turbulence and magnetism

\subsection{Cluster field amplification and kinetic plasma turbulence}
\label{sec:magnetogenesis}

  To understand how the numerical results presented in this study
  are relevant in the context of magnetogenesis,
  we first consider an illustrative example.
  We extract the dynamo growth rate in one main run, MI0,
  featuring magneto-thermal turbulence
  with large isotropic viscosity and an astrophysically relevant Prandtl number.
  We obtain $\sigma \approx 0.02\ \mathrm{Gyr^{-1}}$ in physical units.
  This value corresponds to an amplification factor about
  $\exp\left(\sigma\tH\right)\sim1.2$ in a Hubble time, $\tH\sim10\ \mathrm{Gyr}$.
  The quickest dynamo that we could simulate, in the run mI0,
  would only grow fields by a factor $\sim2$ in the same time.
  Starting from the upper limit of PMF strength about $B\sim1\ \mathrm{nG}$,
  as currently set by CMB anisotropies \citep{planck16a_single},
  dynamos with such small growth rates would not be fast enough to amplify fields
  by three orders of magnitude,
  up to their currently observed levels
  about $B\sim1\ \mu\mathrm{G}$ in neighbour clusters
  \citep{bonafede10}.
  Given the results from \citet{st-onge20} and those summarised above,
  the inclusion of anisotropic viscosity in the problem would only
  strengthen this assessment,
  weakening the relevance of a dynamo in the ICM,
  as Braginskii viscosity was found to reduce
  the possible growth rate of a SSFD.

  These small growth rates are not surprising, though.
  Combining the phenomenologies of \citet{kazantsev68} and \citet{kolmogorov41},
  the maximum growth rate of a SSFD is of the order of
  $\sigma \sim \Rey^{1/2} \vv/\ell_i$.
  This estimate is necessarily low for large-scale subsonic viscous flows
  with small Reynolds numbers, as simulated here and possibly found in the ICM.
  At fixed driving scales,
  there are only two ways to increase the efficiency of an ICM dynamo.
  The plasma could either have
  smaller effective viscosities on large scales or higher velocities.
  Recent direct X-ray measurements \citep{hitomi16_single,hitomi18a_single,xrism25a_single,xrism25b_single}
  highly suggest that ICM flows are only mildly subsonic in close clusters
  and tend thus to reject the latter scenario.
  In contrast, indirect X-ray observations of ICM velocity spectra seem
  indicative of reduced effective viscosity \citep{zhuravleva19},
  favouring the first scenario.
  As explained in \sect{merging},
  enhanced diffusivity could be a smoking gun signature of higher effective collisionality
  due to Larmor-scale plasma turbulence \citep{kunz22}.
  This effect could make a SSFD in the ICM faster,
  by reducing viscosity and increasing $\Rey$.
  However, it may also inhibit the MTI,
  by reducing the parallel heat flux,
  even though this instability was shown to be quite resilient
  to fluid closures mimicking the effects of kinetic instabilities
  \citep{berlok21,perrone24a,perrone24b}.
  Absent anisotropic heat transport, ICM flows would be buoyantly stable
  and orthoradially biased due to strong entropy stratification.
  According to \citet{skoutnev21a},
  large-$\Pm$ dynamos might be harder to excite
  in the VASF regime in which the ICM may stand because
  their onset depends on the buoyancy Reynolds number, $\Rb$, and not $\Rm$.
  The results depicted in \sect{threshold} strongly suggest, however,
  that this onset criterion does not hold in the large-$\Pm$ asymptotics.
  The maximum dynamo growth rate
  seen in our runs for a stably stratified dynamo
  driven by VASF remains too low to be astrophysically relevant though,
  for the same reason as in the MTI case.
  Enhanced collisionality and subsequent reduced viscosity
  would thus be required again
  to reconcile possible PMF strengths \citep{planck16a_single}
  with the current levels of cluster magnetic fields \citep{bonafede10},
  if the latter were to be amplified by a dynamo in the ICM.
  \citet{schekochihin06a} previously proposed that a SSFD might self-accelerate
  and amplify fields by several orders of magnitude
  in a fraction of a Hubble time in the presence of enhanced collisionality,
  since the latter may depend on the magnetic field amplitude itself.

  There are at least three other possible solutions,
  which do not rely on an ICM dynamo in the presence of reduced viscosity,
  to reconcile ICM magnetised dynamics with magnetogenesis scenarios.
  \textit{i)} More energetic flows could have been excited
  by gravitational collapse during the cluster formation history \citep{simonte22}.
  They could have driven an efficient SSFD in the viscous ICM
  \citep[although no explicit viscosity was included there]{vazza18a},
  before relaxing at low redshifts.
  Current and future X-ray observatories could then search
  for signatures of possible transonic flows at higher redshifts,
  since neighbour clusters do not feature such flows.
  \textit{ii)} Flux freezing and matter compression due to collapsed flows
  could alone be responsible for field amplification by three orders of magnitude
  \citep{jedamzik20,jedamzik25}.
  \textit{iii)} Magnetic fields in clusters
  could result from galactic physics.
  They would have first been amplified by specific processes in galaxies,
  typically a dynamo,
  before being expelled in the ICM by galactic winds for example \citep{beck15}.
  A recent study by \citet{tevlin25} indeed suggests that
  galaxies play an essential role for the magnetisation of protoclusters.
  In all these scenarios, an ICM dynamo would still be needed at low redshifts to sustain
  cluster magnetic fields against Ohmic dissipation.
  If we extrapolate our simulation results to smaller radii in cluster cores,
  magnetic field sustenance through induction
  by subsonic viscous low-$\Rey$ ICM flows
  in the large-$\Pm$ regime should be possible.
  Moreover, all the latter scenarios are phenomenologically compatible
  with (isotropic) ICM transport properties
  based on classic \citeauthor{spitzer62} estimate.
  They require neither enhanced collisionality nor reduced viscosity
  due to possible kinetic plasma turbulence.
  The whole picture of ICM field amplification is likely
  to be more subtle than any of the scenarios depicted so far though,
  as it may include all these ingredients at the same time.
  Our results suggest that subsonic stratified MHD dynamos of different kinds
  (MTI or externally driven) are not quick enough to amplify cluster fields alone
  in a Hubble time.

\subsection{Cluster field structure and radio observations}
\label{sec:magneticstructure}

  The structure of galaxy cluster magnetic fields,
  currently inferred from ICM radio observations,
  exhibits a complex and rather isotropic geometry
  seemingly entangled on kiloparsec scales \citep{murgia04,vogt05,rubeis24}.
  This picture has long seemed at odds with the magnetic folds expected
  from a SSFD in the regime of large $\Pm$, typical of the ICM.
  These theoretically predicted two-scale folds should be elongated
  in the field direction and possess very short reversal scales across itself,
  as seen in the runs mI0 and FI4 in \fig{largepmvisu}.
  It is currently unclear whether the isotropically tangled structure of cluster fields
  inferred from ICM observations is fully intrinsic or
  whether it can be to some extent attributed to observational projection effects,
  like LOS mixing.
  Here, our results provide important new clues.
  We showed that Braginskii viscosity
  is a serious candidate for the reduction of the
  folded magnetic structure expected from a SSFD in the large-$\Pm$ regime.
  Indeed, as illustrated in \fig{multiplevisu} with the runs MB0/MI3 and FB0/FI3 
  and previously shown by \citet{st-onge20} in the unstratified case,
  an ICM dynamo featuring anisotropic viscosity and large $\Pm$
  closely resembles a classic MHD dynamo with small isotropic viscosity
  at $\Pm$ order unity, with a less folded and more isotropic structure.
  It is interesting to note that the latter regime of small viscosity
  with comparable resistivity is exactly that achieved
  by simulations without explicit diffusivity \citep{fromang07},
  like those resolving large-scale cosmological flows \citep{tevlin25, berlok26}.
  In our case though, this regime formally results
  from a dynamo, with explicit diffusivity,
  at large $\Pm\gg1$, in the presence of Braginskii viscosity.
  Isotropically distributed, small-scale features in Braginskii dynamos
  must be attributed
  to richer spatial structures exhibited by the driving velocity fields
  (right subplots in \fig{multiplevisu})
  --~than those with isotropic viscosity~--
  because of the perpendicular mixing enabled
  by the lack of viscous regularisation in this direction.
  For example, in the simulations MB0 and FB0,
  the perpendicular Reynolds numbers are large, $\Rey_\perp\sim300\gg1$,
  and the perpendicular magnetic Prandtl number is unity, $\Pm_\perp=1$,
  while they have $\Rey\gtrsim1$  and $ \Pm=100$ at the same time.
  This particular process could therefore help to reconcile theoretical expectations
  about the structure of magnetic fields amplified by dynamos in the large-$\Pm$ regime,
  on the one hand, and
  the geometry inferred from radio observations of galaxy clusters, on the other hand,
  if the latter is really representative
  of the intrinsic three-dimensional field geometry.
  However, more work on both theoretical and observational aspects
  is required to improve our understanding
  of the overall three-dimensional structure of cluster magnetic fields.
  In particular, synthetic observations of high-resolution numerical MHD models,
  like those presented herein, would be invaluable tools
  to make further progress on these questions.
  For instance, \citet{waelkens09} specifically looked at the information
  that could be retrieved from synthetic synchrotron polarimetry measurements
  of the magnetic field produced by a homogeneous SSFD.
  They found that such observations naturally yield fourth-order statistics of magnetic fields,
  from which the spectrum of the tension could be recovered for example.
  However, how well this method would perform on real data is unclear,
  as it was never applied to actual radio observations of galaxy clusters.

\section{Open questions and perspectives}
\label{sec:open}

  We finally open up the present study with a few selected questions
  that would be, in our opinion, worth exploring in the future.
  First, the MTI has so far never been detected
  in cosmological simulations of large-scale structure formation
  including anisotropic thermal conduction \citep{ruszkowski11b}.
  It is thus unclear whether dynamics driven by the MTI could compete
  with those triggered by merger or accretion events in ICM outskirts.
  The interplay between magneto-thermal turbulence and dynamics
  driven by gravitational processes remains therefore to be investigated.
  As a first approach, it could be studied by means of
  well-resolved global spherical models
  of a forced stratified compressible ICM atmosphere, like those used herein,
  in the absence of cosmological flow.
  Such simulations would enable a precise quantification 
  of the impact of other mechanical drivers on the development of the MTI
  in a well-controlled environment.
  We think, however, that the main conclusions reached in this study
  about ICM dynamos
  --~like the low growth rates, the role of Braginskii viscosity,
  and the small-scale isotropic structure of the magnetic fields it produces~--
  are unlikely to change when both drivers are considered simultaneously,
  as these results apply independently in both cases,
  the only difference being the overall radial/orthoradial anisotropy.

  A possible self-accelerating dynamo should also be numerically investigated
  to better understand whether a SSFD could have amplified cluster magnetic fields
  by several orders of magnitude throughout the evolution of the Universe.
  Some hints of such self-accelerating dynamos might have been seen
  by \citet{rincon16,st-onge18},
  although the latter numerical studies could not be carried
  in the relevant parameter regime \citep{rincon19}.
  It therefore remains a promising research avenue for the future,
  given the constant increase of available computational power.
  Similarly, assessing the impact of kinetic plasma instabilities
  --~by means of well-chosen fluid closures \citep{berlok21,perrone24a,perrone24b}~--
  on the MTI saturation and dynamos in global spherical ICM models would be interesting,
  as different regimes may be locally achieved.
  
  We conclude by stressing that major radio and X-ray observatories are underway:
  the Square Kilometer Array \citep{heald20_single} and
  the NewATHENA mission \citep{cruise25}
  with its flying X-ray Integral Field Unit \citep{barret23_single}.
  They will map both cluster magnetism and turbulence, respectively,
  with unprecedented angular resolution.
  They will enable cross-correlated observations,
  that could further our understanding of ICM magnetised dynamics and dynamos.
  Designing new tools that leverage the complementarity of both bandwidths
  will therefore be of utmost importance
  for ICM plasma physics and for galaxy cluster astrophysics.

\section*{Acknowledgements}

  The authors are grateful to
  P. Garaud, C. Reynolds, K. Ferrière, G. Lesur, N. Clerc, S. Tobias,
  H. Latter, and V. Skoutnev,
  for fruitful discussions about this work.
  This project benefited from HPC and storage resources by GENCI at CINES
  thanks to the grants 2024-A0160415090 and 2025-A0180415090
  on the supercomputer Adastra's MI250x partition.
  Data reduction and analysis were performed using HPC resources from CALMIP
  under allocation 2025/2026-P16006.
  We are thankful to the associated IT teams for their support.
  In total, about 350 kGPU hours were used
  and around 20 CO2eq tons carbon were emitted
  to perform all the simulations, including many preproduction runs.
  The simulation data will be shared upon reasonable request to the corresponding author.
  The authors report no conflict of interest.

\appendix

\section{Ornstein-Uhlenbeck forcing scheme}
\label{app:ou}

  We describe a new numerical scheme developed in IDEFIX
  to drive stratified flows with an external forcing
  in global spherical wedge simulations.
  The scheme adds source terms in both the momentum and energy equations solved by the code.
  The numerical method is based on a combination
  of (3D vectors of) complex Ornstein-Uhlenbeck (OU) processes, $\vec{U}_i$,
  and associated static spatial templates, $f_i$, of complex scalars.
  The temporal evolution of each forced mode follows an OU random process,
  correlated in time but stochastic in nature,
\begin{equation}
  \vec{U}_i(t+\Delta t) = \vec{U}(t)\,\exp\p{-\frac{\Delta t}{\tauc}} + \tilde{\vec{w}}_i \sqrt{\frac{\varepsilon}{2\tauc}\left[1 -\exp\p{-\frac{2\Delta t}{\tauc}}\right]},
\label{eq:ou}
\end{equation}
  where $\Delta t$ is the current time step and
  $\tilde{\vec{w}}_i$ is a (3D vector of) complex Gaussian white noise.
  All forced modes have the same correlation time, $\tauc$,
  and energy injection rate, $\varepsilon$.
  In this study, we choose these parameters so that flows
  with Mach numbers $\mach\approx0.1$
  and Strouhal numbers $\mathrm{St} = \ell/\p{\vv\tauc}\sim1$
  develop in the simulations,
  with $\ell$ and $\vv$
  their typical length and velocity scales.
  Each mode is defined by a scalar spatial template, $f_i(r,\theta,\vphi)$,
  which is a product of Chebyshev polynomials
  in the radial coordinate, $r$,
  and plane waves in both orthoradial coordinates, $\theta$ and $\vphi$.
  More specifically, we first map the interval $[\rin,\rout]$ onto $[-1,1]$
  by means of an appropriate affine transform.
  We then apply a basis recombination of the Chebyshev polynomials \citep[equation 7.32 in][]{boyd01}
  to create a basis of functions that cancel at the inner and outer boundaries.
  Regarding the orthoradial coordinates,
  we simply use $\exp\p{4 \id l\theta}\exp\p{4 \id m\vphi}$,
  where $l$ and $m$ are angular orders,
  since both directions are periodic and extend over $\pi/2$.

  In this study, we only force flows at large scales.
  To this end, we select orders satisfying
\begin{equation}
  5\leq \sqrt{\p{\pi p/4}^2+l^2+m^2}\leq5.5,
\end{equation}
  where $p$ is the order of the recombined Chebyshev polynomial
  and $\pi/4$ is a geometrical factor accounting for the wedge geometry.
  We exclude modes with $p,\,l,$ or $m=0$ to avoid driving mean flows.
  For each triplet $\p{p,l,m}$ of positive integers,
  we systematically include $\p{p,l,-m}$ too,
  with its own independent OU process.
  The static template, $f_i$,
  corresponding to a given triplet is used three times,
  once for each vector component.
  The specific forcing is then computed as
  \mbox{$\vec{f} = \sum_{i} \Re\left[\vec{U}_i f_i\right]$,}
  where $i$ runs over the identified triplets
  and $\Re\left[\cdot\right]$ denotes the real part.
  The forcing and heating terms, $\rho\vec{f}$ and $\rho\vec{f}\ccdot\vvv$,
  are then added to the right-hand side
  of the momentum and energy equations solved by IDEFIX.
  The fluid state is evolved accordingly, at the end of
  the Runge-Kutta integration loop,
  between the C7 and C8 boxes of IDEFIX algorithm schematics
  \citep[figure~1 in][]{lesur23}.
  We note that this forcing is not divergence free.
  While the numerical operator could easily be extended this way,
  we deem it not relevant to enforce a solenoidal forcing here.
  Indeed, the mechanical drivers of ICM flows
  have no reason to be divergence free themselves.
  Little difference is expected anyway, since the imposed forcing is largely subsonic.

\section{A new numerical scheme for the Braginskii operators}
\label{app:bragscheme}

\begin{figure}
\center
\includegraphics[width=\hsize]{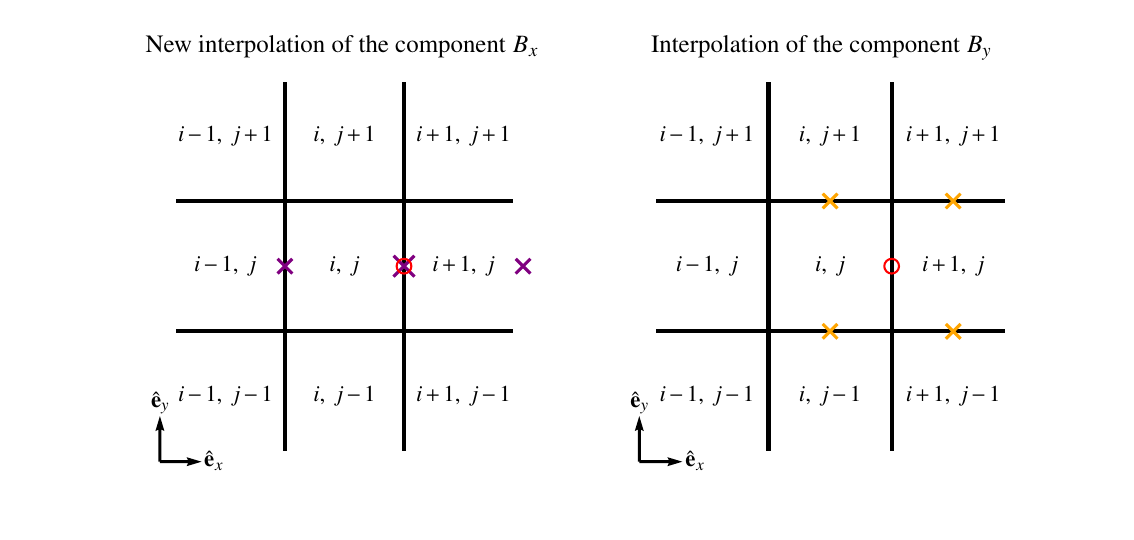}
\caption{
  New interpolation scheme to compute the magnetic field at the required interface
  in a 2D domain, $\left(\ex,\ey\right)$.
  Left:
  new interpolation scheme to get the $x$-component of the magnetic field,
  defined at the $x$-interfaces of the cells 
 (purple crosses, the middle one is twice bigger than the others because its weight is too),
  at the required interface in the $x$-direction (red circle).
  Right:
  interpolation scheme to get the $y$-component of the magnetic field, defined at the $y$-interfaces of the cells (orange crosses),
  at the needed interface in the $x$-direction (red circle).
  The new scheme does not modify the transverse interpolation.
  }
\label{fig:finitedifferenceapp}
\end{figure}

  As mentioned in \sect{equations},
  a new numerical scheme is used in this paper for the computation
  of the Braginskii operators, \eq{qbrag}[viscousbrag].
  The technical difference between the new method and the previous one
  \citep[detailed in][]{kempf23,parrish12a} is small, but we found it to be critical
  for the numerical stability of the simulations at large $\Pm$.
  Indeed, we documented in \citet{kempf26a} a numerical instability
  that makes large-$\Pm$
  simulations featuring any of the Braginskii operators crash
  as soon as they enter the non-linear saturation phase of developed turbulence,
  while still in the kinematic dynamo regime.
  We introduced an expedient to this pathological behaviour
  in \citet[][\app{}~G.1]{kempf26a}. 
  In a nutshell, it suffices to compute the normal component
  of the magnetic field at a given interface
  with a three-point stencil instead of a single-point stencil,
  as usually done in such codes \citep{parrish05}.
  Mathematically, this amounts to using
\begin{equation}
  \tilde{B}_{x+\frac{1}{2}} = \frac{B_{x-\frac{1}{2}} + 2B_{x+\frac{1}{2}} + B_{x+\frac{3}{2}}}{4},
\label{eq:newint}
\end{equation}
  instead of simply $\tilde{B}_{x+\frac{1}{2}} = B_{x+\frac{1}{2}}$ (and similarly for the other directions).
  This scheme rebalances the number of stencil points
  used in the computation of the different magnetic field components
  at a given interface.
  While the computation of the transverse components systematically
  use a four-point stencil,
  the normal component was previously computed with a single-point stencil.
  The proposed scheme uses a three-point stencil instead. 
  It is illustrated in \fig{finitedifferenceapp}.
  It appears to be stable enough
  that we do not need to include any additional slope limiter
  to avoid anti-diffusion from the anisotropic operators \citep{sharma07a}.

\begin{figure}
\centering
\includegraphics[width=0.8\hsize]{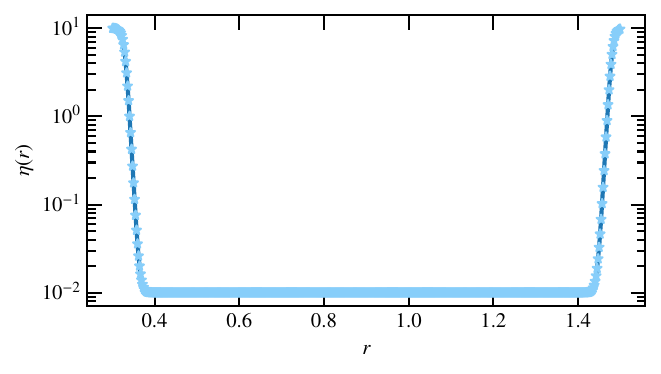}
\caption{
  Example of a radial profile of resistivity, \eq{magneticdiffusivityprofile},
  used in the simulations.
  The parameters are $\rin^\mathrm{b}=0.33,\ \rout^\mathrm{b}=1.48,\ \Delta r = 0.01,\ \Pm^{\mathrm{b}}=0.1$.
  For illustrative purposes, we use here $512$ radial points, $\Pm=100$, and $\nu=1$.
  The latter quantity is generic though,
  it could also be $\nuB$ and depend on the radius when relevant in the simulations.
}
\label{fig:profileresistivity}
\end{figure}

\begin{figure}
\centering
\includegraphics[width=0.93\hsize]{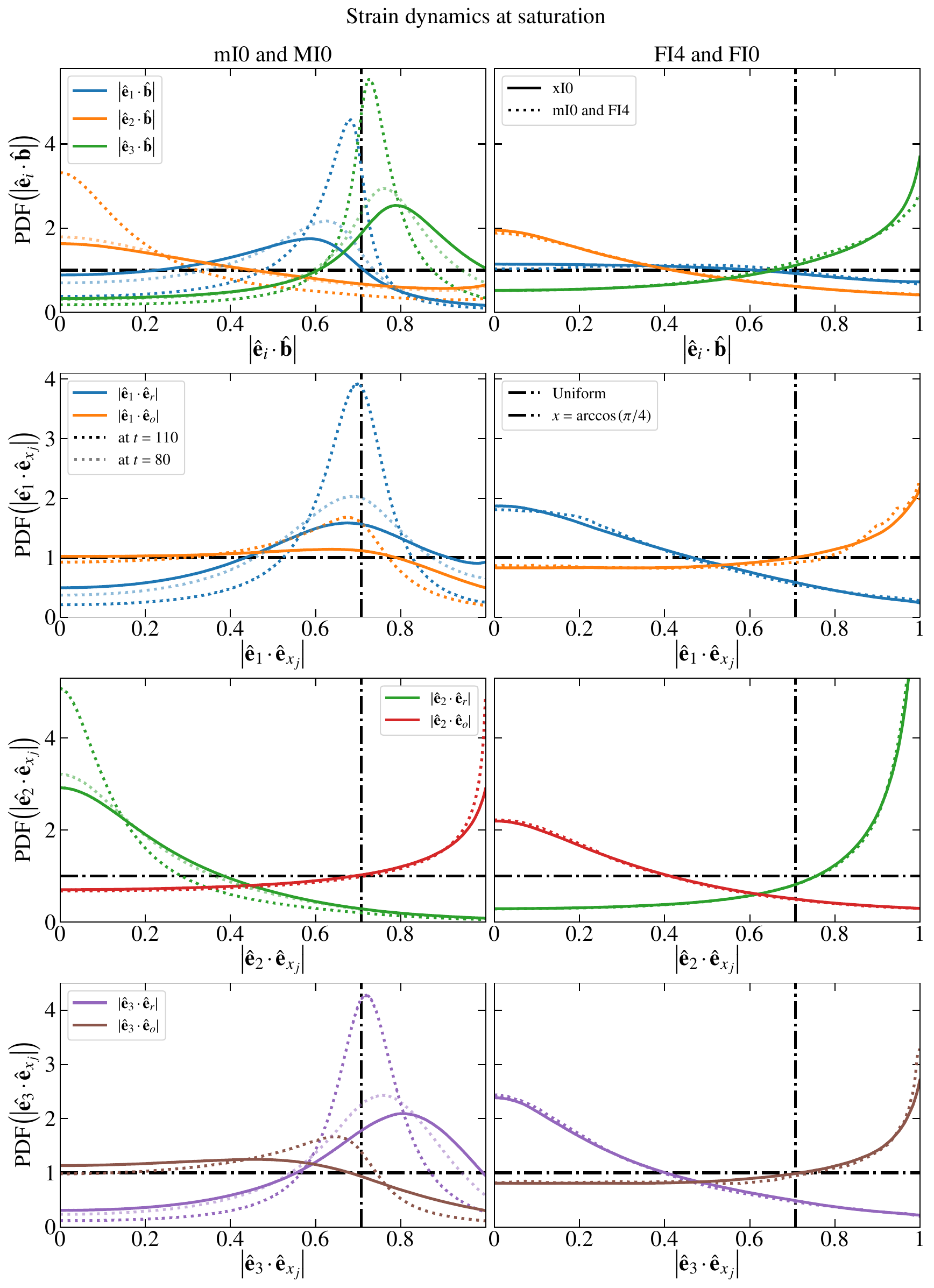}
\caption{
  Local strain dynamics at saturation
  in the four simulations, mI0, MI0, FI4, and FI0.
  Left: magneto-thermal dynamos.
  Right: forced stably stratified dynamos.
  Dotted and solid lines stand
  for the runs at $1024^3$, mI0 and FI4,
  and those at $512^3$, MI0 and FI0, respectively.
  Top row: PDF of the alignment, $|\e{i}\ccdot\hatb|$, between the strain directions and the magnetic field.
  Three bottom rows: PDF of the alignment, $|\e{i}\ccdot\e{x_j}|$,
  between the strain directions,
  for $i=1$, $2$, and $3$, respectively,
  and the radial and orthoradial directions, $\e{r}$ and $\e{o}$.
  The subscript $\cdot_o$ means that we have independently used both orthoradial directions,
  $\cdot_\theta$ and $\cdot_\vphi$, to compute the diagnostics.
  Statistics in the runs at $1024^3$ are not time averaged,
  but instead computed from single representative snapshots.
  For mI0, they are taken at $t=80$ (transparent dotted lines)
  and at $t=110$ (non-transparent dotted lines).
  The time $t=110$ is exactly that for which
  the radial velocity and magnetic fields are shown in \fig{largepmvisu}.
  For FI4, statistics are taken at $t=180$.
}
\label{fig:addstrain}
\end{figure}

\section{Resistive boundaries}
\label{app:numericalinstabilities}

  During the preproduction runs, we found that a magnetic boundary instability
  was prone to develop in our stratified dynamo simulations.
  As shown in \citet[][\app{}~G.2]{kempf26a},
  it resembles a coronal mass ejection taking place at the inner boundary.
  The instability occurs when the magnetic field becomes dynamically significant,
  after the end of the dynamo kinematic phase.
  It may therefore be akin to a Parker instability driven by magnetic buoyancy \citep{parker55}.
  The instability seems all the more explosive that the typical length scale
  of the magnetic field is small.
  For fields at larger scales, even though this numerical boundary instability
  does not crash the simulation,
  it appears to entirely reshuffle the structure of the magnetic fields
  at saturation within the solution domain of the simulations.
  Whether its origin is purely numerical
  and due to BC or whether it has a genuine physical basis is unclear.
  To focus on the dynamo effect, we nevertheless decided to prevent
  this instability by inhibiting explosive field growth close to the inner boundary.
  As mentioned in \sect{nums},
  we proceed by imposing a large magnetic diffusivity there.
  We also isolate the outer border in all runs, as a precaution.
  This is possible in IDEFIX through the choice
  of the radial profile of resistivity
  that we parametrise as follow,
\begin{equation}
  \eta(r) = \frac{1}{2}\nu\left(\frac{1}{\Pm}-\frac{1}{\Pm^\mathrm{b}}\right)\left[\tanh\left(\frac{r - \rin^\mathrm{b}}{\Delta r}\right)-\tanh\left(\frac{r - \rout^\mathrm{b}}{\Delta r}\right)\right] + \frac{\nu}{\Pm^\mathrm{b}}.
\label{eq:magneticdiffusivityprofile}
\end{equation}
  Here, $\Pm$ and $\Pm^\mathrm{b}$ are the targeted magnetic Prandtl numbers
  in the volume and close to the boundaries, respectively.
  The quantities $\rin^\mathrm{b}$ and $\rout^\mathrm{b}$,
  ordered so that $\rin\lesssim \rin^\mathrm{b}\ll\rout^\mathrm{b}\lesssim\rout$,
  are the targeted transition radii.
  For $r\ll \rin^\mathrm{b}$ or $r\gg \rout^\mathrm{b}$,
  the first term in \eq{magneticdiffusivityprofile} cancels out and we get $\eta = \nu/\Pm^\mathrm{b}$.
  For $\rin^\mathrm{b}\ll r\ll \rout^\mathrm{b}$, we have $\eta = \nu/\Pm$.
  Here, $\nu$ is generic, it could also be $\nuB$.
  Eventually, the parameter $\Delta r$ controls the transition width
  and the number of cells embedded in these transition regions.
  In practice, we use the following parameters:
  $\rin^\mathrm{b}=0.33,\ \rout^\mathrm{b}=1.48,\ \Delta r = 0.01\ll \rout-\rin,$ and $\Pm^{\mathrm{b}}=0.1$.
  As illustrated in \fig{profileresistivity},
  this set of parameters provides a continuous inverse door function,
  whose wings are close enough to the borders.
  This leaves plenty of room for a dynamo action to proceed in volume.
  Overall, using this strategy to isolate possible pathological BC effects,
  we are able to reach standard dynamo saturation in the volume
  of all the simulations presented in this study.

\section{Strain statistics of the frontier runs}
\label{app:frontier}

  In this \app{}, we present anisotropic magnetised strain dynamics
  in the high-resolution simulations, mI0 and FI4.
  In \fig{addstrain}, we analyse the PDF of the alignment, $|\e{i}\ccdot\hatb|$,
  between the local flow directions (compression, null, stretching)
  and the magnetic field (top row).
  We also probe the PDF of the alignment, $|\e{i}\ccdot\e{x_j}|$,
  between the same flow directions and the radial and orthoradial directions
  (bottom rows).
  For the runs at $1024^3$, we did not time average these PDF.
  Instead, we computed them from single representative snapshots.
  This is the reason why they may look less well converged in a statistical sense.
  Since we already systematically compared the statistics of
  magneto-thermal and forced stably stratified dynamos in \sect{strainrate},
  we here rather focus on the difference between dynamos of the same kind,
  but at different $\Pm$.

  We first analyse magneto-thermal dynamos (left subplots).
  The strain alignments
  with the magnetic field and with the gravity direction
  differ much between the high-resolution run, mI0, at $t=110$ (non-transparent dotted lines)
  and the main one, MI0, at saturation (transparent dotted lines).
  This discrepancy results from the slightly different saturation mechanism,
  fully detailed in \sect{extra} and illustrated in \fig{largepmvisu} at $t=110$,
  exhibited by a highly supercritical magneto-thermal dynamo in the run mI0,
  compared to a standard dynamo saturation in MI0.
  Interestingly, all the PDF in the run mI0 at the start of the saturation phase,
  at $t=80$, look closer to those in MI0.
  At this time, in mI0, the orthoradial magnetic energy did not yet decrease
  to the benefit of the radial one;
  so the magnetic field is not yet organised into very long purely radial folds
  and its overall structure (not shown at $t=80$) is closer to that in MI0 at saturation.
  Proceeding with forced stably stratified dynamos (right subplots),
  we can barely distinguished between the two runs FI4,
  at $t=180$ (dotted lines), and FI0, at saturation.
  No statistical discrepancies can be detected,
  illustrating very similar strain dynamics in these two simulations.

\bibliographystyle{jpp}

\bibliography{ref}

\end{document}